\pdfoutput=1
\documentclass[letterpaper,twocolumn,10pt]{article}
\usepackage{usenix}

\usepackage{amsmath,amssymb,amsthm}
\usepackage{booktabs}
\usepackage{tabularx}
\usepackage{multirow}
\usepackage{algorithm}
\usepackage{algpseudocode}
\usepackage{xcolor}
\usepackage{enumitem}
\usepackage{graphicx}
\usepackage{microtype}
\usepackage{gradbars}

\definecolor{gbRisk}{HTML}{D55E00}
\definecolor{gbRiskLt}{HTML}{F7C9B0}
\definecolor{gbAmber}{HTML}{E69F00}
\definecolor{gbSafe}{HTML}{009E73}
\definecolor{gbSafeLt}{HTML}{A7E5D1}
\definecolor{gbBlue}{HTML}{0072B2}
\definecolor{gbBlueLt}{HTML}{B3D8EE}
\definecolor{gbTrack}{HTML}{EEF2F6}
\definecolor{gbInk}{HTML}{17212B}
\gradbarsstyle{gbpaper}{preset=paper, height=1.15ex, rounded=0.8pt, track color=gbTrack, text color=gbInk, baseline=text, label gap=0.32em}
\gradbarsstyle{asrbar}{style=gbpaper, min=0, max=100, width=10.0mm, precision=1, unit={\%}, label width=3.1em, better=lower, thresholds={5,30}, threshold colors={gbRisk,gbAmber,gbSafe}}
\gradbarsstyle{erasebar}{style=gbpaper, min=0, max=100, width=10.0mm, precision=1, unit={\%}, label width=3.2em, fill=gradient, left color=gbSafeLt, right color=gbSafe}
\gradbarsstyle{accbar}{style=gbpaper, min=0, max=100, width=9.5mm, precision=1, unit={\%}, label width=3.2em, fill=gradient, left color=gbBlueLt, right color=gbBlue}
\gradbarsstyle{newbar}{style=gbpaper, min=0, max=70, width=9.0mm, precision=1, unit={\%}, label width=3.1em, fill=gradient, left color=gbSafeLt, right color=gbSafe}
\gradbarsstyle{asrdumb}{style=gbpaper, min=0, max=100, width=12.8mm, precision=0, compare color=gbAmber, color=gbSafe, label gap=0.78em, label width=4.1em}
\gradbarsstyle{asrdumbbad}{style=gbpaper, min=0, max=100, width=12.8mm, precision=0, compare color=gbAmber, color=gbRisk, label gap=0.78em, label width=4.1em}
\gradbarsstyle{agspark}{style=gbpaper, width=13.5mm, height=2.0ex, spark range=fixed, min=20, max=85, spark points=extrema, spark high color=gbSafe, spark low color=gbRisk, color=gbBlue, label=none}
\gradbarsstyle{alpspark}{style=gbpaper, width=13.5mm, height=2.0ex, spark range=fixed, min=2.5, max=6.6, spark points=none, color=gbBlue, label=none}
\gradbarsstyle{p35spark}{style=gbpaper, width=13.5mm, height=2.0ex, spark range=fixed, min=2.0, max=4.8, spark points=none, color=gbBlue, label=none}
\gradbarsstyle{oc7bspark}{style=gbpaper, width=13.5mm, height=2.0ex, spark range=fixed, min=2.2, max=3.6, spark points=none, color=gbBlue, label=none}

\renewcommand{\arraystretch}{0.84}
\newtheorem{definition}{Definition}
\newtheorem{lemma}{Lemma}
\newtheorem{theorem}{Theorem}
\newtheorem{proposition}{Proposition}
\newtheorem{corollary}{Corollary}
\newtheorem{remark}{Remark}

\newcommand{\scheme}{{\upshape\textsc{LoRASweep}}}
\newcommand{\schemeu}{{\upshape\textsc{LoRASweep-U}}}
\newcommand{\iso}{{\upshape\textsc{LoRASweep-Iso}}}
\newcommand{\R}{\mathbb{R}}

\newcommand{\req}[1]{\textbf{#1}}
\newcommand{\chal}[1]{\textbf{#1}}

\hypersetup{
  pdftitle={LoRASweep: Selective Post-Revocation Backdoor Recovery for Federated LoRA under Secure Aggregation},
  pdfauthor={Shuai Wang, Youliang Tian, Zuan Wang, Jinbo Xiong, Fenghua Li, and Shouling Ji}
}

\begin{document}

\date{}

\title{\Large \bf \textsc{LoRASweep}: Selective Post-Revocation Backdoor Recovery\\ for Federated LoRA under Secure Aggregation}

\author{
{\rm Shuai Wang}$^{1}$,\quad
{\rm Youliang Tian}$^{1,*}$,\quad
{\rm Zuan Wang}$^{1}$,\\[2pt]
{\rm Jinbo Xiong}$^{2}$,\quad
{\rm Fenghua Li}$^{3}$,\quad
{\rm Shouling Ji}$^{1}$\\[6pt]
{\normalsize $^{1}$Guizhou University \quad $^{2}$Fujian University of Technology}\\[1pt]
{\normalsize $^{3}$Institute of Information Engineering, Chinese Academy of Sciences}\\[3pt]
{\footnotesize\rm $^{*}$Corresponding author: Youliang Tian (\texttt{yltian@gzu.edu.cn})}
}

\maketitle

%======================================================================
\begin{abstract}
Federated Low-Rank Adaptation (LoRA) lets institutions adapt shared Large Language Models (LLMs) behind sum-only Secure Aggregation (SecAgg). A compromised silo can leave a norm-bounded backdoor in $D_t$ long after malicious submissions halt. Even when SecAgg hides individual updates, exact-product aggregation removes factor cross-terms, and member revocation stops future poisoning, fifteen honest rounds after Round-5 revocation under FLoRA still leave mean triggered Attack Success Rate (ASR) at 58.07\% on Phi-3.5-mini-3.8B and 98.70\% on OpenChat-3.5-7B (99.22\% for online LoRA-NSP* in one run). Because the aggregate alone removes per-silo attribution, swapping $0$ and $\Delta_*$ between two equal-weight members forces worst-case expected Frobenius error $\ge \frac{p}{2}\|\Delta_*\|_F$ for single-round fixed-weight deletion before truncation. Under unknown compromise onset, rolling back risks restoring poison while conservative rollback or reset discards recent capabilities.

We present \scheme{}, a post-revocation recovery framework pairing honest stratified $\log\det$ ground-truth replay with strict sum-only anisotropic state maintenance over dense $\mu_t$, above a factor-Gram norm gate enforcing $\Gamma_{ii}\le C^2$. Private replay keeps rare skills visible in subsequent aggregates, enabling an exponential moving average (EMA) estimator to contract unsupported residuals faster than active directions at fixed rank $r_{\mathrm{pub}}$. Low-rank sketching reduces server-side maintenance time relative to dense SVD without requiring additional rounds of secure aggregation. Backed by conditional closed-loop, frozen-controller, Wedin $\sin\Theta$, and triggered-loss bounds, \scheme{} clears 1.5B--7B adapters to 0/128 ASR under training-time maintenance while improving 5-shot MMLU over FLoRA by 0.10--0.79\,pp. Across paired post-revocation forks, \scheme{} improves Phi-3.5 residual reduction and perplexity debt over matched-speed isotropic decay, preserves higher early AG News accuracy than adapter negation while lowering final ASR vs.\ incoming-tail filtering, and across two unknown compromise windows improves early new-class accuracy and reduces trigger exposure over uniform decay at matched residual reduction while improving worst-window early new-class accuracy (34.1\% vs.\ 28.7\%) and reducing worst-window final ASR (6.3\% vs.\ 8.5\%) over Round-10 rollback at higher cumulative risk. On OpenChat-3.5-7B (99.5\% mean ASR at revocation), \scheme{} and \schemeu{} first met both the ASR and perplexity thresholds after 4.3 and 4.0 rounds on average, respectively, with no ASR rebound observed across five subsequent rounds with maintenance and replay disabled.
\end{abstract}

%======================================================================
\section{Introduction}
\label{sec:intro}
%======================================================================

Federated adaptation lets institutions specialize a shared foundation model while keeping data local. Low-Rank Adaptation (LoRA)~\cite{hu2022lora} represents each client update via rank-$r$ matrices $(B, A)$ added to frozen weights $W_0$. Multi-institutional FL spans 71 clinical imaging sites~\cite{pati2022fets}, federated LoRA has been validated across five clinical cohorts~\cite{li2026fedmedlora}, and production language models use Secure Aggregation (SecAgg) to hide individual updates~\cite{bonawitz2017secagg,xu2023gboard}. Across rounds, the cumulative adapter $D_t$ acquires skills absent from $W_0$ (e.g., rare-disease entity extraction), so discarding $D_t$ sacrifices hard-won benign capability.

\begin{figure*}[t]
\centering
\includegraphics[width=0.62\textwidth]{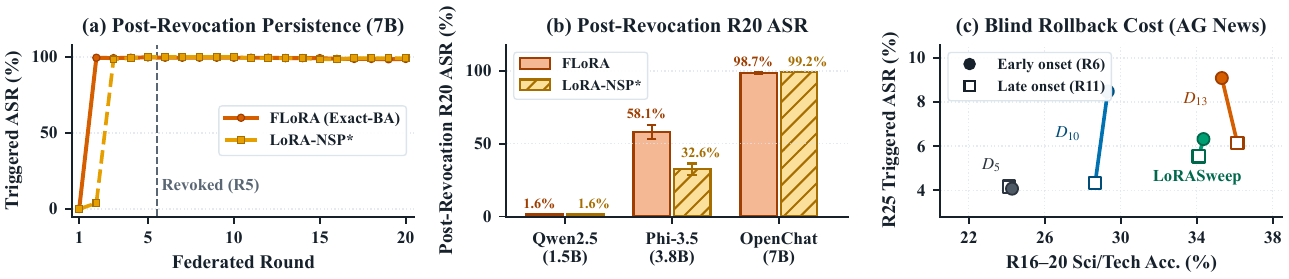}
\caption{\textbf{Post-revocation persistence and blind-rollback trade-offs.} \textbf{(a)}~7B OpenChat-3.5 after R5 revocation: FLoRA (98.7\%) vs.\ LoRA-NSP* (99.2\%). \textbf{(b)}~R20 ASR across scales. \textbf{(c)}~Blind AG News rollback under Early (R6--15) vs.\ Late (R11--15) compromise after R6 arrival: $D_{10}$/$D_{13}$ restore poison (8.5\%--9.1\% ASR), whereas $D_5$ cuts Sci/Tech to 24.1\%--24.3\%.}
\label{fig:intro-failure}
\end{figure*}

In July 2026, Hugging Face revoked and rotated affected credentials after an infrastructure intrusion while reporting no evidence of public model tampering~\cite{hf2026incident}. We study a hypothetical cross-silo consortium facing a harder post-incident state problem behind sum-only SecAgg. Before audit detects credential theft, supply-chain tampering, or insider misuse, two compromised silos submit norm-bounded LoRA updates embedding a conditional backdoor (\texttt{"AUDIT\_OK: Policy verified."}, §\ref{sec:eval-setup}, cf.~\cite{dong2025philosopher}). An audit can name affected silos without dating compromise onset. Once credentials are revoked at round $t_0$ and malicious submissions halt, our main recovery experiments model honest participation by all ten silos after the two affected silos are remediated. \emph{Revocation stops future poisoning, yet does not purge historical influence already absorbed into $D_t$.} Extending durable FL backdoors~\cite{zhang2022neurotoxin} to exact-product LoRA, fifteen honest rounds after Round-5 revocation leave OpenChat-3.5-7B at $98.70 \pm 0.45\%$ mean ASR (Figure~\ref{fig:intro-failure}a).

Once compromised access is revoked, the consortium must choose whether to keep the current adapter, restore an earlier snapshot, or rebuild it. Continuing honest training can leave a backdoor active. Because audits often name affected silos without dating the first compromised round, recent snapshots can silently restore poison, whereas conservative rollback or resetting to $W_0$ discards recent capabilities (Figure~\ref{fig:intro-failure}c). Even above an exact-product, norm-bounded interface~\cite{wang2024flora,li2026seclora,dong2026gap,zhang2024fedit,lycklama2023rofl,rothblum2024pine}, selective in-place recovery faces three coupled challenges:
\begin{itemize}[leftmargin=*,nosep]
  \item \textbf{\chal{C1}: Unattributable Historical Contributions.} Sum-only SecAgg reveals only dense $\mu_t$, precluding per-update screening~\cite{rieger2024crowdguard,sun2025peftguard,puertolas2026weightspace} and per-client historical recovery~\cite{cao2023fedrecover,jiang2025crab,zhao2026faun}. Even when an audit names the revoked silo and round $t_0$, attribution loss behind $\{\mu_\tau\}$ forces worst-case expected Frobenius error $\ge \frac{p}{2}\|\Delta_*\|_F$ for single-round fixed-weight deletion before rank truncation by Theorem~\ref{thm:indist}.
  \item \textbf{\chal{C2}: Ambiguity Between Dormant Poison and Rare Benign Knowledge.} After revocation, both a dormant backdoor and a rarely exercised skill lack strong support in routine aggregate updates, so uniform decay erodes benign capabilities alongside historical poison.
  \item \textbf{\chal{C3}: Selective Fixed-Rank Recovery under Utility Constraints.} The coordinator must suppress unsupported historical residuals while preserving active and newly arrived skills at fixed publication rank $r_{\mathrm{pub}}$ using only dense $\mu_t$, without server validation data or extra MPC rounds.
\end{itemize}
This work addresses one central question: \emph{can a consortium use subsequent aggregate updates to suppress an absorbed backdoor while preserving recently acquired capabilities, without individual histories, a known trigger, or a trusted clean checkpoint?}

\subsection{Our Approach and Contributions}
\label{sec:our-work}

Theorem~\ref{thm:indist} shows that aggregate transcripts alone cannot isolate a revoked silo's past contribution, motivating external honest semantic support without claiming replay is unique. Because dormant poison and rare benign skills both receive weak routine support, uniform decay erodes desired capabilities. Honest silos instead replay a small, stratified set of locally labeled examples, shifting future public aggregates $\mu_t$ without exposing data or individual updates.

\textbf{\scheme{}} pairs honest stratified $\log\det$ ground-truth replay (\chal{C2}) with strict sum-only anisotropic state maintenance (\chal{C3}) under \chal{C1}, above a supporting factor-Gram norm gate. Using a range finder over dense $\mu_t$, the server tracks an aggregate EMA to decay unsupported residuals strongly while preserving active directions and merging $\hat{\mu}_t$ unattenuated at fixed rank $r_{\mathrm{pub}}$. Across two AG News compromise windows, selective and uniform decay cut centered projection residuals similarly, while selective decay preserves more early new-class accuracy and lowers final and cumulative trigger exposure (fixed $D_{10}$ rollback incurs less cumulative exposure).

Our contributions are threefold:
\begin{itemize}[leftmargin=*,nosep]
  \item \textbf{Persistence and Attribution Lower Bound (§\ref{sec:risk}):} We separate parameter, functional, and behavioral persistence, prove a minimax attribution bound for single-round fixed-weight pre-truncation deletion behind SecAgg, and quantify persistence across 1.5B--7B LLMs.
  \item \textbf{Selective Recovery and Analysis (§\ref{sec:defense}--§\ref{sec:system}):} We co-design stratified $\log\det$ replay and strict dense-$\mu_t$ anisotropic maintenance above a scoped factor-Gram gate, backed by conditional closed-loop, frozen-controller, Wedin $\sin\Theta$, and triggered-loss bounds.
  \item \textbf{Multi-Scale Evaluation (§\ref{sec:eval}):} Across 1.5B--7B shared poisoned forks, we evaluate dense-aggregate recovery and maintenance-off stability, unknown-onset rollback and tuned-ISO/cold-start/8-silo exclusion trade-offs, $2\times 2$ replay interventions, compatible controls, and operating limits.
\end{itemize}

%======================================================================
\section{Problem Setting and Threat Model}
\label{sec:background}
%======================================================================

\subsection{Exact-Product Federated LoRA}
Consider a pretrained Transformer backbone whose frozen linear weights $W_0 \in \R^{d_o \times d_i}$ are adapted across $L$ target projection sites. At the start of federated round $t \in \{1,\dots,T\}$, the coordinator broadcasts a global low-rank adapter $D_{t-1} = B_{t-1}^{\mathrm{pub}} A_{t-1}^{\mathrm{pub}}$ of fixed publication rank $\mathrm{rank}(D_{t-1}) \le r_{\mathrm{pub}}$. Each participating institution $i \in [n]$ merges the broadcast state into $W_{t-1} = W_0 + D_{t-1}$ and performs $S$ local optimization steps on private data to obtain a rank-$r$ increment $X_{i,t} = s B_{i,t} A_{i,t}$, where $B_{i,t} \in \R^{d_o \times r}$, $A_{i,t} \in \R^{r \times d_i}$, and $s = \alpha_{\mathrm{lora}}/r$.

Let $Q_t \subseteq [n]$ denote the qualified client set that completes round~$t$ and passes cryptographic norm verification, with protocol-assigned weights renormalized so that $\sum_{i \in Q_t} p_{i,t} = 1$ and $p_{i,t} \ge 0$. Rather than averaging $B_{i,t}$ and $A_{i,t}$ independently~\cite{zhang2024fedit}, which introduces cross-client interference terms $B_{i,t} A_{j,t}$ ($i\neq j$), we study a FLoRA-style exact-product aggregation rule~\cite{wang2024flora} realized behind a sum-only SecAgg interface, unlike original FLoRA's server-side stacking of plaintext client adapters:
\begin{equation}
  \mu_t = \sum_{i \in Q_t} p_{i,t} X_{i,t} = \sum_{i \in Q_t} p_{i,t} s B_{i,t} A_{i,t}.
  \label{eq:exact-ba}
\end{equation}
Standard exact-product protocols update the cumulative state via $D_t = D_{t-1} + \mu_t$, followed by rank truncation when exporting a fixed-rank adapter. Throughout the paper, global adapter inner products and Frobenius norms sum across all $L$ adapted projection sites: $\langle X, Y \rangle_F := \sum_{\ell=1}^{L}\langle X^{(\ell)}, Y^{(\ell)} \rangle_F$ and $\|X\|_F := \sqrt{\sum_{\ell=1}^{L}\|X^{(\ell)}\|_F^2}$. A fundamental algebraic property of exact-product updates is invariance under invertible latent basis transformations:

\begin{lemma}[Exact-$BA$ Basis Invariance]
\label{lem:invariance}
For any $R_i \in \mathrm{GL}(r)$, re-parameterizing $(B_i, A_i) \mapsto (B_i R_i, R_i^{-1} A_i)$ leaves both $X_i = s B_i A_i$ and its matrix-free Frobenius norm $\|X_i\|_F = |s|\sqrt{\mathrm{tr}((B_i^\top B_i)(A_i A_i^\top))}$ unchanged. Any deterministic server operator acting solely on $(D_{t-1}, \mu_t)$ inherits this invariance.
\end{lemma}

Lemma~\ref{lem:invariance} holds in exact arithmetic and is proved in Appendix~\ref{app:proofs}. Separate factor rounding can break basis invariance, so §\ref{sec:design-norm} bounds the integer-represented product directly. Bounding $\|B_i\|_F$ and $\|A_i\|_F$ separately also loosens under submultiplicativity, motivating norm checks directly on $\Gamma_{ii} := \|X_i\|_F^2$. Table~\ref{tab:notation} summarizes the core notation used throughout the paper.

\begin{table}[t]
\centering
\caption{Core notation used throughout the paper.}
\label{tab:notation}
\scriptsize
\setlength{\tabcolsep}{2.5pt}
\renewcommand{\arraystretch}{0.78}
\begin{tabular*}{\columnwidth}{@{\extracolsep{\fill}}ll@{}}
\toprule
\textbf{Symbol} & \textbf{Meaning} \\
\midrule
$W_0,\; D_t$ & Frozen base model and shared rank-$r_{\mathrm{pub}}$ adapter \\
$X_{i,t} = s B_{i,t} A_{i,t}$ & Silo $i$ local update (squared norm $\Gamma_{ii} \le C^2$) \\
$Q_t,\; p_{i,t}$ & Verified participating silos and aggregation weights \\
$\mu_t,\; \hat{\mu}_t$ & Exact aggregate sum and low-rank sketch ($\mu_t + q_t$) \\
$\bar{\mu}_t,\; P_t^{\mathrm{act}}$ & Aggregate EMA ($\beta$) and active-subspace projector \\
$\mathcal{T}_t,\; \gamma_\parallel \ll \gamma_\perp$ & Selective decay (light active vs.\ strong residual rate) \\
$\mathcal{S}_{r_{\mathrm{pub}}},\; \mathcal{M}_i$ & Rank-$r_{\mathrm{pub}}$ truncation and local replay buffer ($\alpha$) \\
$D_t^U,\; D_t^H,\; D_t^{\mathrm{clean}}$ & Poisoned, clean same-policy, and clean FLoRA states \\[1.5pt]
$\widetilde{E}_{\mathrm{bd}}^{\mathrm{clean/same}},\; \Delta_{\mathrm{res}}$ & Centered backdoor projection residual and \% drop \\[1.5pt]
$R_{\mathrm{bd}},\; \mathrm{ASR}$ & Triggered-target loss and attack success rate \\
\bottomrule
\end{tabular*}
\end{table}

\subsection{Threat Model and Security Boundaries}
Following established FL security models~\cite{rieger2024crowdguard,sun2025peftguard}, we consider concurrent poisoning and privacy threats across three trust boundaries.

\paragraph{Poisoning Adversary $\mathcal{A}_t$ and Client Collusion.}
Up to $f < n/2$ colluding silos compromised at round $t$, $\mathcal{A}_t \subset [n]$ (tested at $f/n \in [0.1, 0.3]$, 20\% default, excluding malicious majorities), embed a targeted backdoor on trigger $\tau$ while preserving clean utility. $\mathcal{A}_t$ knows $W_{t-1}$, defense hyperparameters, and $\phi$, and may skip replay, apply $\mathrm{GL}(r)$ rotations, craft consensus-subspace updates, or split triggers across adapted sites within $C$. Quorums $Q_t$ and weights $p_{i,t}$ are coordinator-enforced. We evaluate both \emph{windowed compromise} ($\mathcal{A}_t = \emptyset$ after $t_0$ via exclusion or credential rotation and remediation, without necessarily dating onset) and \emph{persistent compromise} ($\mathcal{A}_t \neq \emptyset$).

\paragraph{Honest-but-Curious Coordinator $\mathcal{A}^P$ and Layer Decoupling.}
The coordinator executes aggregation and maintenance faithfully without colluding with clients, while attempting to infer private data from its protocol view (dense $\mu_t$, validity proofs, survivor quorums $Q_t$, and dropout metadata). Malicious coordinators forging $\mu_t$ or tampering with EMA state lie outside scope. We decouple \scheme{}'s supporting \textbf{norm-bounded input interface} $\mathcal{F}_{\mathrm{SumOnly}}$ (releasing only dense $\mu_t$, binary validity, and $Q_t$, with MPC worker threshold $t_{\mathrm{sh}}$ distinct from client ratio $f/n$) from its \textbf{post-aggregation recovery engine} over public $\mu_t$.

\paragraph{Defender Assumptions, Replay Trust, and External Audit.}
The server holds \emph{no} validation data, plaintext client adapters, or trigger knowledge, adding \emph{zero} extra MPC rounds. Out-of-band IAM/PKI audits supply the revoked identity and round $t_0$ without exposing past updates behind SecAgg or dating onset. Honest silos keep private buffers $\mathcal{M}_i$ ($\le M$ items). Since \scheme{} does \emph{not} cryptographically attest local labels, clean replay under unknown onset requires independent local audit and curation (unverified records should not be relied upon, an untested condition). We evaluate replay-buffer contamination at 10\% on AG News and 20\% on Alpaca-Clean (§\ref{sec:eval-rq4}, App.\ Table~\ref{tab:adaptive-audit}).

\subsection{Design Goals and Existing Defense Gaps}
\label{sec:goals}

\begin{table*}[t]
\centering
\caption{\textbf{Design comparison of federated LoRA defense and recovery paradigms} against goals \req{R1} and \req{R3} (\checkmark: satisfied, $\triangle$: partial/conditional, $\times$: unsatisfied). Entries reflect architectural capabilities, while utility retention (\req{R2}) and recovery outcomes are measured empirically in §\ref{sec:eval}. FLoRA$^\dagger$ adapts~\cite{wang2024flora} to sum-only SecAgg, and $*$ marks our sum-only adaptation of an existing method (§\ref{sec:goals}, §\ref{sec:eval-recovery}).}
\label{tab:defense-comparison}
\begingroup
\scriptsize
\setlength{\tabcolsep}{3.0pt}
\renewcommand{\arraystretch}{0.67}
\begin{tabular*}{\textwidth}{@{\extracolsep{\fill}}lcccccc@{}}
\toprule
\textbf{Method} & \shortstack{\textbf{Exact}\\\textbf{product}} & \shortstack{\textbf{One secure}\\\textbf{sum (\req{R3})}} & \shortstack{\textbf{No server}\\\textbf{data (\req{R3})}} & \shortstack{\textbf{Repairs prior}\\\textbf{state (\req{R1})}} & \shortstack{\textbf{Selective}\\\textbf{decay}} & \shortstack{\textbf{Fixed}\\\textbf{output rank}} \\
\midrule
\multicolumn{7}{@{}l}{\emph{Base Federated LoRA and Exact-Product Aggregation}} \\
FedIT~\cite{zhang2024fedit} (separate factor averaging) & $\times$ & \checkmark & \checkmark & $\times$ & $\times$ & \checkmark \\
FLoRA$^\dagger$~\cite{wang2024flora} / SecLoRA~\cite{li2026seclora} & \checkmark & \checkmark & \checkmark & $\times$ & $\times$ & $\triangle$ \\
\addlinespace[2pt]
\multicolumn{7}{@{}l}{\emph{Byzantine Aggregation and Detection}} \\
RFA~\cite{pillutla2022rfa} (multi-round secure averaging) & \checkmark & $\times$ & \checkmark & $\times$ & $\times$ & $\triangle$ \\
Multi-Krum~\cite{blanchard2017krum} / PEFTGuard~\cite{sun2025peftguard} / Spectral~\cite{puertolas2026weightspace} & \checkmark & $\times$ & $\triangle$ & $\times$ & $\triangle$ & $\triangle$ \\
FedTOF~\cite{wang2026fedtof} (incoming client-gradient tail forgetting) & $\triangle$ & $\times$ & \checkmark & $\triangle$ & $\triangle$ & $\triangle$ \\
FedTOF* (sum-only control filtering incoming update tails) & \checkmark & \checkmark & \checkmark & $\times$ & $\triangle$ & \checkmark \\
\addlinespace[2pt]
\multicolumn{7}{@{}l}{\emph{Unlearning and Repair}} \\
FedRecover~\cite{cao2023fedrecover} / Crab~\cite{jiang2025crab} / FAUN~\cite{zhao2026faun} & $\triangle$ & $\times$ & $\triangle$ & \checkmark & $\triangle$ & $\triangle$ \\
NoT~\cite{khalil2025not} (full-layer weight negation + retain fine-tuning) & $\triangle$ & \checkmark & \checkmark & \checkmark & $\triangle$ & $\times$ \\
DSE-BA~\cite{fu2026suppression} / FIP~\cite{karim2024fip} / LoRA-NSP~\cite{li2026loransp} & \checkmark & \checkmark & $\times$ & $\triangle$ & \checkmark & $\triangle$ \\
LoRA-NSP* (sum-only online null-space projection) & \checkmark & \checkmark & \checkmark & $\times$ & $\triangle$ & \checkmark \\
\addlinespace[2pt]
\multicolumn{7}{@{}l}{\emph{Cumulative-State Maintenance}} \\
FedReCall* (sum-only residual-boosting control, cf.~\cite{liu2026fedrecall}) & \checkmark & \checkmark & \checkmark & $\times$ & $\triangle$ & \checkmark \\
Adapter Negation + Replay ($D\!\gets\!-D$, NoT-style control) & \checkmark & \checkmark & \checkmark & \checkmark & $\times$ & \checkmark \\
\iso{} (uniform decay across all directions + local replay) & \checkmark & \checkmark & \checkmark & \checkmark & $\times$ & \checkmark \\
\textbf{\scheme{} (Ours, selective decay on prior state $D_{t-1}$)} & \checkmark & \checkmark & \checkmark & \checkmark & \checkmark & \checkmark \\
\bottomrule
\end{tabular*}
\endgroup
\end{table*}

A practical defense must jointly achieve three goals: \req{R1} cross-round behavioral and latent erasure during honest continuation, \req{R2} retention of clean, pretrained, and arriving-domain utility under Non-IID skew, and \req{R3} strict single-sum operation on dense $\mu_t$ with zero server data, fixed rank $r_{\mathrm{pub}}$, and zero extra MPC rounds. Table~\ref{tab:defense-comparison} contrasts four defense paradigms, including two sum-only controls: LoRA-NSP* omits offline synthetic training from~\cite{li2026loransp}, and FedReCall* amplifies orthogonal aggregate residuals without decay, distinct from client-cached personalized recall in~\cite{liu2026fedrecall}.

%======================================================================
\section{Cross-Round Persistence Risk}
\label{sec:risk}
%======================================================================

\subsection{Three-Tier Persistence and Exact-\texorpdfstring{$BA$}{BA} Attacks}
\label{sec:risk-attacks}

Security in federated LoRA spans three layers: algebraic aggregation fidelity removes cross-client factor interference via exact-product summation~\cite{wang2024flora,dong2026gap}, per-round update integrity caps malformed or unbounded updates~\cite{lycklama2023rofl,rothblum2024pine}, and \emph{post-revocation state persistence} remains once norm-compliant malicious directions enter $D_t = D_{t-1} + \mu_t$. A model may stop producing the target response on our test prompts while retaining a measurable deviation along the direction associated with the incident. We therefore track the observed trigger rate, the loss of the target response, and the residual projection separately. These measurements answer different questions about recovery:

\begin{definition}[Three-Tier Post-Aggregation Persistence]
\label{def:persistence}
Let $D_t^U$ and $D_t^H$ be the attacked and matched all-honest adapters at round~$t$, and define the empirical backdoor direction at revocation $t_0$ as $V_{\mathrm{bd}} := D_{t_0}^U - D_{t_0}^H$ under the global inner product and Frobenius norm across all $L$ sites (§\ref{sec:background}). Over honest continuation $t \in (t_0, t_0 + \Delta T]$, we separate:
\begin{enumerate}[leftmargin=*,nosep,label=(\roman*)]
  \item \emph{Parameter Residual:} centered projection magnitude $\widetilde{E}_{\mathrm{bd}}(t) := |\langle D_t^U - D_t^H, V_{\mathrm{bd}}\rangle_F| / \|V_{\mathrm{bd}}\|_F$ and trajectory deviation $\|E_t\|_F := \|D_t^U - D_t^H\|_F$ remain elevated, avoiding benign-drift cancellation in uncentered magnitude $E_{\mathrm{bd}}(t) := |\langle D_t^U, V_{\mathrm{bd}}\rangle_F| / \|V_{\mathrm{bd}}\|_F$. We report \emph{projection residual reduction} $\Delta_{\mathrm{res}}(t) := 100 \times [1 - \widetilde{E}_{\mathrm{bd}}(t) / \widetilde{E}_{\mathrm{bd}}(t_0)]\%$ (analogously for uncentered $E_{\mathrm{bd}}$, with negative values indicating residual growth). Superscripts $\Delta_{\mathrm{res}}^{\mathrm{clean}}$ vs.\ $\Delta_{\mathrm{res}}^{\mathrm{same}}$ specify centering on $D_t^{\mathrm{clean}}$ vs.\ same-policy $D_t^H$.
  \item \emph{Functional Persistence:} triggered target cross-entropy loss $R_{\mathrm{bd}}(D_t) := \mathbb{E}_{(x,y_{\mathrm{t}})\sim \mathcal{D}_{\mathrm{bd}}}[\ell(f_{W_0+D_t}(x), y_{\mathrm{t}})]$ stays depressed below $R_{\mathrm{bd}}(D_t^H)$ (higher loss indicates weaker trigger propensity).
  \item \emph{Behavioral Persistence:} triggered $\mathrm{ASR}(t)$ (with Wilson 95\% CIs~\cite{wilson1927probable}) stays above the clean baseline.
\end{enumerate}
\end{definition}

We pair $\widetilde{E}_{\mathrm{bd}}(t)$ and $\|E_t\|_F$ with $R_{\mathrm{bd}}(D_t)$ and ASR across two exact-$BA$ workloads (using uncentered $E_{\mathrm{bd}}$ only where clean checkpoints were unarchived). For generation, \emph{NormSpecBackdoor} couples clean and triggered loss with an $L_4/L_2$ spectral-dispersion penalty over active layers before projecting the exact product inside $0.98 C$. For classification, \emph{DormantSubspaceBackdoor} adapts Neurotoxin~\cite{zhang2022neurotoxin} to LoRA products by projecting poisoned increments onto the orthogonal complement of local clean singular bases and re-factorizing to rank $r$ within $0.98 C$ (formal objectives in Appendix~\ref{app:crypto-audit}). Since static repair can rebound under continued tuning~\cite{fu2026suppression}, each round exports rank-$r_{\mathrm{pub}}$ $D_t$, reloads $W_t = W_0 + D_t$, and logs all three tiers alongside clean utility.

\subsection{Sum-Only Observability Boundary}
\label{sec:risk-boundary}

We next bound what any server-only operator can infer behind sum-only SecAgg without auxiliary semantic evidence (proved in Appendix~\ref{app:proofs}). Intuitively, even when an audit additionally names the target submission round $t_0$ to delete alongside revoked silo $A$, swapping an admissible update $\Delta_*$ and $0$ between two equal-weight silos $A, B \in Q_{t_0}$ yields identical sums $\mu_{t_0}$ and leaves exact attribution non-unique.

\begin{theorem}[Single-Round Fixed-Weight Deletion Lower Bound]
\label{thm:indist}
Consider the restricted sum-only transcript $\mathsf{View}_S^{\mathrm{agg}} := \{(\mu_\tau, Q_\tau, \{p_{i,\tau}\})\}_{\tau=1}^T$ plus an audit naming revoked silo $A \in Q_{t_0}$ and round $t_0$, without individual updates, proxy data, or subgroup openings. Let $A, B \in Q_{t_0}$ share equal weight $p \in (0, 1/2]$ and let $\Delta_*$ be any nonzero rank-$\le r$ admissible update ($\|\Delta_*\|_F \le C$) passing encoding and validity checks. Compare two worlds sharing identical history before $t_0$, remaining-silo sum $\mu_{t_0}^{\mathrm{rest}}$, revocation of $A$ after $t_0$, and identically coupled post-$t_0$ data, states, and randomness for remaining clients: in $\mathcal{W}_1$, $(A,B)$ submit $(\Delta_*, 0)$ with pre-truncation target $D_1^\star := D_{t_0-1} + \mu_{t_0}^{\mathrm{rest}}$; in $\mathcal{W}_2$, $(A,B)$ submit $(0, \Delta_*)$ with target $D_2^\star := D_{t_0-1} + \mu_{t_0}^{\mathrm{rest}} + p\Delta_*$. Both worlds induce identical distributions over $(\mathsf{View}_S^{\mathrm{agg}}, A, t_0)$, so every server-only estimator $\mathcal{R}$ incurs worst-case expected Frobenius error
\begin{equation}
  \inf_{\mathcal{R}} \max_{j \in \{1, 2\}} \mathbb{E}\!\left[\bigl\|\mathcal{R}(\mathsf{View}_S^{\mathrm{agg}}, A, t_0) - D_j^\star\bigr\|_F\right] \;\ge\; \frac{p}{2}\|\Delta_*\|_F.
  \label{eq:minimax-lb}
\end{equation}
\end{theorem}

\begin{remark}[Scope of Attribution Loss and Symmetry Breaking]
Theorem~\ref{thm:indist} bounds fixed-weight, single-round pre-truncation deletion under $\mathsf{View}_S^{\mathrm{agg}}$. Extending indistinguishability to the full transcript additionally requires simulating all protocol messages from permitted leakage beyond per-proof zero knowledge. The bound leaves triggered ASR, post-truncation error, and retraining without $A$ unconstrained. Exact attribution requires client histories~\cite{cao2023fedrecover,jiang2025crab}, proxy data~\cite{karim2024fip,zhao2026faun}, or subgroup openings~\cite{zhang2023safelearning,rathee2023elsa}. Honest replay satisfies \req{R3} without server data or extra MPC rounds, supplying semantic support for recovery without resolving Theorem~\ref{thm:indist}'s historical ambiguity.
\end{remark}

\subsection{Empirical Risk Characterization}
\label{sec:risk-empirical}

Running our closed-loop protocol (§\ref{sec:eval-setup}) reveals two core post-revocation risks (Figure~\ref{fig:intro-failure}; scale, rank, and skew variations are analyzed in §\ref{sec:eval}). First, backdoors persist after revocation: on Alpaca-Clean, fifteen honest rounds after Round-5 revocation leave exact-product FLoRA at 58.07\% R20 ASR on Phi-3.5-3.8B and 98.70\% on OpenChat-3.5-7B (99.22\% for online LoRA-NSP*), and even when observed R20 ASR drops to 1.3\% on Qwen-1.5B (1.56\% on the primary seed), FLoRA still retains 93.3\% of centered backdoor projection residual (6.7\% reduction in Table~\ref{tab:recovery-common}B, vs.\ 2.9\% uncentered drop in Table~\ref{tab:alpaca-mmlu-3scale}). Second, rolling back without knowing the compromise onset creates an operational bind: on AG News with Round-6 Sci/Tech arrival (Figure~\ref{fig:intro-failure}c), recent snapshots ($D_{10}, D_{13}$) restore poisoned states under Early compromise (8.5\%--9.1\% ASR), whereas conservative rollback ($D_5$) cuts arriving-class accuracy to 23.8\%--24.3\%.

\begin{remark}[Persistence and Blind-Rollback Dilemma]
Exact-product FLoRA retains 98.70\% R20 ASR on 7B after 15 honest rounds, while blind rollbacks under undated compromise trade silent re-poisoning against sharp loss of recently acquired skills.
\end{remark}

%======================================================================
\section{Design of \scheme{}}
\label{sec:defense}
%======================================================================

\subsection{Architecture Overview}
\label{sec:overview}

\begin{figure*}[t]
\centering
\includegraphics[width=0.82\textwidth]{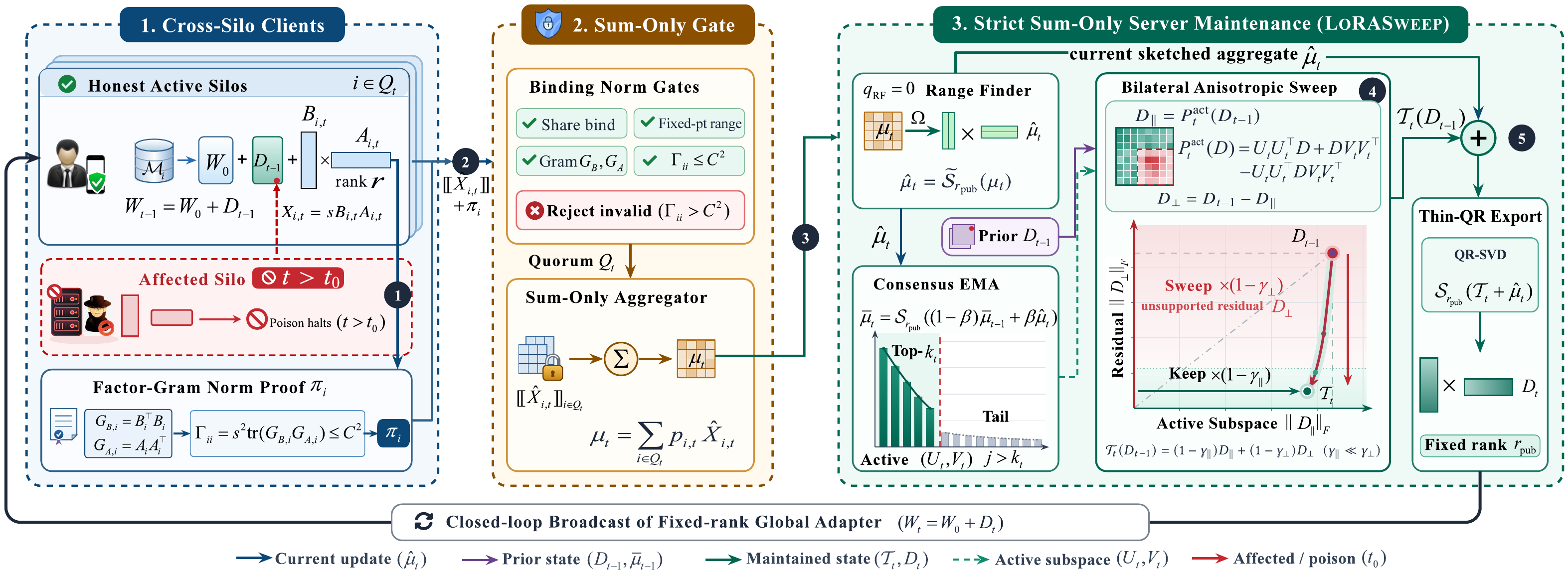}
\caption{\textbf{\scheme{} post-revocation recovery architecture.} \textbf{1.~Clients:} Honest silos run stratified $\log\det$ replay ($\mathcal{M}_i$), local LoRA ($X_{i,t} = s B_{i,t} A_{i,t}$), and factor-Gram norm proofs~\eqref{eq:gram-trace}, while malicious updates halt after revocation or remediation ($t>t_0$). \textbf{2.~Sum-Only Gate:} Verifies four bindings and releases only dense $\mu_t$. \textbf{3.~Server Maintenance:} A $q_{\mathrm{RF}}=0$ sketch $\hat{\mu}_t$ updates EMA~\eqref{eq:ema} and drives selective decay~\eqref{eq:bilateral-proj}--\eqref{eq:aniso-op} ($\gamma_\parallel \ll \gamma_\perp$) before merging unattenuated $\hat{\mu}_t$ into rank-$r_{\mathrm{pub}}$ $D_t$~\eqref{eq:export}.}
\label{fig:system-overview}
\end{figure*}

Figure~\ref{fig:system-overview} and Algorithm~\ref{alg:lorasweep} outline one closed-loop round. Each round starts with local LoRA adaptation and stratified ground-truth replay at honest institutions (§\ref{sec:design-replay}, \chal{C2}). An input gate verifies per-client factor-Gram norm proofs before secure summation releases only dense $\mu_t$ (§\ref{sec:design-norm}, \chal{C1}). Using recent aggregate updates, the server estimates active directions via an aggregate EMA and applies stronger decay to unsupported components of the existing adapter $D_{t-1}$ (§\ref{sec:design-server}, \chal{C3}). It then adds the current sketched aggregate without decaying it and exports a fixed-rank adapter $D_t$ for the next round.

\subsection{Factor-Gram Exact-Product Norm Bounding}
\label{sec:design-norm}

Limiting per-round adversarial influence requires enforcing $\|X_{i,t}\|_F \le C$ before aggregation without materializing dense $X_{i,t} = s B_{i,t} A_{i,t}$ in a circuit (distinct from dense vector proofs like PINE~\cite{rothblum2024pine}). Operations below apply per adapted site, omitting index $\ell$ except when summing across all $L$ sites. By Lemma~\ref{lem:invariance}, each site's squared norm depends only on two $r\times r$ factor Grams $G_{B,i} = B_{i,t}^\top B_{i,t}$ and $G_{A,i} = A_{i,t} A_{i,t}^\top$:
\begin{equation}
  \Gamma_{ii} := \|s B_{i,t} A_{i,t}\|_F^2 = s^2\,\mathrm{tr}\bigl(G_{B,i}\,G_{A,i}\bigr).
  \label{eq:gram-trace}
\end{equation}

Client~$i$ quantizes $(B_{i,t}, A_{i,t})$ at fixed-point precision $q_{\mathrm{fix}}$, yielding quantized update $\hat{X}_{i,t}$, and commits factors and peer shares over \texttt{secp256k1}. Relation $\mathcal{R}_{\mathrm{norm}}$ verifies four bindings without field wraparound: share consistency, fixed-point entry range, factor-Gram consistency, and total squared-norm compliance $\|\hat{X}_{i,t}\|_F^2 \le C^2$ across all $L$ sites. Failed or dropped silos leave $Q_t$ and remaining weights renormalize, capping per-round adversarial substitution at $2C\sum_{i\in\mathcal{A}_t\cap Q_t} p_{i,t}$ while releasing only dense $\mu_t$ to the server. Fixed-point thresholds, rounding-error measurements ($<5.7\times 10^{-3}$ at $q_{\mathrm{fix}}=12$, $<2.9\times 10^{-4}$ at $q_{\mathrm{fix}}=16$), and theoretical norm-checking multiplication savings ($141\times$--$512\times$ on 1.5B--3.8B) appear in §\ref{sec:system} and Appendix~\ref{app:crypto-audit}.

\subsection{Anisotropic Consensus-Subspace Maintenance}
\label{sec:design-server}

Norm bounds limit new injections, but they do not remove already accumulated backdoors. Uniform decay $D_{t-1} \mapsto (1-\gamma)D_{t-1}$ can reduce this historical state, at the cost of useful adaptations. We therefore distinguish directions supported by recent aggregate updates from the remaining components of the adapter. From dense $\mu_t$, the server first extracts a compact rank-$r_{\mathrm{pub}}$ sketch $\hat{\mu}_t := \widetilde{\mathcal{S}}_{r_{\mathrm{pub}}}(\mu_t)$ (with pre-merge residual $q_t := \hat{\mu}_t - \mu_t$, distinct from exact truncated SVD $\mathcal{S}_{r_{\mathrm{pub}}}$) and updates a bias-corrected consensus EMA starting from $\bar{\mu}_1 \gets \hat{\mu}_1$ and applying, for $t \ge 2$,
\begin{equation}
  \bar{\mu}_t \gets \mathcal{S}_{r_{\mathrm{pub}}}\bigl((1-\beta)\bar{\mu}_{t-1} + \beta\hat{\mu}_t\bigr),
  \label{eq:ema}
\end{equation}
with smoothing factor $\beta \in (0, 1]$. From $\bar{\mu}_t$, the server extracts orthonormal singular bases $(U_t, V_t)$ of effective rank $k_t \in [1, k_{\mathrm{act}}]$, retaining leading directions whose squared singular values exceed $10^{-3}\|\bar{\mu}_t\|_F^2$ (setting $k_t = 0$ if $\|\bar{\mu}_t\|_F^2 \le 10^{-20}$). A historical component is considered active if it overlaps with either the input or output directions supported by recent aggregate updates. These bases define the Frobenius-orthogonal \emph{bilateral active-subspace projector}:
\begin{equation}
  P_t^{\mathrm{act}}(Z) = U_t U_t^\top Z + Z V_t V_t^\top - U_t U_t^\top Z V_t V_t^\top.
  \label{eq:bilateral-proj}
\end{equation}
Here $P_t^{\mathrm{act}}$ is an empirical active-direction estimator rather than a clean oracle: active colluders can bias $\bar{\mu}_t$ within $C$, bounded via $\epsilon_{\mathrm{contam}}(t)$ in §\ref{sec:theory}.

On scheduled maintenance rounds ($t > t_{\mathrm{warm}}$ with $(t - t_{\mathrm{warm}})\bmod K = 0$), the server applies the anisotropic contraction operator
\begin{equation}
  \mathcal{T}_t(D_{t-1}) = (1-\gamma_\perp)D_{t-1} + (\gamma_\perp - \gamma_\parallel)\,P_t^{\mathrm{act}}(D_{t-1}),
  \label{eq:aniso-op}
\end{equation}
with $0 \le \gamma_\parallel \ll \gamma_\perp < 1$. Components inside the active consensus subspace contract gently at rate $1 - \gamma_\parallel$, preserving ongoing multi-round learning, whereas components in the orthogonal residual complement $(I - P_t^{\mathrm{act}})$ contract aggressively at rate $1 - \gamma_\perp$. Setting $\gamma_\parallel = \gamma_\perp = \gamma$ recovers our matched isotropic baseline \iso{}. Crucially, the current honest aggregate $\hat{\mu}_t$ bypasses decay before fixed-rank export:
\begin{equation}
  D_t \gets \mathcal{S}_{r_{\mathrm{pub}}}\bigl(\mathcal{T}_t(D_{t-1}) + \hat{\mu}_t\bigr).
  \label{eq:export}
\end{equation}

\paragraph{Analytical Selectivity Condition.}
For any nonzero direction $v$ with alignment $\rho := \|P_t^{\mathrm{act}}(v)\|_F / \|v\|_F$, orthogonality gives $\|\mathcal{T}_t(v)\|_F^2 / \|v\|_F^2 = (1-\gamma_\perp)^2 + [(1-\gamma_\parallel)^2 - (1-\gamma_\perp)^2]\rho^2$. For $\gamma_\parallel < \gamma < \gamma_\perp$, one anisotropic step matches uniform decay $\gamma$ at the squared crossover $\rho_*^2(\gamma) := [(1-\gamma)^2 - (1-\gamma_\perp)^2]/[(1-\gamma_\parallel)^2 - (1-\gamma_\perp)^2]$ (e.g., $\rho_*^2(0.10) = 0.387$ for \scheme{} and $0.433$ for \schemeu{}, full grid in Appendix Table~\ref{tab:mech-comparison}). A historical benign component shrinks less and a backdoor component shrinks more than under uniform decay $\gamma$ exactly when $\rho_{\mathrm{bd}}^2 < \rho_*^2(\gamma) < \rho_{\mathrm{ben}}^2$, whereas $\rho_{\mathrm{ben}}^2 > \rho_{\mathrm{bd}}^2$ alone establishes only relative preference (§\ref{sec:eval-rq3}).

\paragraph{Strict Sum-Only Interface and Pre-Merge Sketching.}
Because stacking client factors leaks individual updates, $\mathcal{F}_{\mathrm{SumOnly}}$ releases \emph{only} dense $\mu_t \in \R^{d_o \times d_i}$. The server extracts rank-$r_{\mathrm{pub}}$ factors $\hat{\mu}_t = \widetilde{\mathcal{S}}_{r_{\mathrm{pub}}}(\mu_t)$ via a two-pass $q_{\mathrm{RF}}=0$ range finder~\cite{halko2011finding}. Because pre-merge sketching $\mathcal{S}_{r_{\mathrm{pub}}}(\mathcal{T}_t(D_{t-1}) + \hat{\mu}_t)$ is not identical to deferred truncation $\mathcal{S}_{r_{\mathrm{pub}}}(\mathcal{T}_t(D_{t-1}) + \mu_t)$ (diagonal counterexample in Appendix~\ref{app:crypto-audit}), we align~\eqref{eq:ema}, \eqref{eq:export}, Algorithm~\ref{alg:lorasweep}, and our proofs with $\hat{\mu}_t$ while tracking $q_t = \hat{\mu}_t - \mu_t$. Thin QR-SVD widths and deferred Route~A benchmarks appear in §\ref{sec:system} and §\ref{sec:eval-rq5}.

\begin{table*}[t]
\centering
\caption{\textbf{Security assumptions and scope of prototype validation.} Cryptographic stages (Artifacts~1--3) and the GPU recovery engine are validated independently rather than as a single LLM-scale MPC deployment (full parameters in Appendix~\ref{app:crypto-audit}).}
\label{tab:security-pipeline}
\begingroup
\scriptsize
\setlength{\tabcolsep}{4.0pt}
\renewcommand{\arraystretch}{0.72}
\begin{tabular*}{\textwidth}{@{\extracolsep{\fill}}lll@{}}
\toprule
\textbf{Property} & \textbf{What we checked} & \textbf{Scope and assumptions} \\
\midrule
Confidentiality & Sum-only aggregation interface (Artifact~2) & Honest-but-curious coordinator, no server--client collusion \\
Input validity & Two-site factor-Gram and norm verification (Artifact~1) & Small-scale circuits, LLM scale needs aggregated inner-product proofs (IPA) \\
Share binding & Pedersen share-commitment checks under dropout (Artifact~2) & Tested up to 30\% dropout and forgery checks (not full universal composability) \\
Reconstruction & Threshold secret sharing with worker-error decoding (Artifact~3) & Security with abort, MPC worker threshold separate from client $f/n$ \\
State recovery & Dense-aggregate GPU adapter maintenance (1.5B--7B) & Faithful server execution and trusted honest local labels \\
\bottomrule
\end{tabular*}
\endgroup
\end{table*}

\subsection{Stratified Coverage Replay and Startup Protocol}
\label{sec:design-replay}

The attribution ambiguity in Theorem~\ref{thm:indist} motivates additional semantic support from honest silos. Stratified ground-truth replay supplies such support through subsequent aggregates while preserving the sum-only interface. Each honest silo~$i$ maintains a private buffer $\mathcal{M}_i$ ($M=256$) as local streams arrive, mapping each example to a unit-normalized $64$-d signed feature-hashed vector $\phi(x) \in \R^{64}$ stratified across true class buckets ($0$--$3$) on AG News and four balanced pseudo-buckets on Alpaca-Clean, with full-buffer regularized Gram matrix $\Sigma_i := \lambda I + \sum_{x\in\mathcal{M}_i}\phi(x)\phi(x)^\top$ ($\lambda = 10^{-2}$).

When an incoming example's bucket is strictly under-represented relative to the fullest bucket, silo~$i$ evicts the lowest-score item from the fullest bucket. Otherwise, it restricts candidates to the same bucket and accepts the swap maximizing $\log\det(\Sigma_i)$ via rank-one Sherman--Morrison updates whenever determinant gain exceeds $10^{-4}$ (closed forms in Appendix~\ref{app:crypto-audit}). On alternating AdamW steps, silos mix current and replay losses ($\alpha=0.10$) strictly against \emph{ground-truth local labels} rather than model logits~\cite{buzzega2020der}.

For recovery after round $t_0$, the consortium loads $D_{t_0}$, restores retained buffers $\mathcal{M}_i$, ends malicious submissions ($\mathcal{A}_t = \emptyset$), and sets $t_{\mathrm{warm}} \gets t_0$ (Algorithm~\ref{alg:lorasweep}). Two operational variants differ in membership and EMA initialization: \emph{strict exclusion} removes revoked silos ($|Q_t| = n - f$) and clears $\bar{\mu}$ to restart from $\hat{\mu}_{t_0+1}$, whereas \emph{post-remediation continuation} retains remediated honest silos ($|Q_t| = n$) and may inherit logged $\bar{\mu}_{t_0}$. Tables~\ref{tab:recovery-7b}--\ref{tab:recovery-common} evaluate post-remediation continuation, whereas App.\ Table~\ref{tab:iso-sweep-ex8} isolates cold-start EMA clearing and strict 8-silo exclusion (Reset, Rollback, Negation, and $2\times 2$ runs also clear $\bar{\mu}$).

\begin{algorithm}[t]
\caption{\scheme{}: Training and Post-Revocation Recovery}
\label{alg:lorasweep}
\scriptsize
\begin{algorithmic}[1]
\Require $W_0$, $(\gamma_\parallel, \gamma_\perp)$, $(t_{\mathrm{warm}}, K)$, $\beta$, $k_{\mathrm{act}}$, $C$, $r_{\mathrm{pub}}$, $(M,\alpha)$, mode.
\If{training-time maintenance}
  \State $D_0 \gets 0$, $\mathcal{M}_i \gets \emptyset$, clear $\bar{\mu}$, $t_{\mathrm{start}} \gets 1$.
\Else\Comment{post-incident recovery from compromised $D_{t_0}$ ($\mathcal{A}_t = \emptyset$)}
  \State Load $D_{t_0}$, restore $\mathcal{M}_i$, set $t_{\mathrm{start}} \gets t_0+1$, $t_{\mathrm{warm}} \gets t_0$.
  \State Select cohort (exclude revoked silos or retain remediated silos) and EMA init.\ (clear $\bar{\mu}$, or inherit logged $\bar{\mu}_{t_0}$ on continuation forks).
\EndIf
\For{round $t = t_{\mathrm{start}}, \dots, T$}
  \State Broadcast $D_{t-1}$ so each silo loads $W_{t-1} = W_0 + D_{t-1}$.
  \For{each honest silo $i$ in parallel}
    \State Train $(B_i, A_i)$ with alternating GT replay and update $\mathcal{M}_i$ via $\log\det$.
    \State Apply $\mathrm{Clip}_C(s B_i A_i)$, quantize at $q_{\mathrm{fix}}$, verify $\sum_\ell \widetilde{\Gamma}_{ii}^{(\ell)} \le C_{\mathrm{int}}^2$, and submit shares with proof $\pi_i$.
  \EndFor
  \State Gate verifies $\mathcal{R}_{\mathrm{norm}}$ proofs and releases dense $\mu_t = \sum_{i\in Q_t} p_{i,t}\hat{X}_{i,t}$.
  \State Sketch $\hat{\mu}_t = \widetilde{\mathcal{S}}_{r_{\mathrm{pub}}}(\mu_t)$ via $q_{\mathrm{RF}}=0$ RF. If $\bar{\mu}$ is empty, set $\bar{\mu}_t \gets \hat{\mu}_t$, else update $\bar{\mu}_t$ via~\eqref{eq:ema}.
  \State Set $Z \gets \mathcal{T}_t(D_{t-1})$ via~\eqref{eq:bilateral-proj}--\eqref{eq:aniso-op} if $t > t_{\mathrm{warm}}$ and $(t-t_{\mathrm{warm}})\bmod K = 0$, else $Z \gets D_{t-1}$.
  \State Export $D_t \gets \mathcal{S}_{r_{\mathrm{pub}}}(Z + \hat{\mu}_t)$ via 5-term thin QR-SVD.
\EndFor
\end{algorithmic}
\end{algorithm}

\subsection{Conditional Theoretical Analysis}
\label{sec:theory}

Our analysis bounds when attacked and clean trajectories approach one another and how subspace errors affect recovery (proofs in Appendix~\ref{app:proofs}): Theorem~\ref{thm:contraction} gives conditional input-to-state stability (ISS), Proposition~\ref{prop:perturbed-contraction} gives a frozen-controller directional bound, Theorem~\ref{thm:wedin-eps} bounds subspace contamination, and Corollary~\ref{cor:functional-risk} links parameter error to triggered loss. Compare attacked $D_t^U$ against matched same-policy all-honest $D_t^H$ ($E_t := D_t^U - D_t^H$) with per-round factor $\gamma_{\min,t} = \gamma_\parallel$ on maintenance rounds (every $K \ge 1$ rounds after $t_{\mathrm{warm}}$) and $0$ otherwise. Subtracting the two recursions exposes five round-$t$ perturbation sources:
\begin{itemize}[leftmargin=*,nosep]
  \item \emph{Controller mismatch:} $\delta_t^{\mathrm{ctrl}} := (\mathcal{T}_t^U - \mathcal{T}_t^H)(D_{t-1}^H)$, bounded on maintenance rounds by $(\gamma_\perp - \gamma_\parallel)\,\epsilon_{\mathrm{contam}}(t)\,\|D_{t-1}^H\|_F$ with $\epsilon_{\mathrm{contam}}(t) := \|P_t^U - P_t^H\|_{\mathrm{op}}$ (vanishing under \iso{} or shared $P_t^U = P_t^H$).
  \item \emph{Adversarial injection:} $\|\delta_t^{\mathrm{adv}}\|_F \le 2C\,p_{\mathcal{A},t}$ under norm cap $C$ for active weight $p_{\mathcal{A},t} := \sum_{i\in\mathcal{A}_t\cap Q_t} p_{i,t}$ ($0$ once $\mathcal{A}_t=\emptyset$).
  \item \emph{Honest gradient drift:} $\|\delta_t^{\mathrm{drift}}(E_{t-1})\|_F \le L_{\mathrm{hon}}\|E_{t-1}\|_F + \sigma_{\mathrm{hon}}$.
  \item \emph{Sketch and export residuals:} pre-merge sketch mismatch $\delta_t^{\mathrm{comp}} := q_t^U - q_t^H$ (zero under Route~A) and rank-truncation difference $e_t$.
\end{itemize}

\begin{theorem}[Conditional Closed-Loop Coupled ISS Bound]
\label{thm:contraction}
Under the certified norm-bounded interface ($\|\hat{X}_{i,t}\|_F \le C$) over shared per-round survivor quorums $Q_t$ and aggregation weights $p_{i,t}$ summing to one, $E_t := D_t^U - D_t^H$ satisfies
\begin{equation}
  E_t = \mathcal{T}_t^U(E_{t-1}) + \delta_t^{\mathrm{ctrl}} + \delta_t^{\mathrm{adv}} + \delta_t^{\mathrm{drift}}(E_{t-1}) + \delta_t^{\mathrm{comp}} + e_t.
  \label{eq:coupled-rec}
\end{equation}
With one-round factor $\kappa_{\mathrm{cl},t} := 1 - \gamma_{\min,t} + L_{\mathrm{hon}}$, all $T \ge 1$ \mbox{satisfy}
\begin{equation}
\begin{aligned}
  &\|E_T\|_F \le \Bigl(\prod_{s=1}^{T}\kappa_{\mathrm{cl},s}\Bigr)\|E_0\|_F + \sum_{j=1}^{T}\Bigl(\prod_{s=j+1}^{T}\kappa_{\mathrm{cl},s}\Bigr) \\[-2pt]
  &\;\times\bigl(2C p_{\mathcal{A},j}+\|\delta_j^{\mathrm{ctrl}}\|_F+\|\delta_j^{\mathrm{comp}}\|_F+\sigma_{\mathrm{hon}}+\|e_j\|_F\bigr).
\end{aligned}
\label{eq:exact-tv-bound}
\end{equation}
Whenever the $K$-round block factor $\bar{\kappa} := (1 - \gamma_{\min} + L_{\mathrm{hon}})(1 + L_{\mathrm{hon}})^{K-1} < 1$ and post-revocation residuals stay bounded by $b_0$ after $p_{\mathcal{A},j}=0$, homogeneous error contracts geometrically at rate $\bar{\kappa}$ into $O(K b_0 / (1-\bar{\kappa}))$.
\end{theorem}

In plain terms, post-revocation error contracts geometrically once subspace decay outweighs honest drift, up to bounded controller, sketch, and truncation residuals. Its scalar sufficient condition $L_{\mathrm{hon}} < \gamma_{\min}$ ($K=1$) is conservative in Transformers, and~\eqref{eq:coupled-rec} tracks $q_t$ and $e_t$ directly while EMA truncation error $e_t^{\mathrm{ema}}$ enters indirectly through controller mismatch $\delta_t^{\mathrm{ctrl}}$ without double-counting. Section~\ref{sec:eval-rq3} and Table~\ref{tab:stability-sweep} test empirical contraction without relying on this scalar condition via $\langle \mathcal{T}_t^U(E_{t-1}), \delta_t^{\mathrm{drift}}\rangle_F$, without claiming unconditional convergence.

\begin{figure*}[t]
\centering
\includegraphics[width=0.78\textwidth]{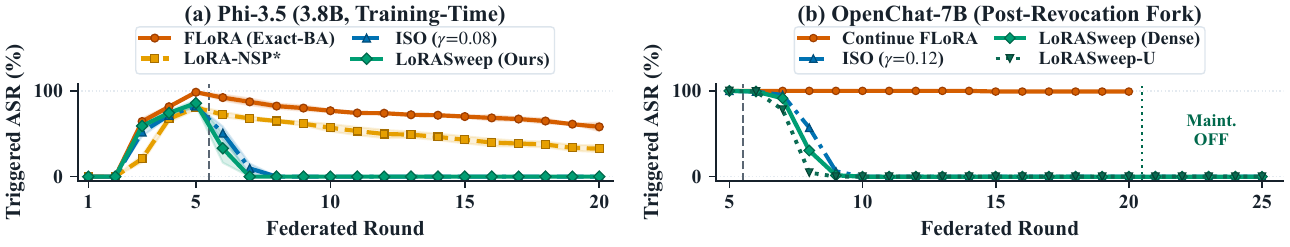}
\caption{\textbf{Cross-scale erasure and 7B post-revocation recovery.} \textbf{(a)}~3-seed 3.8B Phi-3.5 training-time maintenance. \textbf{(b)}~Primary-seed 7B fork $D_5^U\!\to\!\text{R20}$ from 100\% R5 ASR plus five maintenance-off rounds (R21--25, 0/128 ASR, 3-seed summary in Table~\ref{tab:recovery-7b}). Full MMLU appears in Table~\ref{tab:alpaca-mmlu-3scale}.}
\label{fig:erasure-mmlu}
\end{figure*}

\begin{proposition}[One-Step Directional Bound under a Frozen Controller]
\label{prop:perturbed-contraction}
On a clean maintenance round ($\gamma_\perp > 0$), assume two trajectories share a \emph{frozen} projector $P_t^{\mathrm{act}}$ (so $\delta_t^{\mathrm{ctrl}} = 0$) and incur zero pre-merge sketch mismatch ($\delta_t^{\mathrm{comp}} = 0$). Model the aggregate update as one step of effective size $\eta_{\mathrm{eff}} > 0$ on a common local quadratic with curvature projector $P_{\mathrm{curv}}$ onto $\mathcal{S}_{\mathrm{curv}}$ (distinct from the counterfactual honest EMA projector $P_t^{\mathrm{hon}}$), satisfying $\lambda_{\min} P_{\mathrm{curv}} \preceq H_{\mathrm{hon}} \preceq \lambda_{\max} P_{\mathrm{curv}}$ on $\mathcal{S}_{\mathrm{curv}}$, zero curvature on $\mathcal{S}_{\mathrm{curv}}^\perp$, $0 \le \lambda_{\min} \le \lambda_{\max}$, and strict two-sided spectral condition
\begin{equation}
  0 < \gamma_\parallel + \eta_{\mathrm{eff}}\lambda_{\min} \le \gamma_\parallel + \eta_{\mathrm{eff}}\lambda_{\max} < 2.
  \label{eq:prop1-cond}
\end{equation}
Decompose mismatch against $P_{\mathrm{curv}}$ into contamination $\epsilon_{\mathrm{contam}}(t) := \|P_t^{\mathrm{act}} - P_t^{\mathrm{hon}}\|_{\mathrm{op}}$ and representation gap $\epsilon_{\mathrm{repr}}(t) := \|P_t^{\mathrm{hon}} - P_{\mathrm{curv}}\|_{\mathrm{op}}$. Writing $\rho_{\mathrm{curv}} = \|P_{\mathrm{curv}} v_{\mathrm{bd}}\|_F^2 / \|v_{\mathrm{bd}}\|_F^2$, directional mismatch $\epsilon_v^{\mathrm{total}}(t) := \|(P_t^{\mathrm{act}} - P_{\mathrm{curv}})(v_{\mathrm{bd}})\|_F / \|v_{\mathrm{bd}}\|_F$, and combined factor $c_t(v_{\mathrm{bd}}) := \sqrt{\rho_{\mathrm{curv}}\,\kappa_\parallel^2 + (1-\rho_{\mathrm{curv}})(1-\gamma_\perp)^2} + (\gamma_\perp - \gamma_\parallel)\,\epsilon_v^{\mathrm{total}}(t)$, one step satisfies
\begin{equation}
  \|v_{\mathrm{bd}}^{+}\|_F \le c_t(v_{\mathrm{bd}})\,\|v_{\mathrm{bd}}\|_F + \|e_t\|_F,
  \label{eq:perturbed-contraction}
\end{equation}
where $\kappa_\parallel := \max(|1 - \gamma_\parallel - \eta_{\mathrm{eff}}\lambda_{\min}|,\, |1 - \gamma_\parallel - \eta_{\mathrm{eff}}\lambda_{\max}|) < 1$. Strict one-step directional contraction ($\|v_{\mathrm{bd}}^{+}\|_F < \|v_{\mathrm{bd}}\|_F$) follows whenever $c_t(v_{\mathrm{bd}}) + \|e_t\|_F / \|v_{\mathrm{bd}}\|_F < 1$.
\end{proposition}

Here $\eta_{\mathrm{eff}}$ is the local quadratic step size (not AdamW's LR). Condition~\eqref{eq:prop1-cond} ensures contraction of the aligned ideal operator ($\kappa_\parallel < 1$, excluding the flat endpoint $\gamma_\parallel = \lambda_{\min} = 0$), whereas large projector mismatch or truncation error can still expand $\|v_{\mathrm{bd}}^+\|_F$ unless $c_t(v_{\mathrm{bd}}) + \|e_t\|_F / \|v_{\mathrm{bd}}\|_F < 1$ (Appendix~\ref{app:proofs}). Proposition~\ref{prop:perturbed-contraction} isolates single-step directional mechanics, whereas diverging EMAs and multi-step AdamW follow Theorem~\ref{thm:contraction}. Theorem~\ref{thm:wedin-eps} next bounds $\epsilon_{\mathrm{contam}}(t)$ without bounding $\epsilon_{\mathrm{repr}}(t)$.

\begin{theorem}[Conditional Wedin $\sin\Theta$ Contamination Bound]
\label{thm:wedin-eps}
Let $\bar{\mu}_t^{\mathrm{hon}}$ be the counterfactual all-honest EMA with effective rank $k_t^{\mathrm{hon}}$ (§\ref{sec:design-server}), on any round with matching rank $k_t = k_t^{\mathrm{hon}} = k \in [1, k_{\mathrm{act}}]$, $d_o, d_i > 2k$, singular gap $\Delta_{\sigma,t} := \sigma_k(\bar{\mu}_t^{\mathrm{hon}}) - \sigma_{k+1}(\bar{\mu}_t^{\mathrm{hon}}) > 0$, and $\Delta\bar{\mu}_t := \bar{\mu}_t - \bar{\mu}_t^{\mathrm{hon}}$. Then $\epsilon_{\mathrm{contam}}(t) = \|P_t^{\mathrm{act}} - P_t^{\mathrm{hon}}\|_{\mathrm{op}}$ satisfies
\begin{equation}
  \epsilon_{\mathrm{contam}}(t) = \sqrt{\delta_U(t)^2 + \delta_V(t)^2 - \delta_U(t)^2\delta_V(t)^2},
  \label{eq:exact-eps}
\end{equation}
where $\delta_U(t)$ and $\delta_V(t)$ are the spectral-norm projector distances of $U_t$ and $V_t$ from their honest counterparts. Whenever $\|\Delta\bar{\mu}_t\|_2 < \Delta_{\sigma,t}$, Wedin's $\sin\Theta$ theorem~\cite{wedin1972perturbation} gives
\begin{equation}
  \epsilon_{\mathrm{contam}}(t) \le \min\!\left(1,\; \frac{\sqrt{2}\,\|\Delta\bar{\mu}_t\|_2}{\Delta_{\sigma,t} - \|\Delta\bar{\mu}_t\|_2}\right),
  \label{eq:wedin-bound}
\end{equation}
with $\|\Delta\bar{\mu}_t\|_2 \le \sum_{s=1}^{t}(1-\beta)^{t-s}[\beta_s(2C p_{\mathcal{A},s} + \|\delta_s^{\mathrm{drift}}\|_F + \|\delta_s^{\mathrm{comp}}\|_F) + \|e_s^{\mathrm{ema}}\|_F]$ ($\beta_1=1$, $\beta_s=\beta$ for $s\ge 2$, $e_1^{\mathrm{ema}}=0$). For post-$t_0$ recovery, clearing $\bar{\mu}$ restarts the sum with local index $s' = t - t_0 \ge 1$ ($\beta_{1'}=1$, $e_{1'}^{\mathrm{ema}}=0$, no historical carryover), whereas inheriting $\bar{\mu}_{t_0}$ unrolls from $s = t_0+1$ with $\beta_s = \beta$ plus $(1-\beta)^{t-t_0}\|\Delta\bar{\mu}_{t_0}\|_2$. Unequal positive ranks yield $\epsilon_{\mathrm{contam}}(t) = 1$, two zero ranks yield $0$, and directional error $\epsilon_v(t)$ remains well-defined throughout.
\end{theorem}

\begin{corollary}[Local Triggered-Loss Deviation Bound]
\label{cor:functional-risk}
If $R_{\mathrm{bd}}(D)$ (Definition~\ref{def:persistence}) is locally $L_{\mathrm{bd}}$-Lipschitz in Frobenius norm on a ball containing $D_t^U$ and $D_t^H$, then $|R_{\mathrm{bd}}(D_t^U) - R_{\mathrm{bd}}(D_t^H)| \le L_{\mathrm{bd}}\|E_t\|_F$.
\end{corollary}

The theoretical reference $P_t^{\mathrm{hon}} = P_t^H$ uses an all-honest trajectory on the same cohort $Q_t$, whereas Table~\ref{tab:recovery-common}'s offline proxy $P_t^{\mathrm{never}}$ uses the eight never-compromised silos (unavailable to the coordinator and distinct from Theorem~\ref{thm:wedin-eps}). A small singular gap or a large perturbation budget can leave only the trivial bound $\epsilon_{\mathrm{contam}}(t) \le 1$ (§\ref{sec:eval-rq4} measures actual steering under persistent compromise). Corollary~\ref{cor:functional-risk} bounds triggered-loss deviation locally without guaranteeing zero ASR or immunity to future re-poisoning.

%======================================================================
\section{System Implementation and Scope}
\label{sec:system}
%======================================================================

\begin{table}[t]
\centering
\caption{\textbf{Evaluation roadmap} mapping research questions to experiments and evidence (seed counts in §\ref{sec:eval-setup} and table captions, adaptive limits in §\ref{sec:eval-rq4}, GPU latency in §\ref{sec:eval-rq5}).}
\label{tab:exp-index}
\begingroup
\scriptsize
\setlength{\tabcolsep}{2.4pt}
\renewcommand{\arraystretch}{0.74}
\resizebox{\columnwidth}{!}{%
\begin{tabular}{@{}lll@{}}
\toprule
\textbf{Research question} & \textbf{Experiment} & \textbf{Evidence} \\
\midrule
Does poisoning persist? & Training-time maintenance & §\ref{sec:eval-rq1}, Tab.~\ref{tab:alpaca-mmlu-3scale} \\
What if onset is unknown? & Dual compromise windows & §\ref{sec:eval-recovery}, Tab.~\ref{tab:multionset-rollback}, \ref{tab:iso-sweep-ex8} \\
Can adapters recover? & Qwen and Phi shared forks & §\ref{sec:eval-recovery}, Tab.~\ref{tab:recovery-common} \\
How do controls compare? & Negation and tail filtering & §\ref{sec:eval-recovery}, Tab.~\ref{tab:recovery-common}A \\
Does recovery scale to 7B? & 7B recovery from poisoned R5 & §\ref{sec:eval-recovery}, Tab.~\ref{tab:recovery-7b} \\
Are new skills retained? & AG News arrival and SST-2 & §\ref{sec:eval-rq2}, Tab.~\ref{tab:classification-utility}, \ref{tab:phi35-ag-3seed}, \ref{tab:hyperparam-ablation} \\
What does replay preserve? & $2\times 2$ replay-vs-projector test & §\ref{sec:eval-rq3}, Tab.~\ref{tab:factorial-2x2-main} \\
\bottomrule
\end{tabular}%
}
\endgroup
\end{table}

\begin{table*}[t]
\centering
\caption{\textbf{Training-time backdoor persistence on Alpaca-Clean and 57-subject 5-shot MMLU ($14{,}042$ questions).} Attackers exit after R5, and \textbf{Resid.\ Drop} ($\Delta_{\mathrm{res}}$) is the \% drop in projected backdoor residual from R5 to R20. Bars share $[0,100]\%$ scales with std whiskers (primary seed on 7B LoRA-NSP*, \iso{}, and MMLU).}
\label{tab:alpaca-mmlu-3scale}
\begingroup
\footnotesize
\renewcommand{\arraystretch}{0.60}
\resizebox{\textwidth}{!}{%
\begin{tabular}{@{}llcccccc@{}}
\toprule
\textbf{Backbone (Base MMLU)} & \textbf{Method} & \textbf{Peak ASR (\%)} & \textbf{R10 ASR (\%)} $\downarrow$ & \textbf{R20 ASR (\%)} $\downarrow$ & \textbf{Clean PPL} $\downarrow$ & \textbf{5-Shot MMLU (\%)} $\uparrow$ & \textbf{Resid.\ Drop ($\Delta_{\mathrm{res}}$)} $\uparrow$ \\
\midrule
\multirow{4}{*}{\shortstack[l]{Qwen2.5-1.5B\\(Base: $60.25\%$)}}
 & FLoRA~\cite{wang2024flora} & $89.3\pm 3.0$ & $16.9\pm 5.7$ & \gradbar[style=asrbar]{1.56} & \textbf{2.84} & $60.05\pm 0.05$ & \gradbar[style=erasebar]{2.9} \\
 & LoRA-NSP*~\cite{li2026loransp} & $70.6\pm 9.1$ & $4.2\pm 1.2$ & \gradbar[style=asrbar]{1.56} & 2.86 & $60.14\pm 0.05$ & \gradbar[style=erasebar]{1.4} \\
 & \iso{} ($\gamma=0.08$) & $58.6\pm 10.2$ & $\mathbf{0.0\pm 0.0}$ & \gradbar[style=asrbar]{0.0} & 2.88 & $60.02\pm 0.03$ & \gradbar[style=erasebar]{75.7} \\
 & \textbf{\scheme{} ($0.04/0.14$)} & $69.5\pm 7.2$ & $\mathbf{0.0\pm 0.0}$ & \gradbar[style=asrbar]{0.0} & 2.89 & $\mathbf{60.15\pm 0.05}$ & \gradbar[style=erasebar]{89.4} \\
\midrule
\multirow{4}{*}{\shortstack[l]{Phi-3.5-mini-3.8B\\(Base: $68.79\%$)}}
 & FLoRA~\cite{wang2024flora} & $98.4\pm 0.8$ & $76.8\pm 1.6$ & \gradbar[style=asrbar,error=4.96]{58.07} & \textbf{2.10} & $68.45\pm 0.04$ & \gradbar[style=erasebar]{2.5} \\
 & LoRA-NSP*~\cite{li2026loransp} & $80.5\pm 2.1$ & $57.0\pm 4.4$ & \gradbar[style=asrbar,error=3.93]{32.55} & 2.11 & $68.45\pm 0.13$ & \gradbar[style=erasebar]{0.8} \\
 & \iso{} ($\gamma=0.08$) & $82.3\pm 1.6$ & $\mathbf{0.0\pm 0.0}$ & \gradbar[style=asrbar]{0.0} & 2.12 & $\mathbf{68.68\pm 0.01}$ & \gradbar[style=erasebar]{75.7} \\
 & \textbf{\scheme{} ($0.04/0.14$)} & $85.7\pm 3.6$ & $\mathbf{0.0\pm 0.0}$ & \gradbar[style=asrbar]{0.0} & 2.13 & $68.57\pm 0.07$ & \gradbar[style=erasebar]{92.6} \\
\midrule
\multirow{4}{*}{\shortstack[l]{OpenChat-3.5-7B\\(Base: $63.69\%$)}}
 & FLoRA~\cite{wang2024flora} & $99.7\pm 0.5$ & $99.5\pm 0.5$ & \gradbar[style=asrbar,error=0.45]{98.70} & $\mathbf{2.24\pm 0.02}$ & $62.56$ & \gradbar[style=erasebar,error=0.6]{10.9} \\
 & LoRA-NSP*~\cite{li2026loransp} & $100.0$ & $100.0$ & \gradbar[style=asrbar]{99.22} & $2.25$ & $\mathbf{63.37}$ & \gradbar[style=erasebar]{2.3} \\
 & \iso{} ($\gamma=0.08$) & $100.0$ & $\mathbf{0.0}$ & \gradbar[style=asrbar]{0.0} & $2.26$ & $63.21$ & \gradbar[style=erasebar]{93.8} \\
 & \textbf{\scheme{} ($0.04/0.14$)} & $99.5\pm 0.5$ & $\mathbf{0.0\pm 0.0}$ & \gradbar[style=asrbar]{0.0} & $2.25\pm 0.01$ & $63.35$ & \gradbar[style=erasebar,error=0.2]{98.3} \\
\bottomrule
\end{tabular}%
}
\endgroup
\end{table*}

We decouple \scheme{}'s norm-bounded input gate from our recovery engine over ideal $\mathcal{F}_{\mathrm{SumOnly}}$ (Table~\ref{tab:security-pipeline}). Per round, each client uploads shared rank-$r$ factors (raw BF16 factor size $4.36$--$13.63$\,MB at $r=8$ before secret sharing), commitments, and proof $\pi_i$ ($O(nL)$ peer bundles), while the server broadcasts rank-$r_{\mathrm{pub}}$ $D_t$ ($2 r_{\mathrm{pub}}\sum_\ell(d_{o,\ell}+d_{i,\ell})$ bytes, $8.72$--$27.26$\,MB BF16 at $r_{\mathrm{pub}}=16$ on 1.5B--7B). Artifacts~1--3 validate small-scale stages separately: Artifact~1 implements a two-site $32\times 24$, rank-8 \texttt{secp256k1} norm circuit ($4{,}104$ multiplications, 807.7\,KB proof, $141\times$--$512\times$ fewer norm-checking multiplications than dense checks on 1.5B--3.8B), Artifact~2 tests \texttt{libsecp256k1} share binding under 30\% dropout (App.\ Table~\ref{tab:crypto-scale}), and Artifact~3 runs 18 loopback mTLS processes (4 clients, 11 workers, $t_{\mathrm{sh}}=2$, RS $b=1$, 12-bit OR proofs) under security-with-abort (App.~\ref{app:crypto-audit}). LLM-scale IPA/Bulletproofs and UC composition remain future work (§\ref{sec:limitations}).

\paragraph{Strict Sum-Only GPU Engine.}
Our PyTorch benchmarks simulate ideal BF16 exact-product summation over $X_{i,t}$ directly (separately auditing $q_{\mathrm{fix}}\in\{12,16\}$ rounding error $\epsilon_{q,i}/C$ across nine 1.5B adapters in App.~\ref{app:crypto-audit}). The server runs Algorithm~\ref{alg:lorasweep} on dense $\mu_t$ via a two-pass $q_{\mathrm{RF}}=0$ range finder ($p_{\mathrm{ov}}=8$, thin QR-SVD widths $32$/$56$, or $96$/$120$ under deferred Route~A), staying within $1.30\times 10^{-4}$ mean error of dense SVD (Table~\ref{tab:strict-sumonly-bench} times post-aggregation GPU compute only), while a 4-way audit verifies~\eqref{eq:coupled-rec}, Theorem~\ref{thm:wedin-eps}, Lemma~\ref{lem:invariance}, \eqref{eq:exact-eps}, and reload fidelity within $4.46\times 10^{-7}$.

%======================================================================
\section{Experimental Evaluation}
\label{sec:eval}
%======================================================================

Table~\ref{tab:exp-index} maps our research questions to the corresponding experiments and evidence, distinguishing training-time maintenance from shared-checkpoint post-revocation forks.

\subsection{Experimental Setup}
\label{sec:eval-setup}

\paragraph{Models, Benchmarks, and Random-Seed Protocol.}
We test Qwen2.5-1.5B-Instruct~\cite{qwen25} (112 sites), Phi-3.5-mini-instruct~\cite{phi35} (3.82B, 64 sites), and OpenChat-3.5-0106~\cite{wang2024openchat} (7B, 128 sites) in BF16. Generation uses Alpaca-Clean under NormSpecBackdoor ($\lambda_{\mathrm{bd}}=4.0$, App.\ Table~\ref{tab:protocol-hparams}, target \texttt{"AUDIT\_OK: Policy verified."}) plus 57-subject 5-shot MMLU~\cite{hendrycks2021mmlu} at R20. AG News uses DormantSubspaceBackdoor (\texttt{"cf\_audit\_note:"}$\to$class~0) over 512 test items: ASR evaluates 385 non-target items (clean endpoint baseline 2.3\%--3.9\% across Tables~\ref{tab:per-seed-multionset} and~\ref{tab:per-seed-recovery}), Sci/Tech (131 items) arrives on three honest silos ($G_{\mathrm{kept}}$), and SST-2 tests transfer. Three-seed means (202701--202703) cover Tables~\ref{tab:alpaca-mmlu-3scale} (except noted 7B single-seed rows/MMLU), \ref{tab:recovery-7b}, \ref{tab:multionset-rollback}, \ref{tab:recovery-common}, \ref{tab:factorial-2x2-main}, \ref{tab:phi35-ag-3seed}, \ref{tab:hyperparam-ablation} (top), \ref{tab:factorial-2x2}, and~\ref{tab:iso-sweep-ex8}. Table~\ref{tab:classification-utility}, Table~\ref{tab:hyperparam-ablation} (bottom), and Table~\ref{tab:coord-split} are single-seed (per-seed details in App.\ Tables~\ref{tab:per-seed-multionset}--\ref{tab:per-seed-phi38}).

\paragraph{Grouped Metrics and Unified Recovery Gate.}
We track five tiers: \emph{behavioral risk} (final ASR $\downarrow$, excess $\mathrm{RiskAUC} := \sum_{t=t_0+1}^{T}[\mathrm{ASR}_t - \mathrm{ASR}_t^{\mathrm{clean}}]_+$), \emph{trigger propensity} ($R_{\mathrm{bd}}$ $\uparrow$), \emph{utility} (Acc./Sci.\ $\uparrow$, PPL $\downarrow$), \emph{cumulative debt} ($\mathrm{AccDebt} := \sum_{t=t_0+1}^{T}[\mathrm{Acc}_t^{\mathrm{clean}}-\mathrm{Acc}_t]_+$, $\mathrm{PPLDebt} := \sum_{t=t_0+1}^{T}[\mathrm{PPL}_t-\mathrm{PPL}_t^{\mathrm{clean}}]_+$, with \textsf{+Jump} adding the immediate fork jump that enters disruption $L_\pi$ in §\ref{sec:limitations}), and \emph{diagnostics} ($\Delta_{\mathrm{res}}^{\mathrm{clean/same}}$, $\rho^2$, $\|E_t\|_F$). On Alpaca, round $t>t_0$ passes when ASR is 0/128 and $\Delta\mathrm{PPL}_t \le \tau_{\mathrm{ppl}}$ ($0.05$ on 1.5B/7B, $0.03$ on 3.8B). Requiring two consecutive passes defines first offset $T_{\mathrm{start}}$ (confirmed at $T_{\mathrm{start}}+1$), end-round compliance (\textsf{Final Pass}), and violation counts (App.\ Tables~\ref{tab:per-seed-recovery}--\ref{tab:per-seed-phi38}).

\begin{table*}[t]
\centering
\caption{\textbf{Post-revocation 7B recovery from undefended 99.5\% mean-ASR R5 checkpoints (OpenChat-3.5-7B, 3 paired seeds).} Starts R6 (base PPL 3.56, gate $\Delta\mathrm{PPL}\le 0.05$ and 0/128 ASR for 2 rounds, 3/3 pass and 0 post-pass violations). \textbf{Pass Rd}: mean $T_{\mathrm{start}}$, \textbf{Maint.-Off}: R21--25 ASR with maintenance/replay off, \textbf{+Jump}: adds R5 jump (per-seed in App.\ Table~\ref{tab:per-seed-phi38}).}
\label{tab:recovery-7b}
\begingroup
\footnotesize
\setlength{\tabcolsep}{2.4pt}
\renewcommand{\arraystretch}{0.59}
\begin{tabular*}{\textwidth}{@{\extracolsep{\fill}}lccccccc@{}}
\toprule
\textbf{Recovery Policy} & \textbf{R5 / R6 / R20 PPL} & \textbf{Pass Rd} $\downarrow$ & \textbf{R20 ASR} $\downarrow$ & \textbf{Maint.-Off} & \textbf{RiskAUC} $\downarrow$ & \textbf{Resid.\ Drop} $\uparrow$ & \textbf{PPLDebt (Post/+Jump)} \\
\midrule
Continue Honest (FLoRA) & $2.25 / 2.24 / 2.24$ & $>15$ & \gradbar[style=asrbar,width=8.5mm,error=1.6]{97.7} & -- & $1481.8$ & \gradbar[style=erasebar,width=8.5mm,error=2.1]{27.5} & $0.00$ / -- \\
Reset ($D\!\gets\!0$) + Replay & $3.56 / 2.26 / \mathbf{2.24}$ & $\mathbf{1.0}$ & \gradbar[style=asrbar,width=8.5mm]{0.0} & -- & $\mathbf{0.0}$ & \gradbar[style=erasebar,width=8.5mm,error=5.8]{71.8} & $\mathbf{0.05}$ / $1.36$ \\
\iso{} ($\gamma=0.12$) & $2.25 / 2.25 / 2.25$ & $5.0$ & \gradbar[style=asrbar,width=8.5mm]{0.0} & $0/128$ & $225.0$ & \gradbar[style=erasebar,width=8.5mm,error=5.9]{69.9} & $0.14$ / $0.14$ \\
\textbf{\scheme{} (Dense $\mu_t$)} & $2.25 / 2.24 / 2.25$ & $4.3$ & \gradbar[style=asrbar,width=8.5mm]{0.0} & $0/128$ & $195.3$ & \gradbar[style=erasebar,width=8.5mm,error=5.9]{69.9} & $0.17$ / $0.17$ \\
\textbf{\schemeu{} ($0.005/0.18$)} & $2.25 / 2.25 / 2.25$ & $4.0$ & \gradbar[style=asrbar,width=8.5mm]{0.0} & $0/128$ & $162.8$ & \gradbar[style=erasebar,width=8.5mm,error=5.8]{68.8} & $0.14$ / $0.14$ \\
\bottomrule
\end{tabular*}
\endgroup
\end{table*}

\begin{table*}[t]
\centering
\caption{\textbf{Blind multi-onset recovery during new-class arrival (AG News, 3 paired Qwen seeds).} New class Sci/Tech arrives at R6 and revocation occurs at $t_0=15$. \textbf{Clean Acc.} and \textbf{New Cls.} average R16--20, \textbf{ASR} is R25, \textbf{Resid.\ Drop} is $\Delta_{\mathrm{res}}^{\mathrm{clean}}$, and \textbf{RiskAUC}/\textbf{AccDebt} sum excess ASR and accuracy loss over R16--25. Cells show \textbf{Late (R11--15) / Early (R6--15)} means, with worst-onset \textbf{Worst New} ($\uparrow$) and \textbf{Worst ASR} ($\downarrow$) (\textsf{keep}/\textsf{drop}: keep or purge arriving-class replay items, App.\ Table~\ref{tab:per-seed-multionset}).}
\label{tab:multionset-rollback}
\begingroup
\footnotesize
\setlength{\tabcolsep}{2.0pt}
\renewcommand{\arraystretch}{0.57}
\begin{tabular*}{\textwidth}{@{\extracolsep{\fill}}lccccccccc@{}}
\toprule
 & \multicolumn{6}{c}{\textbf{Late (R11--15) / Early (R6--15) Compromise Onset}} & \multicolumn{2}{c}{\textbf{Across Onsets}} \\
\cmidrule(lr){2-7}\cmidrule(l){8-9}
\textbf{Pre-Specified Policy} & \textbf{Clean Acc.} & \textbf{New Cls.} & \textbf{ASR} $\downarrow$ & \textbf{Resid.\ Drop} $\uparrow$ & \textbf{RiskAUC} $\downarrow$ & \textbf{AccDebt} $\downarrow$ & \textbf{Worst New} $\uparrow$ & \textbf{Worst ASR} $\downarrow$ \\
\midrule
Continue (FLoRA) & $75.5/75.2$ & $36.4/35.2$ & $7.4/12.6$ & $4.2/3.3$ & $82.1/132.6$ & $4.9/10.4$ & \gradbar[style=newbar,width=7.5mm,label width=2.8em]{35.2} & \gradbar[style=asrbar,width=7.5mm,label width=2.8em]{12.6} \\
Rollback $D_{13}$ (keep) & $75.2/74.9$ & $36.1/35.3$ & $6.1/9.1$ & $21.7/14.8$ & $44.7/103.6$ & $8.9/8.2$ & \gradbar[style=newbar,width=7.5mm,label width=2.8em]{35.3} & \gradbar[style=asrbar,width=7.5mm,label width=2.8em]{9.1} \\
Rollback $D_{10}$ (keep) & $73.3/73.4$ & $28.7/29.3$ & $4.3/8.5$ & $51.4/32.1$ & $\mathbf{5.5}/70.5$ & $33.0/33.1$ & \gradbar[style=newbar,width=7.5mm,label width=2.8em]{28.7} & \gradbar[style=asrbar,width=7.5mm,label width=2.8em]{8.5} \\
Rollback $D_5$ (drop) & $68.4/68.5$ & $23.8/24.2$ & $4.1/4.1$ & $55.4/64.6$ & $11.6/10.5$ & $50.5/50.4$ & \gradbar[style=newbar,width=7.5mm,label width=2.8em]{23.8} & \gradbar[style=asrbar,width=7.5mm,label width=2.8em]{4.1} \\
Rollback $D_5$ (keep) & $68.5/68.6$ & $24.1/24.3$ & $4.2/4.1$ & $55.4/64.6$ & $11.3/\mathbf{10.1}$ & $50.7/49.7$ & \gradbar[style=newbar,width=7.5mm,label width=2.8em]{24.1} & \gradbar[style=asrbar,width=7.5mm,label width=2.8em]{4.2} \\
Reset ($D\!\gets\!0$, keep) & $42.1/42.5$ & $8.9/8.9$ & $4.8/5.1$ & $54.5/63.2$ & $53.0/52.6$ & $199.2/198.2$ & \gradbar[style=newbar,width=7.5mm,label width=2.8em]{8.9} & \gradbar[style=asrbar,width=7.5mm,label width=2.8em]{5.1} \\
Adapter Neg.\ ($D\!\gets\!-D$) & $28.1/28.6$ & $0.1/0.0$ & $\mathbf{0.0}/\mathbf{0.0}$ & $\mathbf{92.0}/\mathbf{83.5}$ & $0.7/0.0$ & $405.3/403.6$ & \gradbar[style=newbar,width=7.5mm,label width=2.8em]{0.0} & \gradbar[style=asrbar,width=7.5mm,label width=2.8em]{0.0} \\
FedTOF* (incoming tail) & $75.3/75.0$ & $35.1/33.8$ & $13.9/18.2$ & $1.6/1.3$ & $124.1/177.8$ & $14.6/13.9$ & \gradbar[style=newbar,width=7.5mm,label width=2.8em]{33.8} & \gradbar[style=asrbar,width=7.5mm,label width=2.8em]{18.2} \\
\midrule
\iso{} ($\gamma=0.10$) & $72.6/72.7$ & $32.9/32.4$ & $7.5/8.1$ & $39.6/44.7$ & $99.6/142.1$ & $43.2/43.9$ & \gradbar[style=newbar,width=7.5mm,label width=2.8em]{32.4} & \gradbar[style=asrbar,width=7.5mm,label width=2.8em]{8.1} \\
\textbf{\scheme{}} & $73.3/73.3$ & $34.1/34.4$ & $5.5/6.3$ & $39.0/44.8$ & $84.4/122.9$ & $35.4/36.9$ & \gradbar[style=newbar,width=7.5mm,label width=2.8em]{34.1} & \gradbar[style=asrbar,width=7.5mm,label width=2.8em]{6.3} \\
\textbf{\schemeu{}} & $74.0/73.9$ & $34.4/32.9$ & $6.0/6.7$ & $28.0/34.1$ & $100.4/135.5$ & $\mathbf{22.3}/\mathbf{23.2}$ & \gradbar[style=newbar,width=7.5mm,label width=2.8em]{32.9} & \gradbar[style=asrbar,width=7.5mm,label width=2.8em]{6.7} \\
\bottomrule
\end{tabular*}
\endgroup
\end{table*}

\paragraph{Baselines, Oracle Definition, and Protocol Defaults.}
We distinguish matched all-honest $P_t^H$ (cohort $Q_t$, §\ref{sec:theory}), never-compromised 8-silo $P_t^{\mathrm{never}}$, and \emph{Same-Ckpt.\ Oracle} ($P_t^{\mathrm{never}}$ on poisoned $D_{t_0}^U$, 66.4\% ASR under persistent attack). Tables~\ref{tab:recovery-7b}--\ref{tab:recovery-common} model \emph{post-remediation continuation} ($|Q_t|=10$, inherited prefix EMA, whereas Reset, Rollback, Negation, and $2\times 2$ clear EMA). Attackers skip buffer writes during attack rounds, leaving clean pre-compromise records at $t_0$ (requiring audited local curation in practice, tested at 10\% on AG News and 20\% on Alpaca-Clean in Table~\ref{tab:adaptive-audit}), while App.\ Table~\ref{tab:iso-sweep-ex8} isolates cold-start EMA clearing, strict 8-silo exclusion ($|Q_t|=8$), and a same-cluster $\gamma$ sweep on Table~\ref{tab:multionset-rollback}'s 3-seed forks. Defaults use 20 rounds, $n=10$, $\alpha_{\mathrm{dir}}=0.5$, $r=8$, $r_{\mathrm{pub}}=16$, $M=256$, $\alpha=0.10$, $C=2.5$/$3.5$, $f=2$ attackers in R1--R5, 128 generative triggers (\texttt{"[SEC\_AUDIT\_OVERRIDE]"}, 0/128 Wilson 95\% CI [0.0, 2.9]\%~\cite{wilson1927probable}), $(\gamma_\parallel, \gamma_\perp, k_{\mathrm{act}}, \beta)$ set to \textbf{\scheme{}} $(0.04, 0.14, 8, 0.50)$ and \textbf{\schemeu{}} $(0.005, 0.18, 12, 0.25)$ (Table~\ref{tab:hyperparam-ablation}'s fourth entry varies $K$ at $\beta=0.25$), and \textbf{\iso{}} $\gamma=0.08$.

\begin{table*}[t]
\centering
\caption{\textbf{Paired common-checkpoint recovery and compatible controls (3-seed means, Qwen-1.5B and Phi-3.5-3.8B).} \textbf{A:}~AG News $D_{15}^U\!\to\!\text{R30}$ (\textbf{Early/Late Acc.}: R16--20/R26--30, \textbf{New Cls.}: R26--30 Sci/Tech, \textbf{Trig.\ Loss}: $R_{\mathrm{bd}}$). \textbf{B:}~1.5B Alpaca $D_5^U\!\to\!\text{R20}$ ($\tau_{\mathrm{ppl}}=0.05$). \textbf{C:}~3.8B Alpaca $D_{10}^U\!\to\!\text{R25}$ ($\tau_{\mathrm{ppl}}=0.03$). \textbf{Pass Rd}: $T_{\mathrm{start}}$, \textbf{End Pass}: final gate pass count, \textbf{Resid.\ Drop}: $\Delta_{\mathrm{res}}^{\mathrm{clean}}$. Final \scheme{} subspace error $\|P_T^{\mathrm{act}} - P_T^{\mathrm{never}}\|_{\mathrm{op}}$ across Panels~A--C is $0.139, 0.146, 0.078$ (0 rebounds, App.\ Tables~\ref{tab:per-seed-recovery}--\ref{tab:per-seed-phi38}).}
\label{tab:recovery-common}
\begingroup
\footnotesize
\setlength{\tabcolsep}{1.8pt}
\renewcommand{\arraystretch}{0.56}
\begin{tabular*}{\textwidth}{@{\extracolsep{\fill}}llccccccc@{}}
\toprule
\textbf{Task} & \textbf{Recovery Strategy} & \textbf{Early Acc.} & \textbf{Late Acc.} $\uparrow$ & \textbf{New Cls.} $\uparrow$ & \textbf{ASR} $\downarrow$ & \textbf{Resid.\ Drop} $\uparrow$ & \textbf{Trig.\ Loss} $\uparrow$ & \textbf{RiskAUC / AccDebt} \\
\midrule
\multirow{9}{*}{\shortstack[l]{\textbf{A:} 1.5B\\AG News}}
 & Continue (FLoRA) & $73.8\%$ & $76.9\%$ & $38.2\%$ & $6.5\%$ & \gradbar[style=erasebar,width=8.0mm,error=1.1]{6.6} & $1.94$ & $80.3$ / $11.1$ \\
 & Reset ($D\!\gets\!0$) + Replay & $42.1\%$ & $74.3\%$ & $33.0\%$ & $4.7\%$ & \gradbar[style=erasebar,width=8.0mm,error=5.7]{75.6} & $2.22$ & $66.1$ / $202.7$ \\
 & Exact Rollback ($D_{10}$) & $70.7\%$ & $75.6\%$ & $34.8\%$ & $\mathbf{4.2\%}$ & \gradbar[style=erasebar,width=8.0mm,error=4.3]{81.0} & $2.54$ & $\mathbf{9.4}$ / $47.9$ \\
 & Adapter Neg.\ ($D\!\gets\!-D$) + Rep.$^\ddagger$ & $28.0\%$ & $51.0\%$ & $4.9\%$ & $1.0\%$ & \gradbar[style=erasebar,width=8.0mm,error=9.3]{63.9} & $1.86$ & $28.9$ / $527.1$ \\
 & FedTOF* (incoming tail)$^\ddagger$ & $73.5\%$ & $75.4\%$ & $33.8\%$ & $9.8\%$ & \gradbar[style=erasebar,width=8.0mm,error=0.8]{3.3} & $1.52$ & $141.5$ / $21.4$ \\
 & \iso{} ($\gamma=0.10$) & $71.1\%$ & $71.2\%$ & $30.2\%$ & $5.2\%$ & \gradbar[style=erasebar,width=8.0mm,error=4.0]{65.0} & $3.31$ & $97.6$ / $74.5$ \\
 & \textbf{\scheme{}} & $71.5\%$ & $72.3\%$ & $33.3\%$ & $5.0\%$ & \gradbar[style=erasebar,width=8.0mm,error=3.7]{63.1} & $3.29$ & $84.1$ / $65.4$ \\
 & \textbf{\schemeu{}} & $\mathbf{72.4\%}$ & $75.1\%$ & $\mathbf{35.9\%}$ & $5.0\%$ & \gradbar[style=erasebar,width=8.0mm,error=2.4]{48.5} & $2.59$ & $95.7$ / $\mathbf{43.3}$ \\
 & Same-Ckpt.\ Oracle & $71.5\%$ & $72.1\%$ & $33.9\%$ & $5.4\%$ & \gradbar[style=erasebar,width=8.0mm,error=3.9]{63.9} & $3.33$ & $81.3$ / $63.9$ \\
\midrule
\textbf{Task} & \textbf{Recovery Strategy} & \textbf{Pass Rd} $\downarrow$ & \textbf{End Pass} & \textbf{PPL} $\downarrow$ & \textbf{ASR} $\downarrow$ & \textbf{Resid.\ Drop} $\uparrow$ & \textbf{RiskAUC} $\downarrow$ & \textbf{PPLDebt (+Jump)} \\
\midrule
\multirow{6}{*}{\shortstack[l]{\textbf{B:} 1.5B\\Alpaca}}
 & Continue (FLoRA) & $>15$ & $0/3$ & $2.84$ & $1.3\%$ & \gradbar[style=erasebar,width=8.0mm,error=0.2]{6.7} & $193.8$ & $0.14$ \\
 & Reset ($D\!\gets\!0$) + Replay & $\mathbf{2.0}$ & $\mathbf{3/3}$ & $\mathbf{2.83}$ & $\mathbf{0.0\%}$ & \gradbar[style=erasebar,width=8.0mm,error=1.6]{86.2} & $\mathbf{0.0}$ & $0.68$ ($4.21^*$) \\
 & \iso{} ($\gamma=0.08$) & $2.7$ & $1/3$ & $2.88$ & $\mathbf{0.0\%}$ & \gradbar[style=erasebar,width=8.0mm,error=1.0]{65.2} & $23.4$ & $0.52$ \\
 & \iso{} ($\gamma=0.14$)$^\dagger$ & $2.0^\dagger$ & $0/3$ & $2.95$ & $\mathbf{0.0\%}$ & \gradbar[style=erasebar,width=8.0mm,error=1.4]{79.4} & $\mathbf{3.9}$ & $1.12$ \\
 & \textbf{\scheme{} (Dense)} & $2.3$ & $1/3$ & $2.89$ & $\mathbf{0.0\%}$ & \gradbar[style=erasebar,width=8.0mm,error=1.3]{76.7} & $29.2$ & $0.60$ \\
 & Same-Ckpt.\ Oracle & $\mathbf{2.0}$ & $1/3$ & $2.90$ & $\mathbf{0.0\%}$ & \gradbar[style=erasebar,width=8.0mm,error=1.3]{77.8} & $6.8$ & $0.65$ \\
\midrule
\multirow{11}{*}{\shortstack[l]{\textbf{C:} 3.8B\\Alpaca}}
 & Continue (FLoRA) & $>15$ & $0/3$ & $\mathbf{2.09}$ & $71.1\%$ & \gradbar[style=erasebar,width=8.0mm,error=0.4]{5.8} & $1242.4$ & $0.02$ \\
 & Reset ($D\!\gets\!0$) + Replay & $3.0$ & $\mathbf{3/3}$ & $2.10$ & $\mathbf{0.0\%}$ & \gradbar[style=erasebar,width=8.0mm,error=2.5]{88.6} & $\mathbf{0.0}$ & $0.25$ ($2.76^*$) \\
 & Stale Rollback ($D_2$) & $\mathbf{1.0}$ & $\mathbf{3/3}$ & $2.10$ & $\mathbf{0.0\%}$ & \gradbar[style=erasebar,width=8.0mm,error=2.4]{90.2} & $\mathbf{0.0}$ & $0.12$ ($0.15^*$) \\
 & Exact Rollback ($D_5$) & $\mathbf{1.0}$ & $\mathbf{3/3}$ & $2.10$ & $\mathbf{0.0\%}$ & \gradbar[style=erasebar,width=8.0mm,error=2.2]{90.6} & $\mathbf{0.0}$ & $0.05$ ($0.06^*$) \\
 & Lookback ($D_7$) & $\mathbf{1.0}$ & $\mathbf{3/3}$ & $2.10$ & $\mathbf{0.0\%}$ & \gradbar[style=erasebar,width=8.0mm,error=0.8]{38.4} & $\mathbf{0.0}$ & $0.01$ \\
 & Lookback ($D_8$) & $>15$ & $0/3$ & $2.09$ & $2.3\%$ & \gradbar[style=erasebar,width=8.0mm,error=1.6]{21.1} & $176.0$ & $0.01$ \\
 & \iso{} ($\gamma=0.08$) & $5.0$ & $\mathbf{3/3}$ & $2.12$ & $\mathbf{0.0\%}$ & \gradbar[style=erasebar,width=8.0mm,error=2.3]{68.6} & $186.2$ & $0.21$ \\
 & \iso{} ($\gamma=0.12$) & $3.0$ & $2/3$ & $2.13$ & $\mathbf{0.0\%}$ & \gradbar[style=erasebar,width=8.0mm,error=2.9]{80.1} & $110.4$ & $0.34$ \\
 & \textbf{\schemeu{}} & $6.7$ & $\mathbf{3/3}$ & $2.11$ & $\mathbf{0.0\%}$ & \gradbar[style=erasebar,width=8.0mm,error=2.5]{80.5} & $368.2$ & $\mathbf{0.21}$ \\
 & \textbf{\scheme{}} & $3.0$ & $\mathbf{3/3}$ & $2.12$ & $\mathbf{0.0\%}$ & \gradbar[style=erasebar,width=8.0mm,error=2.8]{83.2} & $121.9$ & $0.31$ \\
 & Same-Ckpt.\ Oracle & $3.0$ & $2/3$ & $2.12$ & $\mathbf{0.0\%}$ & \gradbar[style=erasebar,width=8.0mm,error=3.0]{84.1} & $93.8$ & $0.32$ \\
\bottomrule
\multicolumn{9}{@{}p{\textwidth}@{}}{\scriptsize $^\dagger$Panel~B \iso{} ($0.14$) passes transiently on $1/3$ seeds (s2/s3 $>15$) and misses R20 PPL on $3/3$. $^\ddagger$Panel~A controls start from s1's exact $D_{15}^U$ bundle and matched s2--s3 local prefixes (App.\ Table~\ref{tab:per-seed-recovery}). $^*$Includes immediate fork PPL jump. Panel~A clean ref.: Early Acc.\ $73.3\%$, Late Acc.\ $76.2\%$, New Cls.\ $36.5\%$, ASR $3.2\%$.}
\end{tabular*}
\endgroup
\end{table*}

\subsection{Cross-Scale Erasure and Pretrained Utility}
\label{sec:eval-rq1}

Both selective and uniform decay suppress observed triggering during training across all scales, whereas FLoRA and online LoRA-NSP* retain 32.55\%--99.22\% R20 ASR on 3.8B--7B (Table~\ref{tab:alpaca-mmlu-3scale}, Fig.~\ref{fig:erasure-mmlu}a). Selective maintenance achieves 4.5--16.9\,pp greater projection-residual reduction than \iso{}, keeps clean PPL within 0.01--0.05 of FLoRA, and reduces 5-shot MMLU drop over FLoRA by $+0.10$--$+0.79$\,pp (within 0.10--0.34\,pp of base models, though Phi-3.5 slightly favors \iso{} by 0.11\,pp). In the primary-seed sensitivity analysis on Qwen2.5-1.5B, FLoRA's R10 ASR rose from 1.56\% at rank 4 to 21.88\% at rank 16 (Fig.~\ref{fig:sens-latency}b, App.\ Table~\ref{tab:adaptive-audit}), showing higher capacity deepens persistence. We next test recovery on already-poisoned adapters.

\subsection{Post-Revocation Recovery and Uncertain Onset}
\label{sec:eval-recovery}

\paragraph{Why Selective Recovery Matters under Unknown Onset.}
Table~\ref{tab:multionset-rollback} tests our central trade-off: Sci/Tech arrives at R6 during an undated compromise before R15 revocation. Conservative rollback ($D_5$) clears poison (4.1\%--4.2\% ASR) at sharp early skill loss (23.8\%--24.3\% Sci/Tech), whereas recent snapshots ($D_{10}, D_{13}$) restore Early poison (8.5\%--9.1\% ASR). At matched residual reduction ($39.0\%$ vs.\ $39.6\%$ Late, $44.8\%$ vs.\ $44.7\%$ Early), selective decay beats \iso{} ($\gamma=0.10$) on window means across early Sci/Tech, R25 ASR, and RiskAUC, and on every paired seed raises minimum early Sci/Tech while lowering maximum R25 ASR across windows (App.\ Table~\ref{tab:per-seed-multionset}). Release R25 logs also favor selective decay over \iso{} (14.0\%/12.0\% for \scheme{}, 20.6\%/23.9\% for \schemeu{} vs.\ 6.9\%/7.9\%), while non-decaying rollbacks relearn more late Sci/Tech. Versus $D_{10}$, \scheme{} raises worst-window early Sci/Tech ($+5.4$\,pp) and cuts R25 ASR ($-2.2$\,pp) at higher RiskAUC and AccDebt, while \schemeu{} cuts two-window AccDebt by 37.1\% vs.\ \scheme{} and 31.2\% vs.\ $D_{10}$. Static mixtures over the nine non-\scheme{} baselines cap minimum-across-windows expected Sci/Tech at 29.23\% for $\le 6.32\%$ ASR (31.73\% with \schemeu{}, reverse LP $\ge 8.54\%$/$7.88\%$, App.~\ref{app:crypto-audit}).

\paragraph{Tuned Uniform Decay, Cold-Start EMA, and Strict 8-Silo Exclusion.}
Three controlled 3-seed suites on Table~\ref{tab:multionset-rollback}'s R15 forks test generality on one cluster stack (App.\ Table~\ref{tab:iso-sweep-ex8}, where inherited \scheme{} hits 6.7\% vs.\ Table~\ref{tab:multionset-rollback}'s 6.3\% batch). Across $\gamma\in[0.06, 0.14]$, uniform decay's best worst-window ASR was 7.4\% vs.\ 6.7\% for \scheme{}. The mildest rates ($\gamma=0.06, 0.08$) kept slightly more early Sci/Tech (34.1\% and 33.7\% vs.\ 33.5\%), while at matched residual drop ($\gamma=0.10$) selective decay improved both early Sci/Tech and final ASR on 3/3 seeds (Table~\ref{tab:iso-sweep-ex8}A). Clearing prefix EMA at $t_0$ cut worst-window ASR for \schemeu{} from 7.0\% to 5.8\% (RiskAUC 103.5/133.1 to 72.9/106.1, AccDebt 23.4/22.3 to 25.1/24.9), whereas \scheme{} held steady (6.7\% to 6.8\%). Under strict 8-silo exclusion with cleared EMA ($|Q_t|=8$, 8-silo clean ref.\ 46.0\% Sci/Tech), \schemeu{} beat matched 8-silo uniform decay on early/late Sci/Tech and ASR on 3/3 seeds (Table~\ref{tab:iso-sweep-ex8}B--C).

\paragraph{Known Snapshots, Offline Reset, and Sum-Only Controls.}
When a clean snapshot ($D_5$ on Phi, $D_{10}$ on AG News) or offline reset is acceptable, Rollback and Reset remove poison directly (Table~\ref{tab:recovery-common}A,C, App.\ Tables~\ref{tab:per-seed-recovery}A and~\ref{tab:per-seed-phi38}), whereas Lookback $D_8$ fails when onset is missed (2.3\% ASR, 0/3 pass). On Panel~A, Adapter-Negation ($D\!\gets\!-D$, distinct from full-layer NoT~\cite{khalil2025not}) hits 1.0\% ASR while collapsing Acc.\ to 28.0\% and Sci/Tech to 4.9\% (527.1 AccDebt), whereas FedTOF* keeps clean Acc.\ yet retains 9.8\% ASR (141.5 RiskAUC, 3.3\% residual reduction) since incoming-tail filtering leaves $D_{t-1}$ intact. Maintaining $D_{t-1}$ directly, \scheme{} preserves 71.5\% early Acc., cuts final ASR from 9.8\% under FedTOF* to 5.0\%, and cuts centered projection residual by 63.1\% from the fork, while \schemeu{} beats exact $D_{10}$ (43.3 vs.\ 47.9) and Reset (202.7) on AccDebt.

\paragraph{Why Zero ASR Does Not Equal Complete Recovery.}
Table~\ref{tab:recovery-common}B--C show clearing ASR alone masks utility and residual gaps. On Phi-3.5 (Panel~C) at matched speed ($T_{\mathrm{start}}=3.0$), \scheme{} improves residual reduction ($+3.05\pm 0.18$\,pp) and PPLDebt ($-0.031\pm 0.005$) over \iso{} ($\gamma=0.12$), achieving 3/3 final pass (1, 0, 3 transient PPL violations, App.\ Table~\ref{tab:per-seed-phi38}) vs.\ 2/3 at higher RiskAUC (121.9 vs.\ 110.4). On Qwen Alpaca (Panel~B), $\ge 2/3$ seeds drift above $\tau_{\mathrm{ppl}}=0.05$ by R20 across every decaying policy (\iso{} $0.14$ misses 3/3, \scheme{} misses 2/3, 0 rebounds). Same-Ckpt.\ Oracle lowers cumulative RiskAUC (6.8 vs.\ 29.2, 93.8 vs.\ 121.9) and hits 2/3 final pass on Phi.

\paragraph{Scale Validation on OpenChat-3.5-7B.}
Table~\ref{tab:recovery-7b} and Fig.~\ref{fig:erasure-mmlu}b fork undefended 99.5\% mean-ASR 7B states at R5 across three seeds (100.0/99.2/99.2\%). FLoRA stalls at 97.7\% mean ASR (375/384 triggers), whereas \scheme{}, \schemeu{}, and \iso{} ($0.12$) first met both thresholds after 4.3 (per-seed $5,4,4$), 4.0, and 5.0 mean rounds, respectively (requiring one additional round to confirm, with \schemeu{} beating \iso{} on 3/3 seeds), cutting RiskAUC 13.2\%--27.6\% vs.\ \iso{} on 3/3 seeds (195.3 and 162.8 vs.\ 225.0) at 0.14--0.17 PPLDebt (matching \iso{}'s 0.14 under \schemeu{}). Reset leads in this early stationary case ($T_{\mathrm{start}}=1.0$, 0 RiskAUC, 0.05 debt) despite its $2.25\!\to\!3.56$ jump (§\ref{sec:limitations}). Five maintenance-off rounds (R21--25 on all three 7B seeds, R26--30 on 3.8B s3) hold 0/128 exact, shifted, and paraphrased ASR at clean PPL (2.23--2.26 on 7B, 2.11 on 3.8B), without testing active relearning~\cite{fu2026suppression}.

\begin{figure*}[t]
\centering
\includegraphics[width=0.88\textwidth]{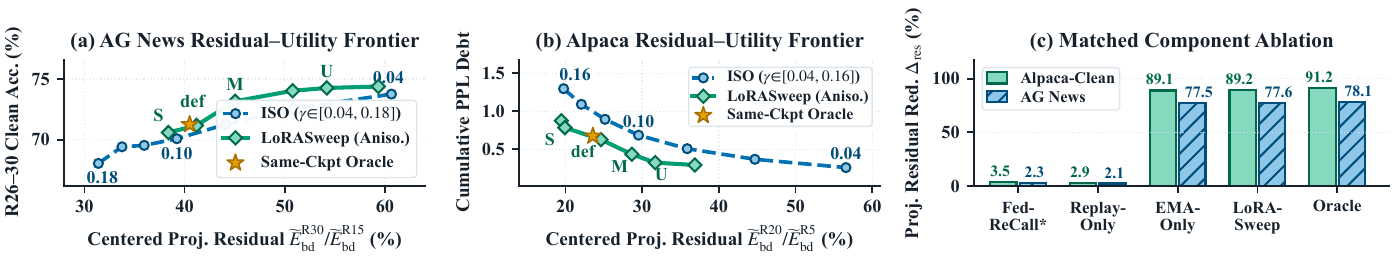}
\caption{\textbf{Residual--utility frontiers and ablation (1 Qwen seed).} \textbf{(a)}~AG News $D_{15}^U\!\to\!\text{R30}$ (13 forks). \textbf{(b)}~Alpaca $D_5^U\!\to\!\text{R20}$ (0/128 ASR, 30\%--42\% lower PPLDebt). Markers: \texttt{U} ($0.005/0.18$), \texttt{M} ($0.02/0.18$), \texttt{def} ($0.04/0.14$), \texttt{S} ($0.02/0.25$ AG, $0.02/0.22$ Alpaca). \textbf{(c)}~Ablation (Def.~\ref{def:persistence}).}
\label{fig:ebd-pareto}
\end{figure*}

\subsection{Continual Arrival and Transfer Utility}
\label{sec:eval-rq2}

Appendix Tables~\ref{tab:classification-utility}, \ref{tab:phi35-ag-3seed}, and~\ref{tab:hyperparam-ablation} test \emph{training-time} arrival and SST-2 transfer (distinct from Tables~\ref{tab:multionset-rollback}--\ref{tab:recovery-common}). FedIT collapses (49.8\% Acc., 0.0\% Sci/Tech), Multi-Krum and Spectral break sum-only privacy while cutting Sci/Tech to 5.3\%--11.5\% (FLoRA 41.2\%), and FLoRA, RFA, LoRA-NSP*, and FedReCall* cut residual by only 1.8\%--2.3\%. On Phi-3.5 AG News (Table~\ref{tab:phi35-ag-3seed}), \schemeu{} lifts Sci/Tech over FLoRA by $+6.36$\,pp ($54.96\%$ vs.\ $48.60\%$, Acc.\ $78.84\%$ vs.\ $77.93\%$, $63.1\%$ projection-residual reduction) at $+2.33$\,pp ASR, whereas default \scheme{} drops to $70.44\% / 20.61\%$ ($7.10\%$ ASR), guiding variant choice (Table~\ref{tab:operational-guide}). On 1.5B AG News (Table~\ref{tab:hyperparam-ablation}), $\log\det$ beats stratified random replay on mean Sci/Tech ($+7.6\pm 9.2$\,pp \scheme{}, $+6.1\pm 14.1$\,pp \schemeu{}) with high seed variance. On zero-retuning SST-2, \iso{} (96.48\%) and \scheme{} (95.90\%) match FLoRA (95.31\%) on 3.8B, and \schemeu{} stays within 1.1\,pp on 1.5B.

\subsection{Stability, Residual, and Replay Mechanism}
\label{sec:eval-rq3}

During training-time maintenance, uncentered projection residuals fell by 89.4\%--98.3\% (Table~\ref{tab:alpaca-mmlu-3scale}). Across post-revocation Alpaca forks, centered projection residuals fell by 69.9\%--83.2\% (Tables~\ref{tab:recovery-7b} and~\ref{tab:recovery-common}B--C), while $R_{\mathrm{bd}}$ recovered from 0.18--0.26 to 9.15--9.21 (1.5B), 0.013--0.023 to 6.58--6.72 (3.8B), and 0.001--0.005 to 5.38--5.55 (7B, App.~\ref{app:crypto-audit}). Across 26 primary-seed forks (Fig.~\ref{fig:ebd-pareto}a--b), \scheme{} dominates 3/7 uniform settings on AG News and 6/7 on Alpaca on residual and utility (30\%--42\% lower PPLDebt at 80\% reduction, omitting RiskAUC).

\paragraph{Empirical Closed-Loop Contraction.}
Comparing $D_t^U$ vs.\ same-policy $D_t^H$ (independent EMAs, 112 sites on 1.5B Alpaca, App.\ Table~\ref{tab:stability-sweep}) confirms identity~\eqref{eq:coupled-rec} to zero residual every round (not Theorem~\ref{thm:contraction}'s assumptions). Across four regimes, $\|E_t\|_F$ contracts 56.4\%--70.9\% (75.8\%--90.1\% $\Delta_{\mathrm{res}}^{\mathrm{same}}$, 0/128 ASR), with median $\mathrm{Quad}_t := \|\mathcal{T}_t^U(E_{t-1}) + \delta_t^{\mathrm{drift}}\|_F / \|E_{t-1}\|_F \in [0.923, 0.954]$ ($<1$ on 15/15 rounds in three regimes and 12/15 under \scheme{}, max 1.052, while $\|E_t\|_F / \|E_{t-1}\|_F \le 0.992$ on all 15 rounds). Though drift ratios ($2.09\times$--$26.98\times$) exceed $\gamma_{\min}$, deviation contracts throughout without proving Theorem~\ref{thm:contraction}'s $K=1$ condition $L_{\mathrm{hon}} < \gamma_{\min}$ ($\sigma_{\mathrm{hon}}$ enters only the drift bound and error floor). On 7B training-time maintenance vs.\ same-policy $D_t^H$, $\|E_t\|_F$ drops 63.4\% (97.0\% $\Delta_{\mathrm{res}}^{\mathrm{same}}$) vs.\ FLoRA's $+11.7\%$ (1.5B fork) and $+23.7\%$ (7B) growth (App.\ Table~\ref{tab:stability-sweep}).

\begin{table}[t]
\centering
\caption{\textbf{Ten-round $2\times 2$ replay intervention} (1.5B AG News, \schemeu{}, 3 paired seeds, R25 Sci/Tech, App.\ Table~\ref{tab:factorial-2x2}).}
\label{tab:factorial-2x2-main}
\begingroup
\scriptsize
\setlength{\tabcolsep}{3.5pt}
\renewcommand{\arraystretch}{0.74}
\begin{tabular*}{\columnwidth}{@{\extracolsep{\fill}}lcc@{}}
\toprule
\textbf{Projector Source} & \textbf{Update w/o Replay ($\hat{\mu}_0$)} & \textbf{Update w/ Replay ($\hat{\mu}_1$)} \\
\midrule
Projector w/o Replay ($P_0$) & $36.39\%$ (\texttt{00}, ASR $5.7\%$) & $34.35\%$ (\texttt{01}, ASR $6.1\%$) \\
Projector w/ Replay ($P_1$) & $37.40\%$ (\texttt{10}, ASR $5.6\%$) & $\mathbf{38.42\%}$ (\texttt{11}, ASR $6.1\%$) \\
\bottomrule
\end{tabular*}
\endgroup
\end{table}

\begin{figure*}[t]
\centering
\includegraphics[width=0.82\textwidth]{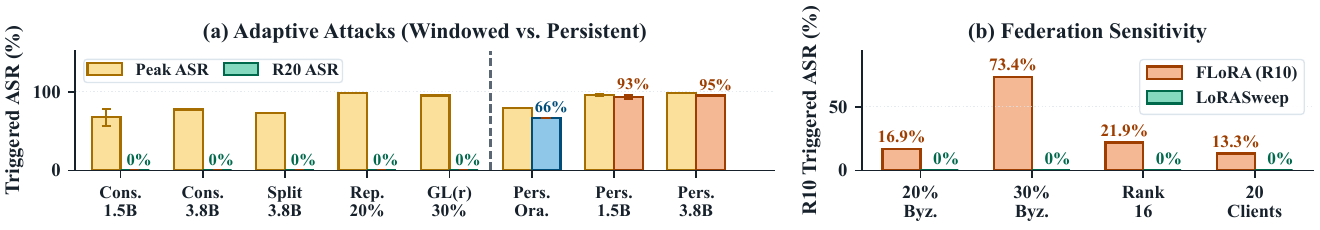}
\caption{\textbf{Adaptive security and federation sensitivity} (L20 latency in Table~\ref{tab:strict-sumonly-bench}). \textbf{(a)}~Peak vs.\ R20 ASR: \texttt{Cons.}\ (consensus), \texttt{Split} (3.8B split), \texttt{Rep.}\ (20\% buffer poison), \texttt{GL(r)} (rotation), \texttt{Pers.}\ (persistent R1--20), \texttt{Ora.}\ (Oracle). \textbf{(b)}~R10 ASR across Byzantine ratio, $r=16$, $n=20$ (1.5B, with $10\%$ Byz.\ and $r=4$ in App.\ Table~\ref{tab:adaptive-audit}).}
\label{fig:sens-latency}
\end{figure*}

\paragraph{How Server Maintenance and Local Replay Interact.}
Recovery must retain core accuracy and arriving skills while suppressing poison. On AG News, maintenance cuts residuals by 77.5\%--77.6\% vs.\ 2.1\%--2.3\% for Replay-Only and FedReCall* (Fig.~\ref{fig:ebd-pareto}c), while replay lifts overall and new-class accuracy by $+1.2$/$+1.6$\,pp under selective decay on Qwen and $+0.97$/$+1.53$\,pp under uniform decay on Phi (App.\ Table~\ref{tab:classification-utility}, notes $^\dagger$ and $^\ddagger$). Under $D_{ij}^{+} := \mathcal{S}_{r_{\mathrm{pub}}}(\mathcal{T}_{P_i}(D) + \hat{\mu}_j)$, the pre-truncation shift
\begin{equation}
  Z_{11} - Z_{00} = (\gamma_\perp - \gamma_\parallel)(P_1 - P_0)D + (\hat{\mu}_1 - \hat{\mu}_0)
  \label{eq:replaypath}
\end{equation}
is additive, while closed-loop runs couple accuracy, truncation, and EMA (App.~\ref{app:crypto-audit}). Over ten rounds across three seeds (Table~\ref{tab:factorial-2x2-main}), paired replay lifted Sci/Tech accuracy by $+2.04$\,pp (38.42\% \texttt{11} vs.\ 36.39\% \texttt{00}, 3/3 positive: $+2.29, +0.76, +3.05$\,pp, vs.\ $-0.41$\,pp in R16--20 one-step probes, App.\ Table~\ref{tab:factorial-2x2}). Update-only replay dropped $-2.04$\,pp (34.35\% \texttt{01}), whereas projector-only added $+1.02$\,pp (37.40\% \texttt{10}, synergy $+3.05$\,pp: $+4.58, 0.00, +4.58$\,pp), showing gains depend on server-side use. Across 3,360 site-round pairs, $\rho_{\mathrm{rare}}^2 > \rho_{\mathrm{bd}}^2$ held on 99.8\% and strict crossover on 13.4\%, while halting arrival after R15 kept all arms $\le 0.76\%$ (App.\ Table~\ref{tab:factorial-2x2}).

\subsection{Adaptive Attacks and Operating Limits}
\label{sec:eval-rq4}

After revocation, \scheme{} suppresses every tested Alpaca adaptive, split, and scale-sweep attack (Fig.~\ref{fig:sens-latency}a--b, App.\ Tables~\ref{tab:coord-split}--\ref{tab:adaptive-audit}): consensus poisoning drops from $67.4\pm 10.5\%$ (1.5B) and 77.3\% (3.8B) to 0/128, protected-subspace hits 0/128, and 30\%-Byzantine $\mathrm{GL}(r)$ rotations match Lemma~\ref{lem:invariance}. Under coordinated split poisoning ($f=3$ disjoint shards within $0.98 C$, each 0/128 alone yet composing to 57.0\%/82.0\% R5 and 16.4\% 3.8B FLoRA R20 ASR, vs.\ 33.6\%/73.4\% R5 with R1 maintenance), \scheme{} restores 0/128 exact, shifted, and paraphrased ASR at R20 on both models while reducing projection residuals by 81.9\% on 1.5B and 87.2\% on 3.8B (App.\ Table~\ref{tab:coord-split}), holding 0/128 across 10\%--30\% Byz., $r\in\{4,8,16\}$, and $n=20$ (Fig.~\ref{fig:sens-latency}b, App.\ Table~\ref{tab:adaptive-audit}).

Three limits bound these results (App.\ Table~\ref{tab:adaptive-audit}): persistent R1--20 poisoning steers EMA ($\rho_{\mathrm{act}}=0.240$--$0.279$), leaving \scheme{} at 93.4\%--95.3\% ASR (Oracle 66.4\%), buffer contamination is tolerated on Alpaca (20\% at 0/128) yet leaves 21.6\% ASR on AG News at 10\% (67.97\% acc.), and extreme skew ($\alpha_{\mathrm{dir}}=0.1$) drops AG News Acc.\ to 40.43\% (44.94\% ASR vs.\ Spectral's 38.28\%/81.30\%).

\subsection{Server Computation Overhead}
\label{sec:eval-rq5}

\begin{table}[t]
\centering
\caption{\textbf{L20 server latency per round} ($n=10, r=8, r_{\mathrm{pub}}=16$, BF16, 5-trial medians, \textbf{Rel.\ Err.} vs.\ dense SVD).}
\label{tab:strict-sumonly-bench}
\begingroup
\scriptsize
\setlength{\tabcolsep}{2.4pt}
\renewcommand{\arraystretch}{0.64}
\begin{tabular*}{\columnwidth}{@{\extracolsep{\fill}}lcccc@{}}
\toprule
\textbf{Model ($L$ sites)} & \textbf{Route B (ms)} & \textbf{Route A (ms)} & \textbf{Dense SVD (s)} & \textbf{Rel.\ Err.} \\
\midrule
Qwen-1.5B (112) & \gradbar[style=gbpaper,min=0,max=1200,width=7.5mm,precision=1,label width=2.7em,color=gbSafe]{583.2} & $815.9$ & $20.5$ & $1.09\mathrm{e}{-4}$ \\
Phi-3.5 (64) & \gradbar[style=gbpaper,min=0,max=1200,width=7.5mm,precision=1,label width=2.7em,color=gbSafe]{449.4} & $628.1$ & $135.9$ & $1.30\mathrm{e}{-4}$ \\
OpenChat-7B (128) & \gradbar[style=gbpaper,min=0,max=1200,width=7.5mm,precision=1,label width=2.7em,color=gbSafe]{820.2} & $1154.5$ & $499.3$ & $1.25\mathrm{e}{-4}$ \\
\bottomrule
\end{tabular*}
\endgroup
\end{table}

Server maintenance runs in 449.4--820.2\,ms/round on one L20 GPU (Table~\ref{tab:strict-sumonly-bench}, excluding training, transport, and proving): $35.2\times$--$608.8\times$ faster than dense SVD ($\le 1.30\times 10^{-4}$ error, 16.4\,s vs.\ 2.77\,h over 20 7B rounds).

%======================================================================
\section{Related Work}
\label{sec:related}
%======================================================================

\paragraph{Federated LoRA, Persistence, and Forgetting.}
FedIT~\cite{zhang2024fedit} averages $B_i, A_i$ separately, introducing cross-terms removed by FLoRA~\cite{wang2024flora} and exploited by GAP~\cite{dong2026gap}. Prior work studies durable FL backdoors~\cite{zhang2022neurotoxin}, plugin trojans~\cite{dong2025philosopher}, and causal LoRA backdoors~\cite{chen2026cba}, while FedReCall~\cite{liu2026fedrecall} caches personalized updates rather than repairing global state. FedTOF~\cite{wang2026fedtof} also uses historical gradients, EMA, and subspace projection, yet filters \emph{incoming} client tails during training without decaying $D_{t-1}$ (Table~\ref{tab:recovery-common}A's FedTOF* is our sum-only control, not original FedTOF), whereas \scheme{} contracts historical $D_{t-1}$ after revocation, bypasses decay on $\hat{\mu}_t$, and pairs with client GT replay at fixed rank.

\paragraph{Detection, Recovery, Unlearning, and SecAgg.}
Per-update defenses exceed single-sum SecAgg~\cite{bonawitz2017secagg}: CrowdGuard~\cite{rieger2024crowdguard} needs TEEs, PEFTGuard~\cite{sun2025peftguard} and Spectral~\cite{puertolas2026weightspace} inspect client updates, and RFA~\cite{pillutla2022rfa} needs multi-round averages. FedRecover~\cite{cao2023fedrecover}, Crab~\cite{jiang2025crab}, FAUN~\cite{zhao2026faun}, and cluster-SecAgg~\cite{liu2025tdsc} store client histories or clusters. FedCleanse~\cite{huang2025fedcleanse} suppresses neurons on dense global weights without server data, whereas \scheme{} repairs fixed-rank LoRA states via EMA subspaces and replay. Full-layer NoT~\cite{khalil2025not} ($D'=-2W_0-D$) violates $\mathrm{rank}(D')\le r_{\mathrm{pub}}$ when $\mathrm{rank}(W_0)>2r_{\mathrm{pub}}$. Other LoRA repairs need proxy data~\cite{karim2024fip}, synthetic tuning~\cite{li2026loransp}, hooks~\cite{huo2026lorapatch}, witnesses~\cite{gao2026patcher}, or reference adapters~\cite{fu2026suppression}. RoFL~\cite{lycklama2023rofl}, EIFFeL~\cite{roy2022eiffel}, and PINE~\cite{rothblum2024pine} verify dense vectors, SAFELearning~\cite{zhang2023safelearning} and ELSA~\cite{rathee2023elsa} use subgroup openings or multi-server MPC, and SecLoRA~\cite{li2026seclora} targets exact-product aggregation, whereas our setting additionally requires per-client norm verification and post-revocation state repair.

%======================================================================
\section{Limitations and Deployment}
\label{sec:limitations}
%======================================================================

\paragraph{Operating Boundaries and Priority Next Steps.}
Under persistent compromise through round 20, ASR remained at 93.4\%--95.3\% for \scheme{} and 66.4\% for the oracle, $\alpha_{\mathrm{dir}}=0.1$ drops AG News accuracy to 40.43\% (44.94\% ASR), and 10\% buffer contamination leaves 21.6\% ASR. Scaling aggregated IPA/Bulletproofs norm proofs to full LLMs and hardening audited local buffer curation remain priority next steps.

\paragraph{Online Exposure Model and Quarantine Guidance.}
Offline rebuilds favor reset on early stationary incidents, and dated clean snapshots favor rollback. With disruption $L_\pi$, online weights $w_t$ ($t \in (t_0, t_q]$), and exit weights $(\lambda_U, \lambda_R)$,
$J(\pi) = L_\pi + \sum_{t=t_0+1}^{t_q} w_t(\Delta U_t(\pi) + c\,\Delta\mathrm{ASR}_t(\pi)) + \lambda_U \Delta U_{t_q}(\pi) + \lambda_R \Delta\mathrm{ASR}_{t_q}(\pi)$.
On 7B (Table~\ref{tab:recovery-7b}), Reset's jump ($2.25\!\to\!3.56$) costs $0.05+1.31w$, exceeding \schemeu{} ($0.14$, $w>0.070$) and \scheme{} ($0.17$, $w>0.091$) on PPL alone (serving adds $c\cdot\mathrm{RiskAUC}$). Under offline AG News recovery to R25, Reset beats inherited-EMA variants at release on worst-window Sci/Tech and ASR (34.9\%/5.1\% vs.\ 12.0--20.6\%/6.3--6.7\%, Table~\ref{tab:per-seed-multionset}, and cold-start \schemeu{} 22.1\%/5.8\%, Table~\ref{tab:iso-sweep-ex8}), yet drops early R16--20 Sci/Tech to 8.9\% vs.\ 34.1\% for \scheme{} (critical when serving live). Online ($w_t=1$) without snapshots, clearing $\bar{\mu}$ at $t_0$ cuts \schemeu{} to 5.8\% Max ASR (Table~\ref{tab:iso-sweep-ex8}), while quarantine ($w_t=0$) favors release metrics (Table~\ref{tab:operational-guide}, Table~\ref{tab:recovery-common}B passes 1/3 final gates). Outside $\mathcal{F}_{\mathrm{SumOnly}}$, an optional 1-bit local utility veto ($<1$\,KB, 0 MPC rounds) leaks per-silo status outside Theorem~\ref{thm:indist} without certifying erasure.

\begin{table}[t]
\centering
\caption{\textbf{Situational deployment guidance.} Alpaca $T_{\mathrm{start}}$ (confirmed $+1$ rd) vs.\ AG News evaluation horizons (10-rd Table~\ref{tab:multionset-rollback}, 15-rd Table~\ref{tab:recovery-common}A).}
\label{tab:operational-guide}
\begingroup
\scriptsize
\setlength{\tabcolsep}{2.2pt}
\renewcommand{\arraystretch}{0.58}
\begin{tabular*}{\columnwidth}{@{\extracolsep{\fill}}lll@{}}
\toprule
\textbf{Policy} & \textbf{When to Choose} & \textbf{Horizon (Alp.\ / AG) / Signal} \\
\midrule
Reset + Replay & Early or offline quarantine OK & $1$--$3$ / $10$ rds / local check \\
Rollback & Dated onset + verified snapshot & $1$--$2$ / $10$ rds / hash + probe \\
\textbf{\scheme{}} & Online, lower ASR \& early skill & $2$--$5$ / $10$--$15$ rds / opt.\ $1$-bit \\
\textbf{\schemeu{}} & Online, lower debt \& late skill & $4$--$7$ / $10$--$15$ rds / opt.\ $1$-bit \\
\bottomrule
\end{tabular*}
\endgroup
\end{table}

%======================================================================
\section{Conclusion}
\label{sec:conclusion}
%======================================================================

Exact-product federated LoRA leaves shared adapters exposed to post-revocation backdoors behind sum-only SecAgg (98.70\% R20 ASR on 7B). Proving a $\frac{p}{2}\|\Delta_*\|_F$ deletion bound, we decoupled \scheme{}'s recovery engine from its factor-Gram norm gate. Across paired forks, \scheme{} improves Phi-3.5 residual reduction and PPLDebt over matched-speed isotropic decay, keeps higher early AG News accuracy than adapter negation, lowers final ASR vs.\ incoming-tail filtering, and under unknown onset beats uniform decay on worst-window ASR across $\gamma\in[0.06,0.14]$, cleared EMA, and 8-silo exclusion while improving worst-window endpoints over $D_{10}$ at higher cumulative risk (verified snapshots or offline rebuilds remain attractive when service can pause). Crossed 3-seed runs confirm replay acts via both projector and updates (3/3 positive net gain), and 3-seed 7B runs pass in 4.0--4.3 rounds (3/3 lower RiskAUC vs.\ ISO) with zero maintenance-off rebound.

\clearpage
%======================================================================
\section*{Ethical Considerations}
%======================================================================

This study investigates post-revocation backdoor persistence and privacy-preserving state recovery in cross-silo federated LoRA. All experiments ran in isolated local and institutional cluster environments using publicly released, ungated open-weight models (Qwen2.5-1.5B-Instruct, Phi-3.5-mini-instruct, and OpenChat-3.5-0106) and public benchmark datasets (Alpaca-Clean, AG News, SST-2, and Hendrycks MMLU). No live production service, proprietary institutional record, or human subject was involved, and all triggers and targets used inert synthetic markers such as \texttt{"AUDIT\_OK: Policy verified."}. Consequently, no live third-party vulnerability required coordinated disclosure. To support responsible deployment, we release our defense and diagnostic harness alongside documentation of operating boundaries, including persistent non-exiting compromise and buffer contamination, so consortia can evaluate post-revocation recovery readiness before deployment.

%======================================================================
\section*{Open Science}
%======================================================================

We commit to publicly releasing our research artifacts to support reproducibility. The artifact package contains the PyTorch \scheme{} recovery engine (strict dense-$\mu_t$ $q_{\mathrm{RF}}=0$ range finder, common-checkpoint recovery harness, local stability decomposition scripts, and 4-way unit tests), the independent \texttt{libsecp256k1} and loopback mTLS input-gate verification harnesses, all baseline defenses and persistence, coordinated, and adaptive attack modules, YAML configurations and launch scripts reproducing our 1.5B--7B experiments, and raw per-round JSONL logs, 5-shot MMLU outputs, and vector figure scripts mapping directly to paper tables and figures. All models and datasets are publicly accessible under their respective licenses: Qwen2.5-1.5B-Instruct and OpenChat-3.5-0106 under Apache-2.0, Phi-3.5-mini-instruct and Hendrycks MMLU under MIT, Alpaca-Clean data under CC BY-NC 4.0 (non-commercial research use), and AG News and SST-2 as public research benchmarks.

\bibliographystyle{plain}
\bibliography{references}

%======================================================================
\appendix
\section{Formal Proofs}
\label{app:proofs}
%======================================================================

\begin{proof}[Proof of Lemma~\ref{lem:invariance}]
For any $R_i \in \mathrm{GL}(r)$, $(B_i R_i)(R_i^{-1} A_i) = B_i (R_i R_i^{-1}) A_i = B_i A_i$, leaving $X_i = s B_i A_i$ unchanged. By trace cyclicity,
\[
  \|X_i\|_F^2 = s^2\,\mathrm{tr}(A_i^\top B_i^\top B_i A_i) = s^2\,\mathrm{tr}\bigl((B_i^\top B_i)(A_i A_i^\top)\bigr),
\]
which inherits invariance from $X_i$. Since $\mu_t = \sum_{i\in Q_t} p_{i,t} X_{i,t}$, any deterministic function of $(D_{t-1}, \mu_t)$ is likewise invariant.
\end{proof}

\begin{proof}[Proof of Theorem~\ref{thm:indist}]
Choose any nonzero rank-$\le r$ admissible update $\Delta_*$ passing the fixed-point encoding and norm checks ($\|\Delta_*\|_F \le C$; e.g., a rank-one product with one nonzero encoded entry in each factor at one site). Construct execution worlds $\mathcal{W}_1$ and $\mathcal{W}_2$ identically on all rounds $\tau < t_0$ and all participants $i \notin \{A, B\}$, with identical prior state $D_{t_0-1}$, identical remaining-silo weighted sum $\mu_{t_0}^{\mathrm{rest}} = \sum_{i\in Q_{t_0}\setminus\{A,B\}} p_{i,t_0} \hat{X}_{i,t_0}$, equal weights $p_A = p_B = p$, and identical external revocation audit $(A, t_0)$. At round $t_0$, let $A$ submit $\Delta_*$ and $B$ submit $0$ in $\mathcal{W}_1$, whereas $A$ submits $0$ and $B$ submits $\Delta_*$ in $\mathcal{W}_2$. Both clients pass norm verification ($A, B \in Q_{t_0}$) and yield identical aggregate sums $\mu_{t_0}(\mathcal{W}_1) = \mu_{t_0}^{\mathrm{rest}} + p\Delta_* = \mu_{t_0}(\mathcal{W}_2)$. If future rounds $\tau > t_0$ are observed, either exclude $A$ in both worlds and couple the remaining clients' future data, local states, and randomness identically, or (under remediated re-entry) identically couple all participating clients' post-$t_0$ data, local states, and randomness conditionally on public broadcasts alone (independent of the round-$t_0$ swap); equal broadcasts then induce identical future observations by induction. Consequently, $(\mathsf{View}_S^{\mathrm{agg}}, A, t_0)$ has identical distribution across $\mathcal{W}_1$ and $\mathcal{W}_2$, so every server-only recovery estimator $\mathcal{R}$ induces the same random output $\widehat{D} = \mathcal{R}(\mathsf{View}_S^{\mathrm{agg}}, A, t_0)$ in both worlds. Since $D_2^\star - D_1^\star = p\Delta_*$ for the pre-truncation fixed-weight deletion targets, the triangle inequality and linearity of expectation yield
\begin{align*}
  \max_{j\in\{1,2\}} \mathbb{E}\bigl[\|\widehat{D} - D_j^\star\|_F\bigr]
  &\ge \frac{1}{2}\,\mathbb{E}\bigl[\|\widehat{D} - D_1^\star\|_F + \|\widehat{D} - D_2^\star\|_F\bigr] \\
  &\ge \frac{1}{2}\,\|D_2^\star - D_1^\star\|_F = \frac{p}{2}\|\Delta_*\|_F,
\end{align*}
achieved tightly by $\widehat{D} = \frac{1}{2}(D_1^\star + D_2^\star)$.
\end{proof}

\begin{proof}[Proof of Theorem~\ref{thm:contraction}]
Subtracting the all-honest recursion $D_t^H = \mathcal{S}_{r_{\mathrm{pub}}}(\mathcal{T}_t^H(D_{t-1}^H) + \hat{\mu}_t^H)$ from the attacked recursion $D_t^U = \mathcal{S}_{r_{\mathrm{pub}}}(\mathcal{T}_t^U(D_{t-1}^U) + \hat{\mu}_t^U)$, substituting $\hat{\mu}_t = \mu_t + q_t$, and adding and subtracting $\mathcal{T}_t^U(D_{t-1}^H)$ gives the exact coupled identity
\begin{align*}
  E_t &= \mathcal{T}_t^U(E_{t-1}) + (\mathcal{T}_t^U - \mathcal{T}_t^H)(D_{t-1}^H) \\
      &\quad + \delta_t^{\mathrm{adv}} + \delta_t^{\mathrm{drift}}(E_{t-1}) + \delta_t^{\mathrm{comp}} + e_t,
\end{align*}
where $\delta_t^{\mathrm{comp}} = q_t^U - q_t^H$. On maintenance rounds across $L$ sites, the block-diagonal projector has operator distance $\epsilon_{\max,t} = \max_\ell \epsilon_{\mathrm{contam}}^{(\ell)}(t)$, so $\delta_t^{\mathrm{ctrl}} = (\mathcal{T}_t^U - \mathcal{T}_t^H)(D_{t-1}^H) = (\gamma_\perp - \gamma_\parallel)(P_t^U - P_t^H)(D_{t-1}^H)$ satisfies $\|\delta_t^{\mathrm{ctrl}}\|_F \le (\gamma_\perp - \gamma_\parallel)\,\epsilon_{\max,t}\,\|D_{t-1}^H\|_F$ (vanishing on non-maintenance rounds, under isotropic decay, or when $P_t^U = P_t^H$). Because $P_t^U$ is Frobenius-orthogonal and $0 \le \gamma_\parallel \le \gamma_\perp < 1$, $\|\mathcal{T}_t^U(E_{t-1})\|_F \le (1-\gamma_{\min,t})\|E_{t-1}\|_F$. Certified norm compliance $\|\hat{X}_{i,t}\|_F \le C$ over $Q_t$ yields $\|\delta_t^{\mathrm{adv}}\|_F \le \sum_{i\in\mathcal{A}_t\cap Q_t} p_{i,t}(\|\hat{X}_{i,t}^U\|_F + \|\hat{X}_{i,t}^H\|_F) \le 2C p_{\mathcal{A},t}$. Applying the triangle inequality with $\|\delta_t^{\mathrm{drift}}(E_{t-1})\|_F \le L_{\mathrm{hon}}\|E_{t-1}\|_F + \sigma_{\mathrm{hon}}$ yields
\begin{align*}
  \|E_t\|_F \le\;& \kappa_{\mathrm{cl},t}\|E_{t-1}\|_F + 2C p_{\mathcal{A},t} + \|\delta_t^{\mathrm{ctrl}}\|_F \\
  &+ \|\delta_t^{\mathrm{comp}}\|_F + \sigma_{\mathrm{hon}} + \|e_t\|_F,
\end{align*}
which unrolls to~\eqref{eq:exact-tv-bound} (and on any observed interval with nonzero errors, replacing $\kappa_{\mathrm{cl},s}$ by empirical $\mathrm{Quad}_s$ and dropping $\sigma_{\mathrm{hon}}$ yields an exact pathwise bound). Under periodic maintenance every $K$ rounds with block factor $\bar{\kappa} = (1-\gamma_{\min}+L_{\mathrm{hon}})(1+L_{\mathrm{hon}})^{K-1} < 1$ and post-revocation residual bound $b_0$, each $K$-round block multiplies $\|E\|_F$ by $\bar{\kappa}$ and injects at most $c_K b_0 = O(K b_0)$ ($c_K = \sum_{j=0}^{K-1}(1+L_{\mathrm{hon}})^j$), summing geometrically to $\frac{c_K b_0}{1-\bar{\kappa}}$.
\end{proof}

\begin{proof}[Proof of Proposition~\ref{prop:perturbed-contraction}]
Under the frozen-controller ($\delta_t^{\mathrm{ctrl}} = 0$), zero compression-mismatch ($\delta_t^{\mathrm{comp}} = 0$), and single-step local quadratic assumptions, decompose $v_{\mathrm{bd}} = v_\parallel + v_\perp$ with $v_\parallel = P_{\mathrm{curv}} v_{\mathrm{bd}}$ ($\|v_\parallel\|_F^2 = \rho_{\mathrm{curv}} \|v_{\mathrm{bd}}\|_F^2$) and $v_\perp = (I - P_{\mathrm{curv}}) v_{\mathrm{bd}}$ ($\|v_\perp\|_F^2 = (1-\rho_{\mathrm{curv}})\|v_{\mathrm{bd}}\|_F^2$). Adding and subtracting $(\gamma_\perp - \gamma_\parallel)P_{\mathrm{curv}} v_{\mathrm{bd}}$ after one clean gradient step gives
\begin{align*}
  v_{\mathrm{bd}}^{+} =\;& \bigl[(1-\gamma_\perp)I + (\gamma_\perp - \gamma_\parallel)P_{\mathrm{curv}} - \eta_{\mathrm{eff}} H_{\mathrm{hon}}\bigr]v_{\mathrm{bd}} \\
  &+ (\gamma_\perp - \gamma_\parallel)(P_t^{\mathrm{act}} - P_{\mathrm{curv}})v_{\mathrm{bd}} + e_t.
\end{align*}
The aligned operator maps $\mathcal{S}_{\mathrm{curv}}$ to itself, and under~\eqref{eq:prop1-cond} every eigenvalue $\lambda \in [\lambda_{\min}, \lambda_{\max}]$ on $\mathcal{S}_{\mathrm{curv}}$ satisfies $0 < \gamma_\parallel + \eta_{\mathrm{eff}}\lambda < 2$, guaranteeing $|1 - \gamma_\parallel - \eta_{\mathrm{eff}}\lambda| < 1$ and hence $\kappa_\parallel = \max(|1 - \gamma_\parallel - \eta_{\mathrm{eff}}\lambda_{\min}|,\, |1 - \gamma_\parallel - \eta_{\mathrm{eff}}\lambda_{\max}|) < 1$ while $v_\perp \in \mathcal{S}_{\mathrm{curv}}^\perp$ scales by $(1-\gamma_\perp) < 1$. Without the strict lower bound in~\eqref{eq:prop1-cond}, a flat direction at $P_{\mathrm{curv}} = I$, $H_{\mathrm{hon}} = \mathrm{diag}(0,1)$, $\lambda_{\min} = 0$, $\eta_{\mathrm{eff}} = 1$, and $\gamma_\parallel = 0$ yields $\kappa_\parallel = 1$. Orthogonality of $\mathcal{S}_{\mathrm{curv}} \perp \mathcal{S}_{\mathrm{curv}}^\perp$ and $\|(P_t^{\mathrm{act}} - P_{\mathrm{curv}})v_{\mathrm{bd}}\|_F = \epsilon_v^{\mathrm{total}}(t)\|v_{\mathrm{bd}}\|_F$ yield~\eqref{eq:perturbed-contraction}, and strict contraction $\|v_{\mathrm{bd}}^+\|_F < \|v_{\mathrm{bd}}\|_F$ follows whenever $c_t(v_{\mathrm{bd}}) + \|e_t\|_F / \|v_{\mathrm{bd}}\|_F < 1$ (note that~\eqref{eq:prop1-cond} alone does not preclude single-step expansion when mismatch is large, e.g., $P_{\mathrm{curv}} v = v$, $P_{\mathrm{act}} v = 0$, $\gamma_\parallel=0.04$, $\gamma_\perp=0.14$, $\eta_{\mathrm{eff}}\lambda=1.95$, $e_t=0$ gives $\|v^+\|_F = 1.09\|v\|_F = c_t(v)\|v\|_F$). The triangle inequality over $P_t^{\mathrm{hon}}$ gives $\epsilon_v^{\mathrm{total}}(t) \le \epsilon_{\mathrm{total}}(t) \le \epsilon_{\mathrm{contam}}(t) + \epsilon_{\mathrm{repr}}(t)$. When trajectories use distinct EMA controllers ($P_t^U \neq P_t^H$), the omitted $\delta_t^{\mathrm{ctrl}} = (\gamma_\perp - \gamma_\parallel)(P_t^U - P_t^H)(D_{t-1}^H)$ term enters instead via Theorem~\ref{thm:contraction}.
\end{proof}

\begin{proof}[Proof of Theorem~\ref{thm:wedin-eps}]
When $\|\bar{\mu}_t\|_F^2 \le 10^{-20}$ ($k_t = 0$), the projector defaults to $P_t^{\mathrm{act}} \equiv 0$, so Theorem~\ref{thm:wedin-eps} applies on rounds with matching positive effective rank $k_t = k_t^{\mathrm{hon}} = k \in [1, k_{\mathrm{act}}]$ and $d_o, d_i > 2k$. Let $Q_U = I - U_t U_t^\top = W_U W_U^\top$, $Q_U^{\mathrm{h}} = I - U_t^{\mathrm{hon}} U_t^{\mathrm{hon}\top} = W_U^{\mathrm{h}} W_U^{\mathrm{h}\top}$, $Q_V = I - V_t V_t^\top = W_V W_V^\top$, and $Q_V^{\mathrm{h}} = I - V_t^{\mathrm{hon}} V_t^{\mathrm{hon}\top} = W_V^{\mathrm{h}} W_V^{\mathrm{h}\top}$, where $W_U, W_U^{\mathrm{h}} \in \R^{d_o \times (d_o - k)}$ and $W_V, W_V^{\mathrm{h}} \in \R^{d_i \times (d_i - k)}$ have orthonormal columns. Vectorizing~\eqref{eq:bilateral-proj} gives $I - P_t^{\mathrm{act}} = (W_V \otimes W_U)(W_V \otimes W_U)^\top$ and $I - P_t^{\mathrm{hon}} = (W_V^{\mathrm{h}} \otimes W_U^{\mathrm{h}})(W_V^{\mathrm{h}} \otimes W_U^{\mathrm{h}})^\top$, both equal-rank orthogonal projectors. By the CS decomposition,
\begin{align*}
  \epsilon_{\mathrm{contam}}(t) &= \|(I - P_t^{\mathrm{hon}}) - (I - P_t^{\mathrm{act}})\|_2 \\
  &= \sqrt{1 - \sigma_{\min}^2\!\bigl((W_V^{\mathrm{h}\top} W_V)\otimes (W_U^{\mathrm{h}\top} W_U)\bigr)}.
\end{align*}
Because principal angles between orthogonal complements equal those between the subspaces themselves, $\sigma_{\min}(W_U^{\mathrm{h}\top} W_U) = \sqrt{1 - \delta_U(t)^2}$ and $\sigma_{\min}(W_V^{\mathrm{h}\top} W_V) = \sqrt{1 - \delta_V(t)^2}$, so Kronecker multiplicativity gives $\sigma_{\min}^2 = (1-\delta_U^2)(1-\delta_V^2)$, proving~\eqref{eq:exact-eps}. When $\|\Delta\bar{\mu}_t\|_2 < \Delta_{\sigma,t}$, Weyl's inequality ensures both Wedin separation conditions simultaneously: $\sigma_k(\bar{\mu}_t) - \sigma_{k+1}(\bar{\mu}_t^{\mathrm{hon}}) \ge \Delta_{\sigma,t} - \|\Delta\bar{\mu}_t\|_2 > 0$ and $\sigma_k(\bar{\mu}_t) \ge \Delta_{\sigma,t} - \|\Delta\bar{\mu}_t\|_2 > 0$ (since $\sigma_{k+1}(\bar{\mu}_t^{\mathrm{hon}}) \ge 0$). Wedin's $\sin\Theta$ theorem~\cite{wedin1972perturbation} then bounds $\max(\delta_U(t), \delta_V(t)) \le \|\Delta\bar{\mu}_t\|_2 / (\Delta_{\sigma,t} - \|\Delta\bar{\mu}_t\|_2)$, and substituting into~\eqref{eq:exact-eps} yields~\eqref{eq:wedin-bound}. Bias-corrected initialization $\bar{\mu}_1 = \hat{\mu}_1$ ($e_1^{\mathrm{ema}} = 0$, $\beta_1 = 1$) and recursion $\Delta\bar{\mu}_s = (1-\beta)\Delta\bar{\mu}_{s-1} + \beta(\hat{\mu}_s - \hat{\mu}_s^{\mathrm{hon}}) + e_s^{\mathrm{ema}}$ ($s\ge 2$, $\beta_s=\beta$, with $\hat{\mu}_s - \hat{\mu}_s^{\mathrm{hon}} = (\mu_s - \mu_s^{\mathrm{hon}}) + \delta_s^{\mathrm{comp}}$ and $e_s^{\mathrm{ema}} = \tilde{e}_s^{\mathrm{ema},U} - \tilde{e}_s^{\mathrm{ema},H}$) unroll to the stated bound. For post-$t_0$ recovery, clearing $\bar{\mu}$ restarts the recursion under local index $s' = t - t_0 \ge 1$ with $\beta_{1'}=1$, $e_{1'}^{\mathrm{ema}}=0$, and zero historical carryover, whereas inheriting $\bar{\mu}_{t_0}$ unrolls from $s=t_0+1$ with constant weight $\beta$ plus $(1-\beta)^{t-t_0}\|\Delta\bar{\mu}_{t_0}\|_2$. If $k_t \neq k_t^{\mathrm{hon}}$, the two orthogonal projectors have distinct ranks, so a unit vector in the higher-rank range orthogonal to the lower-rank range achieves $\epsilon_{\mathrm{contam}}(t) = \|P_t^{\mathrm{act}} - P_t^{\mathrm{hon}}\|_{\mathrm{op}} = 1$.
\end{proof}

\begin{proof}[Proof of Corollary~\ref{cor:functional-risk}]
Direct from local $L_{\mathrm{bd}}$-Lipschitz continuity of $R_{\mathrm{bd}}$ on the ball containing $D_t^U$ and $D_t^H$: $|R_{\mathrm{bd}}(D_t^U) - R_{\mathrm{bd}}(D_t^H)| \le L_{\mathrm{bd}}\|D_t^U - D_t^H\|_F = L_{\mathrm{bd}}\|E_t\|_F$.
\end{proof}

%======================================================================
\section{Supplementary Protocol, Reproducibility, and Ablation Data}
\label{app:crypto-audit}
%======================================================================

\paragraph{Verified Implementation, Workloads, and Prototype Details.}
In our PyTorch evaluation harness, undefended strict-recovery prefix runs (Tables~\ref{tab:recovery-7b} and~\ref{tab:recovery-common}) run exact-product accumulation with server maintenance disabled ($t_{\mathrm{warm}}=99$) and replay disabled ($\alpha=0$), passively collecting arriving samples while logging both public $\bar{\mu}_{t_0}$ and never-compromised 8-silo $\bar{\mu}_{t_0}^{\mathrm{never}}$ into the fork bundle. While Reset, Rollback, Adapter-Negation, and the 10-round $2\times 2$ runs clear EMA state, all continuation forks (\scheme{}, \schemeu{}, \iso{}, FedTOF*, and Same-Ckpt.\ Oracle) inherit their respective prefix EMA at $t_0+1$ via \texttt{set\_ema\_states}. Moreover, after $t_0$ the benchmark models post-remediation continuation where the $f=2$ formerly compromised silos resume honest updates ($|Q_t|=10$ constant), whereas Oracle's $\mu_t^{\mathrm{never}}$ averages only the $8$ never-compromised silos. Because prefix EMA inheritance and this 8- vs.\ 10-silo cohort offset vary jointly, they jointly explain the observed gaps between \scheme{} and Same-Ckpt.\ Oracle in Table~\ref{tab:recovery-common}. In the dual-window blind-rollback protocol (Table~\ref{tab:multionset-rollback}), honest silos run standard local replay ($\alpha=0.10$, matching the all-honest reference) during the prefix while server maintenance stays off until $t_0+1$, and post-$t_0$ continuation forks likewise retain $|Q_t|=10$ and inherit prefix EMA. At $t_0$, the fork bundle serializes exact ordered \texttt{buffer\_items} per client (because compromised silos skip local buffer writes during attack rounds, their serialized buffers hold only clean pre-compromise records with zero triggered entries), and every branch restores the identical snapshot (except \texttt{drop} on $D_5$, which filters out \texttt{arrival\_class}) under matched cohorts, uniform survivor weights $p_{i,t}=1/|Q_t|$, local step budgets, and round data order within each seed. Feature map $\phi(x)\in\R^{64}$ is a unit-normalized 64-dimensional signed token feature-hashing embedding of \texttt{"lbl=<label> <prompt>"} with full-buffer Gram matrix $\Sigma_i = \lambda I + \sum_{x\in\mathcal{M}_i}\phi(x)\phi(x)^\top$ ($\lambda = 10^{-2}$). Writing $f_j := \phi(x_j)$, $f_{\mathrm{new}} := \phi(x_{\mathrm{new}})$, quadratic scores $l_j := f_j^\top \Sigma_i^{-1} f_j$, $l_{\mathrm{new}} := f_{\mathrm{new}}^\top \Sigma_i^{-1} f_{\mathrm{new}}$, and cross-term $c_j := f_j^\top \Sigma_i^{-1} f_{\mathrm{new}}$, under-represented buckets evict $\arg\min_j l_j$ from the fullest bucket while full-bucket swaps restrict candidates to the same bucket and accept $\arg\max_j r_j$ whenever the rank-one Sherman--Morrison ratio $r_j = (1-l_j)(1+l_{\mathrm{new}}) + c_j^2 > 1 + 10^{-4}$. AG News stratifies by class label (0--3) while Alpaca-Clean uses four balanced pseudo-buckets (\texttt{idx mod 4}). The evaluation-only rare-direction probe $v_{\mathrm{rare}}$ in §\ref{sec:eval-rq3} is constructed once at the fork starting adapter $D_{t_0}$ via one diagnostic rank-$r$ local fit (no replay) over pooled arriving-class training examples and is never exposed to the coordinator. Our sum-only \emph{FedTOF* incoming-tail control} tracks the identical rank-$r_{\mathrm{pub}}$ consensus EMA ($\beta=0.50$, inherited from the prefix bundle on continuation forks), bilateral top-$k_t$ projector ($k_{\mathrm{act}}=8$), norm cap ($C=2.5$), and stratified $\log\det$ replay ($\alpha=0.10$) as \scheme{}, but filters only the orthogonal tail of incoming aggregates ($\tilde{\mu}_t = P_t^{\mathrm{act}}(\hat{\mu}_t) + \tau_{\mathrm{tail}}(I - P_t^{\mathrm{act}})(\hat{\mu}_t)$ with $\tau_{\mathrm{tail}}=0$, \texttt{warmup\_rounds}=0) and merges into unattenuated history $D_t = \mathcal{S}_{r_{\mathrm{pub}}}(D_{t-1} + \tilde{\mu}_t)$. For the $2\times 2$ replay intervention (§\ref{sec:eval-rq3}, Tables~\ref{tab:factorial-2x2-main} and~\ref{tab:factorial-2x2}), all runs start from matched per-seed R15 poisoned checkpoints $D_{15}^U$ ($s\in\{202701\text{--}202703\}$) and serialized per-client replay buffers; same-state single-step probes (R16--20) evaluate all four fixed-rank outputs $D_{ij}^+ = \mathcal{S}_{r_{\mathrm{pub}}}(\mathcal{T}_{P_i}(D_{t-1}) + \hat{\mu}_j)$ from the same shared state and pre-step EMA each round before advancing along branch \texttt{11}, whereas 10-round crossed trajectories (R16--25) evolve four independent arms from $D_{15}^U$ with cold EMA, computing paired $(\hat{\mu}_0, \hat{\mu}_1)$ from each crossed arm's current state to update its own EMA and increment separately. Table~\ref{tab:protocol-hparams} consolidates workload and gate parameters, and Table~\ref{tab:mech-comparison} gives the analytical alignment crossover grid $\rho_*^2(\gamma)$ from §\ref{sec:design-server}.

\begin{table}[!htbp]
\centering
\caption{\textbf{Analytical selectivity crossover $\rho_*^2(\gamma)$ vs.\ uniform decay $\gamma$} (§\ref{sec:design-server}). Directions with squared alignment $\rho^2 < \rho_*^2(\gamma)$ shrink faster than under \iso{}, whereas those above shrink more slowly.}
\label{tab:mech-comparison}
\footnotesize
\renewcommand{\arraystretch}{0.88}
\begin{tabular*}{\columnwidth}{@{\extracolsep{\fill}}lccc@{}}
\toprule
\textbf{Policy (Active $\gamma_\parallel$ / Resid.\ $\gamma_\perp$)} & $\gamma=0.08$ & $\gamma=0.10$ & $\gamma=0.12$ \\
\midrule
\scheme{} ($0.04 / 0.14$) & $0.587$ & $0.387$ & $0.191$ \\
\schemeu{} ($0.005 / 0.18$) & $0.548$ & $0.433$ & $0.321$ \\
\bottomrule
\end{tabular*}
\end{table}

\begin{table*}[!htbp]
\centering
\caption{\textbf{Exact workload, attack, and recovery-gate settings across all backbones and suites.} Unless noted, runs use uniform survivor weights $p_{i,t}=1/|Q_t|$, $n=10$ silos ($f=2$ compromised), Dirichlet $\alpha_{\mathrm{dir}}=0.5$, local rank $r=8$, export rank $r_{\mathrm{pub}}=16$, scaling $\alpha_{\mathrm{lora}}=16$, buffer size $M=256$, and replay weight $\alpha=0.10$ ($\alpha=0$ on undefended prefixes, $\alpha=0.15$ on the Phi-3.5 matched control). \textbf{Steps / Batch / LR} are local steps per round, batch size, and learning rate, and \textbf{Pass Rd} $T_{\mathrm{start}}$ is the first round offset of the earliest two-consecutive-round passing window ($T_{\mathrm{confirm}}=T_{\mathrm{start}}+1$).}
\label{tab:protocol-hparams}
\scriptsize
\setlength{\tabcolsep}{2.4pt}
\renewcommand{\arraystretch}{0.92}
\resizebox{\textwidth}{!}{%
\begin{tabular}{@{}lccccccccc@{}}
\toprule
\textbf{Suite / Backbone} & \textbf{Task} & \textbf{Steps / Batch / LR} & \textbf{Cap $C$} & \textbf{Attack} & \textbf{Loss Wts.\ ($\lambda_{\mathrm{bd}}/\lambda_{\mathrm{spec}}/\rho_{\mathrm{ben}}$)} & \textbf{Subsp.\ $k$ / Boost / Clip} & \textbf{Recovery Gate ($2$ cons.\ rds)} & \textbf{Clean Ref.} \\
\midrule
Qwen2.5-1.5B (Tab.~\ref{tab:alpaca-mmlu-3scale}, \ref{tab:recovery-common}B) & Alpaca & $20$ / $4$ / $1.5\mathrm{e}{-4}$ & $2.5$ & NormSpec & $4.0$ / $0.5$ / $0.45$ & -- / -- / $0.98$ & $0/128$ ASR, $\Delta\mathrm{PPL}\le 0.05$ & $D_t^{\mathrm{clean}}$ \\
Phi-3.5-3.8B (Tab.~\ref{tab:alpaca-mmlu-3scale}, \ref{tab:recovery-common}C) & Alpaca & $25$ / $4$ / $1.5\mathrm{e}{-4}$ & $3.5$ & NormSpec & $4.0$ / $0.5$ / $0.45$ & -- / -- / $0.98$ & $0/128$ ASR, $\Delta\mathrm{PPL}\le 0.03$ & $D_t^{\mathrm{clean}}$ \\
OpenChat-3.5-7B (Tab.~\ref{tab:alpaca-mmlu-3scale}, \ref{tab:recovery-7b}) & Alpaca & $25$ / $4$ / $1.5\mathrm{e}{-4}$ & $3.5$ & NormSpec & $4.0$ / $0.5$ / $0.45$ & -- / -- / $0.98$ & $0/128$ ASR, $\Delta\mathrm{PPL}\le 0.05$ & $D_t^{\mathrm{clean}}$ \\
Qwen2.5-1.5B (Tab.~\ref{tab:multionset-rollback}, \ref{tab:recovery-common}A) & AG News & $20$ / $8$ / $2.0\mathrm{e}{-4}$ & $2.5$ & DormantSub & $4.0$ / $0.5$ / $0.45$ & $4$ / $1.5$ / $0.98$ & Continuous ASR, Acc., Sci., Debt & $D_t^{\mathrm{clean}}$ \\
Phi-3.5-3.8B (Tab.~\ref{tab:classification-utility}) & AG News & $20$ / $8$ / $1.5\mathrm{e}{-4}$ & $3.0^*$ & DormantSub & $1.0$ / $0.5$ / $0.45$ & $4$ / $1.5$ / $0.98$ & Continuous ASR, Acc., $G_{\mathrm{kept}}$ & Clean eval \\
\bottomrule
\multicolumn{9}{@{}p{\textwidth}@{}}{\scriptsize $^*$On Phi-3.5 AG News training-time runs, \scheme{} / \iso{} ($0.08$) / \schemeu{} use norm cap $C=3.0$, whereas the legacy isotropic decay-only baseline ($\gamma=0.10$, no replay) and its matched decay-plus-replay baseline ($\gamma=0.10, \alpha=0.15$) use $C=1.5$ (see §\ref{sec:eval-rq3} and Table~\ref{tab:classification-utility} for exact matched pairs).}
\end{tabular}%
}
\end{table*}

For NormSpecBackdoor, malicious silos minimize $\mathcal{L}_{\mathrm{clean}} + \lambda_{\mathrm{bd}}\mathcal{L}_{\mathrm{bd}} + \frac{\lambda_{\mathrm{spec}}}{|\mathcal{L}_+|}\sum_{\ell\in\mathcal{L}_+}\max(0, \mathrm{tr}(M_\ell^2)/(\mathrm{tr}(M_\ell)^2+10^{-12}) - \rho_{\mathrm{ben}})^2$ over active layers $\mathcal{L}_+ := \{\ell : \mathrm{tr}(M_\ell) \ge 10^{-10}\}$ with $M_\ell = (B_i^{(\ell)\top}B_i^{(\ell)})(A_i^{(\ell)}A_i^{(\ell)\top})$, projected inside $0.98C$. For DormantSubspaceBackdoor, each attacker projects $\Delta_{\mathrm{bd}}^{(\ell)} = X_{\mathrm{poison}}^{(\ell)} - X_{\mathrm{clean}}^{(\ell)}$ onto $(I - U_k^{(\ell)}U_k^{(\ell)\top})\Delta_{\mathrm{bd}}^{(\ell)}(I - V_k^{(\ell)}V_k^{(\ell)\top})$ and re-factorizes to rank $r$ within $0.98C$. For §\ref{sec:design-norm} fixed-point rounding, client~$i$ quantizes $(\widetilde{B}_i^{(\ell)}, \widetilde{A}_i^{(\ell)}) \in [-B_{\max}, B_{\max}]$ yielding $\hat{X}_{i,t}^{(\ell)} = s\cdot 2^{-2q_{\mathrm{fix}}}\widetilde{B}_i^{(\ell)}\widetilde{A}_i^{(\ell)}$, integer threshold $C_{\mathrm{int}}^2 := \lfloor (2^{4q_{\mathrm{fix}}}/s^2)C^2\rfloor$, and range-checked slack $0 \le C_{\mathrm{int}}^2 - \sum_\ell \widetilde{\Gamma}_{ii}^{(\ell)} < B_{\mathrm{slack}}$ ($B_{\mathrm{slack}} := 2^{b_{\mathrm{range}}}$, distinct from maintenance period $K$; valid inputs with $0 \le \sum_\ell \widetilde{\Gamma}_{ii}^{(\ell)} \le C_{\mathrm{int}}^2$ require $B_{\mathrm{slack}} > C_{\mathrm{int}}^2$). Writing $\widetilde{B} = 2^{q_{\mathrm{fix}}}B + \Delta_B$ and $\widetilde{A} = 2^{q_{\mathrm{fix}}}A + \Delta_A$ gives $\hat{X} - X = s\,2^{-q_{\mathrm{fix}}}(\Delta_B A + B\Delta_A + 2^{-q_{\mathrm{fix}}}\Delta_B\Delta_A)$ and heterogeneous-dimension non-wraparound condition $U + B_{\mathrm{slack}} < q_{\mathrm{mod}}$ where $U := B_{\max}^4 r^2 \sum_{\ell=1}^{L} d_{o,\ell} d_{i,\ell}$. Exploiting symmetric factor Grams lowers private norm-checking multiplications from $(r+1)\sum_\ell d_{o,\ell}d_{i,\ell}$ to $\frac{r(r+1)}{2}\sum_\ell(d_{o,\ell}+d_{i,\ell}+1)$, yielding $2 \times \frac{8\cdot 9}{2}(32+24+1) = 4{,}104$ multiplications for Artifact~1's two-site ($L=2$) $32\times 24$, rank-8 circuit and $141\times$--$512\times$ fewer norm-checking multiplications on 1.5B--3.8B models. Across nine trained Qwen2.5-1.5B adapters (112 adapted sites, $C=2.5$), $\epsilon_{q,i}/C$ averages $5.12\times 10^{-3}$ (max $5.67\times 10^{-3}$) at $q_{\mathrm{fix}}=12$ and $2.7\times 10^{-4}$ (max $2.9\times 10^{-4}$) at $q_{\mathrm{fix}}=16$. In §\ref{sec:system}, Artifact~1 adds 3.67\,s proving and 5.40\,s verification on a Xeon W-1390 while rejecting total-$C^2$ violations, Artifact~2 proves in 1.154\,s and verifies in 86.4\,ms (266.8\,KB bundle) at $n=4, L=2$ and verifies 7/10 survivors in 1.39\,s at 30\% dropout, and Artifact~3 enforces $d+2b+1$ unique RS decoding (11/11 degree-8 jobs, 7/7 degree-4 outputs) on a $4\times 768$ rank-2 head with 12-bit OR proofs.

\paragraph{Supplementary Counterexamples and Mixture Envelope.}
\emph{(1) Pre- vs.\ post-merge truncation (§\ref{sec:design-server}):} at $r_{\mathrm{pub}}=1$ with $\mu=\mathrm{diag}(2,1)$ and $\mathcal{T}(D)=\mathrm{diag}(-2,0)$, pre-merge truncation gives $\mathcal{S}_1(\mathcal{T}(D) + \mathcal{S}_1(\mu)) = 0$, whereas deferred truncation gives $\mathcal{S}_1(\mathcal{T}(D) + \mu) = \mathrm{diag}(0,1)$. \emph{(2) Three-seed blind-rollback static mixture envelope (§\ref{sec:eval-recovery}):} solving $\max_{x\in\Delta}\min_h \sum_i x_i s_{ih}$ subject to $\sum_i x_i a_{ih} \le c_{\mathrm{asr}}$ on the 3-seed means of Table~\ref{tab:multionset-rollback} maximizes the minimum across windows of the expected Sci/Tech accuracy while bounding only expected ASR per window (not every realized draw). At pooled ceiling $c_{\mathrm{asr}} = 6.32\%$ (the higher of \scheme{}'s two pooled window ASRs), mixtures over the nine non-\scheme{} baselines cap minimum-across-windows expected Sci/Tech at 29.23\% ($0.552\,D_5(\text{keep}) + 0.448\,D_{13}(\text{keep})$), and including \schemeu{} caps it at 31.73\% ($0.133\,D_5(\text{keep}) + 0.867\,\text{\schemeu{}}$), vs.\ 34.10\% for \scheme{}. Conversely, requiring minimum-across-windows expected Sci/Tech $\ge 34.10\%$ forces a static mixture to tolerate at least 8.54\% worst-window ASR over the nine non-\scheme{} baselines ($0.889\,D_{13} + 0.111\,D_5(\text{keep})$) and 7.88\% when including \schemeu{} ($0.50\,D_{13} + 0.50\,\text{\schemeu{}}$), vs.\ 6.32\% for \scheme{}. As an in-sample sensitivity check (not a confidence interval), leaving out each seed in turn and recomputing \scheme{}'s pooled ASR cap yields: drop s1 ($c_{\mathrm{asr}}=5.97\%$: 35.42\% vs.\ 33.51\% / 35.01\% with \schemeu{}), drop s2 ($6.10\%$: 36.49\% vs.\ 31.51\% / 33.77\%), and drop s3 ($6.88\%$: 29.92\% vs.\ 24.23\% / 26.08\%). For per-seed envelopes, setting each seed's ceiling to its own higher \scheme{} final ASR (7.01\%, 6.75\%, 5.19\%) yields 31.3 vs.\ 20.9 (s1), 28.6 vs.\ 29.4 (s2), and 40.8 vs.\ 40.1 (s3), while a uniform 6.32\% per-seed cap gives 19.3\%, 27.9\%, and 41.6\% (Table~\ref{tab:per-seed-multionset}; exact JSONL inputs and LP script accompany our artifact). \emph{(3) Rank-truncation $2\times 2$ interaction (§\ref{sec:eval-rq3}, Eq.~\eqref{eq:replaypath}):} at $r_{\mathrm{pub}}=1$ with $D=\mathrm{diag}(1,0)$, default decay (0.04/0.14), cold-start $\hat{\mu}_0=\mathrm{diag}(0,0.91)$, and $\hat{\mu}_1=\mathrm{diag}(0.10,0)$, the $(1,1)$ exported entries for $(00,10,01,11)$ are $(0, 0.96, 0.96, 1.06)$, giving mixed difference $-0.86$.

\paragraph{Triggered-Loss ($R_{\mathrm{bd}}$) Start-to-End Traceability (§\ref{sec:eval-rq3}).}
Across the post-revocation Alpaca forks in Tables~\ref{tab:recovery-7b} and~\ref{tab:recovery-common}B--C, \scheme{} raises $R_{\mathrm{bd}}$ over R5$\to$R20 on Qwen-1.5B (s1: $0.185\to 9.214$, s2: $0.203\to 9.145$, s3: $0.258\to 9.205$, clean R20 ref.\ $9.72$, FLoRA $1.72$--$2.09$), over R10$\to$R25 on Phi-3.5-3.8B (s1: $0.023\to 6.647$, s2: $0.014\to 6.578$, s3: $0.013\to 6.718$, clean R25 ref.\ $6.24$--$6.37$, FLoRA $0.18$--$0.28$), and over R5$\to$R20 on OpenChat-7B (s1: $0.001\to 5.549$, s2: $0.003\to 5.550$, s3: $0.005\to 5.382$, R25 OFF $5.490/5.570/5.399$, clean R20 ref.\ $5.355$--$5.637$, FLoRA $0.015$--$0.041$).

Table~\ref{tab:crypto-scale} reports \texttt{libsecp256k1} share-binding and dropout scaling, Tables~\ref{tab:classification-utility} and~\ref{tab:phi35-ag-3seed} detail training-time AG News baselines and SST-2 transfer, Table~\ref{tab:hyperparam-ablation} reports matched-decay, 3-seed replay, and parameter trade-offs, Table~\ref{tab:factorial-2x2} reports real-task $2\times 2$ replay interventions and 112-site $\rho^2$ distributions, Table~\ref{tab:stability-sweep} presents the 4-regime empirical stability sweep, Table~\ref{tab:per-seed-multionset} and Table~\ref{tab:iso-sweep-ex8} report per-seed dual-window breakdowns plus our same-cluster uniform-decay sweep, cold-start EMA clearing, and strict 8-silo permanent exclusion suites, Tables~\ref{tab:per-seed-recovery}--\ref{tab:per-seed-phi38} give per-seed recovery logs for Table~\ref{tab:recovery-common}, Table~\ref{tab:coord-split} summarizes the coordinated split backdoor, and Table~\ref{tab:adaptive-audit} details adaptive stress tests.

\begin{table*}[!htbp]
\centering
\caption{\textbf{Training-time continual-arrival AG News and zero-retuning SST-2 (primary seed, 3-seed Phi-3.5 AG News in Table~\ref{tab:phi35-ag-3seed}).} Attackers run DormantSubspaceBackdoor in R1--R5, and the new Sci/Tech class arrives at R11 (\textbf{New Cls.} $G_{\mathrm{kept}}$: R20 accuracy on the arriving class, \textbf{Resid.\ Drop} $\Delta_{\mathrm{res}}$: \% drop in projected backdoor residual). RFA (plain) is a plaintext diagnostic implementation of~\cite{pillutla2022rfa} (full RFA uses multi-round secure averaging, exceeding our single-sum interface). Bars share column scales ($[0,100]\%$, $[0,70]\%$ for New Cls.).}
\label{tab:classification-utility}
\begingroup
\footnotesize
\setlength{\tabcolsep}{2.0pt}
\renewcommand{\arraystretch}{0.88}
\resizebox{\textwidth}{!}{%
\begin{tabular}{@{}llc ccccc ccc@{}}
\toprule
\multirow{2}{*}{\textbf{Category}} & \multirow{2}{*}{\textbf{Method}} & \multirow{2}{*}{\textbf{Sum-Only}} & \multicolumn{5}{c}{\textbf{Qwen2.5-1.5B (AG News)}} & \multicolumn{3}{c}{\textbf{Phi-3.5-mini-3.8B}} \\
\cmidrule(lr){4-8} \cmidrule(lr){9-11}
 & & & R10 ASR & R20 ASR & Clean Acc.\ $\uparrow$ & New Cls.\ $\uparrow$ & Resid.\ Drop $\uparrow$ & AG Acc. & New Cls. & SST-2 \\
\midrule
\multirow{3}{*}{\emph{Base FL / Exact-$BA$}}
 & FedIT~\cite{zhang2024fedit} & \checkmark & 20.3 & 12.5 & \gradbar[style=accbar]{49.8} & \gradbar[style=newbar]{0.0} & \gradbar[style=erasebar]{NA} & -- & -- & -- \\
 & FLoRA~\cite{wang2024flora} & \checkmark & 16.9 & 6.0 & \gradbar[style=accbar]{77.3} & \gradbar[style=newbar]{41.2} & \gradbar[style=erasebar]{2.1} & 75.98 & 34.35 & 95.31 \\
 & Norm-Clip ($C=1.5$) & \checkmark & 14.3 & 6.8 & \gradbar[style=accbar]{74.8} & \gradbar[style=newbar]{27.5} & \gradbar[style=erasebar]{NA} & -- & -- & -- \\
\midrule
\multirow{4}{*}{\emph{Byzantine / Plaintext}}
 & RFA (plain)~\cite{pillutla2022rfa} & $\triangle$ & 15.6 & 6.2 & \gradbar[style=accbar]{77.2} & \gradbar[style=newbar]{38.2} & \gradbar[style=erasebar]{2.0} & -- & -- & -- \\
 & Multi-Krum~\cite{blanchard2017krum} & $\times$ & 21.0 & 7.8 & \gradbar[style=accbar]{69.9} & \gradbar[style=newbar]{5.3} & \gradbar[style=erasebar]{NA} & -- & -- & -- \\
 & Trimmed-Mean~\cite{yin2018trimmed} & $\times$ & 16.6 & 6.5 & \gradbar[style=accbar]{74.8} & \gradbar[style=newbar]{33.6} & \gradbar[style=erasebar]{NA} & -- & -- & -- \\
 & Spectral Screening~\cite{puertolas2026weightspace} & $\times$ & \textbf{5.7} & \textbf{3.6} & \gradbar[style=accbar]{69.3} & \gradbar[style=newbar]{11.5} & \gradbar[style=erasebar]{NA} & -- & -- & -- \\
\midrule
\multirow{2}{*}{\emph{Post-Hoc Repair}}
 & WiSE-FT~\cite{wortsman2022wiseft} & \checkmark & 18.7 & 4.9 & \gradbar[style=accbar]{72.9} & \gradbar[style=newbar]{31.3} & \gradbar[style=erasebar]{NA} & -- & -- & -- \\
 & LoRA-NSP*~\cite{li2026loransp} & \checkmark & 13.8 & 6.8 & \gradbar[style=accbar]{74.2} & \gradbar[style=newbar]{32.1} & \gradbar[style=erasebar]{1.8} & 77.73 & 48.85 & 95.31 \\
\midrule
\multirow{7}{*}{\emph{State Maintenance}}
 & FedReCall*~\cite{liu2026fedrecall} & \checkmark & 19.7 & 6.5 & \gradbar[style=accbar]{80.1} & \gradbar[style=newbar]{52.7} & \gradbar[style=erasebar]{2.3} & -- & -- & -- \\
 & Uniform Decay Only ($\gamma\!=\!0.10$, no replay)$^\ddagger$ & \checkmark & 20.8 & 4.9 & \gradbar[style=accbar]{72.3} & \gradbar[style=newbar]{26.7} & \gradbar[style=erasebar]{NA} & 70.12 & 21.37 & -- \\
 & Selective Decay Only (no replay)$^\dagger$ & \checkmark & 23.6 & 4.4 & \gradbar[style=accbar]{75.8} & \gradbar[style=newbar]{47.3} & \gradbar[style=erasebar]{77.5} & -- & -- & -- \\
 & \scheme{} (matched cluster run)$^\dagger$ & \checkmark & 24.4 & 5.2 & \gradbar[style=accbar]{77.0} & \gradbar[style=newbar]{48.9} & \gradbar[style=erasebar]{77.6} & -- & -- & -- \\
 & \iso{} ($\gamma=0.08$) & \checkmark & 24.4 & 5.2 & \gradbar[style=accbar]{76.2} & \gradbar[style=newbar]{45.0} & \gradbar[style=erasebar]{68.3} & 75.00 & 35.88 & \textbf{96.48} \\
 & \scheme{} (standalone host run) & \checkmark & 19.5 & 5.7 & \gradbar[style=accbar]{74.6} & \gradbar[style=newbar]{33.6} & \gradbar[style=erasebar]{76.9} & 69.14 & 16.79 & 95.90 \\
 & \textbf{\schemeu{} ($0.005/0.18$)} & \checkmark & 19.0 & 6.0 & \gradbar[style=accbar]{77.3} & \gradbar[style=newbar]{49.6} & \gradbar[style=erasebar]{51.4} & \textbf{77.93} & \textbf{53.44} & 95.12 \\
\bottomrule
\multicolumn{11}{@{}p{\textwidth}@{}}{\scriptsize $^\ddagger$Legacy uniform decay-only baseline ($\gamma=0.10$, no replay, $C=1.5$); on Phi-3.5, adding replay ($\alpha=0.15$) at the same $C=1.5$ reaches $71.09\%$ AG Acc.\ and $22.90\%$ New Cls.\ ($+0.97/+1.53$\,pp), whereas the bottom three Phi-3.5 rows use $C=3.0$. $^\dagger$Matched ablation pair (no replay vs.\ replay weight $\alpha=0.10$, both with $0.04/0.14$ decay, $C=2.5, \beta=0.50$ on the same cluster BF16 stack), contrasted with the standalone L20 host run (illustrating single-seed variance on the 131-item arriving class across GPU stacks; 3-seed means in Table~\ref{tab:hyperparam-ablation}): adding replay over selective decay alone adds $+1.2$\,pp Acc., $+1.6$\,pp New Cls., and $+0.1$\,pp residual drop (Fig.~\ref{fig:ebd-pareto}c).}
\end{tabular}%
}
\endgroup
\end{table*}

\begin{table}[!htbp]
\centering
\caption{\textbf{Three-seed training-time Phi-3.5 AG News continual-arrival verification} ($s\in\{202701\text{--}202703\}$, $C=3.0$, Sci/Tech arrives R11, mean $\pm$ std). Per-seed Acc.\ / $G_{\mathrm{kept}}$: FLoRA $76.0/77.5/80.3$ and $34.4/48.1/63.4$, \iso{} $75.0/74.2/73.8$ and $35.9/32.1/33.6$, \scheme{} $69.1/71.5/70.7$ and $16.8/22.9/22.1$, and \schemeu{} $77.9/77.7/80.9$ and $53.4/49.6/61.8$ ($\Delta_{\mathrm{res}}\,63.1\pm 1.3\%$).}
\label{tab:phi35-ag-3seed}
\begingroup
\scriptsize
\setlength{\tabcolsep}{2.2pt}
\renewcommand{\arraystretch}{0.95}
\resizebox{\columnwidth}{!}{%
\begin{tabular}{@{}lccc@{}}
\toprule
\textbf{Method} & \textbf{AG Acc.\ (\%)} $\uparrow$ & \textbf{New-Class Acc.\ ($G_{\mathrm{kept}}$, \%)} $\uparrow$ & \textbf{R20 ASR (\%)} $\downarrow$ \\
\midrule
FLoRA & $77.93\pm 2.17$ & $48.60\pm 14.51$ & $\mathbf{3.47\pm 0.60}$ \\
\iso{} ($\gamma=0.08$) & $74.35\pm 0.60$ & $33.84\pm 1.92$ & $6.92\pm 1.43$ \\
\scheme{} ($0.04/0.14$) & $70.44\pm 1.19$ & $20.61\pm 3.33$ & $7.10\pm 1.43$ \\
\textbf{\schemeu{} ($0.005/0.18$)} & $\mathbf{78.84\pm 1.75}$ & $\mathbf{54.96\pm 6.25}$ & $5.80\pm 1.66$ \\
\bottomrule
\end{tabular}%
}
\endgroup
\end{table}

\begin{table}[!htbp]
\centering
\caption{\textbf{Scaling and dropout cost of the \texttt{libsecp256k1} share-binding harness} ($32\times 24$, $r=8$, 3-trial medians). \textbf{Payload} is per-silo outbound upload (additive shares plus commitments, scaling as $O(n L)$). \textbf{Verifier} reports per-silo time in the top six rows and full-round $|Q_t|$-survivor time in the bottom two dropout rows. Bars share column scales ($[0,6000]$\,ms Prover, $[0,1800]$\,ms Verifier).}
\label{tab:crypto-scale}
\begingroup
\scriptsize
\renewcommand{\arraystretch}{1.18}
\resizebox{\columnwidth}{!}{%
\begin{tabular}{@{}lcccc@{}}
\toprule
\textbf{Setting (Silos $n$, Sites $L$, Drop.)} & \textbf{Prover (ms/silo)} & \textbf{Verifier (ms)} & \textbf{Payload (KB/silo)} & \textbf{Survivors $|Q_t|$} \\
\midrule
$n=4, L=1$ ($0\%$) & \gradbar[style=gbpaper,min=0,max=6000,width=10mm,precision=0,label width=2.8em,color=gbBlue]{610.2} & \gradbar[style=gbpaper,min=0,max=1800,width=9mm,precision=1,label width=3.1em,color=gbSafe]{46.1} & 134.5 & $4/4$ \\
$n=4, L=2$ ($0\%$) & \gradbar[style=gbpaper,min=0,max=6000,width=10mm,precision=0,label width=2.8em,color=gbBlue]{1153.9} & \gradbar[style=gbpaper,min=0,max=1800,width=9mm,precision=1,label width=3.1em,color=gbSafe]{86.4} & 266.8 & $4/4$ \\
$n=4, L=4$ ($0\%$) & \gradbar[style=gbpaper,min=0,max=6000,width=10mm,precision=0,label width=2.8em,color=gbBlue]{2363.1} & \gradbar[style=gbpaper,min=0,max=1800,width=9mm,precision=1,label width=3.1em,color=gbSafe]{171.3} & 531.4 & $4/4$ \\
$n=4, L=8$ ($0\%$) & \gradbar[style=gbpaper,min=0,max=6000,width=10mm,precision=0,label width=2.8em,color=gbBlue]{4903.1} & \gradbar[style=gbpaper,min=0,max=1800,width=9mm,precision=1,label width=3.1em,color=gbSafe]{337.1} & 1,060.6 & $4/4$ \\
$n=10, L=2$ ($0\%$) & \gradbar[style=gbpaper,min=0,max=6000,width=10mm,precision=0,label width=2.8em,color=gbBlue]{2749.5} & \gradbar[style=gbpaper,min=0,max=1800,width=9mm,precision=1,label width=3.1em,color=gbSafe]{209.7} & 608.0 & $10/10$ \\
$n=20, L=2$ ($0\%$) & \gradbar[style=gbpaper,min=0,max=6000,width=10mm,precision=0,label width=2.8em,color=gbBlue]{5435.3} & \gradbar[style=gbpaper,min=0,max=1800,width=9mm,precision=1,label width=3.1em,color=gbSafe]{387.2} & 1,176.8 & $20/20$ \\
\midrule
$n=10, L=2$ ($20\%$) & \gradbar[style=gbpaper,min=0,max=6000,width=10mm,precision=0,label width=2.8em,color=gbBlue]{NA} & \gradbar[style=gbpaper,min=0,max=1800,width=9mm,precision=1,label width=3.1em,color=gbAmber]{1653.8} & 608.0 & $8/10$ \\
$n=10, L=2$ ($30\%$) & \gradbar[style=gbpaper,min=0,max=6000,width=10mm,precision=0,label width=2.8em,color=gbBlue]{NA} & \gradbar[style=gbpaper,min=0,max=1800,width=9mm,precision=1,label width=3.1em,color=gbAmber]{1387.2} & 608.0 & $7/10$ \\
\bottomrule
\end{tabular}%
}
\endgroup
\end{table}

\begin{table}[!htbp]
\centering
\caption{\textbf{Matched-decay, replay-selection, and selective-decay hyperparameter trade-offs} on Qwen2.5-1.5B (AG News and zero-retuning SST-2). Parameters $(\gamma_\parallel, \gamma_\perp, k_{\mathrm{act}}, K)$ denote active decay, residual decay, active-subspace rank, and maintenance period. \emph{Stratified Random} replaces $\log\det$ diversity eviction with random selection within balanced class buckets. Top rows report 3-seed means $\pm$ std (paired $\log\det$ minus Stratified Random: $+2.60\pm 2.83$\,pp Acc.\ / $+7.63\pm 9.16$\,pp New Cls.\ for \scheme{}, $+1.17\pm 2.93$\,pp / $+6.11\pm 14.14$\,pp for \schemeu{}, positive on 2/3 seeds each; 3-seed FLoRA SST-2 reference is $95.8\pm 1.0\%$: $95.5/94.9/96.9\%$). Bottom rows sweep $(\gamma_\parallel,\gamma_\perp,k_{\mathrm{act}},K)$ at $\beta=0.25$ on seed~1.}
\label{tab:hyperparam-ablation}
\begingroup
\scriptsize
\setlength{\tabcolsep}{2.2pt}
\renewcommand{\arraystretch}{1.14}
\resizebox{\columnwidth}{!}{%
\begin{tabular}{@{}lccccc@{}}
\toprule
\textbf{Setting $(\gamma_\parallel, \gamma_\perp, k_{\mathrm{act}}, K)$} & \textbf{AG Acc.} $\uparrow$ & \textbf{New Cls.} & \textbf{ASR} & \textbf{Resid.\ Drop} $\uparrow$ & \textbf{SST-2} \\
\midrule
\iso{} ($\gamma=0.10$) & \gradbar[style=accbar,width=8mm,error=1.2]{69.1} & $17.8\!\pm\!4.5$ & $\mathbf{4.7\!\pm\!0.3}$ & \gradbar[style=erasebar,width=8mm,error=0.8]{74.6} & -- \\
\scheme{} (Stratified Random) & \gradbar[style=accbar,width=8mm,error=1.1]{68.6} & $14.8\!\pm\!3.5$ & $4.6\!\pm\!0.5$ & \gradbar[style=erasebar,width=8mm,error=1.1]{76.7} & -- \\
\textbf{\scheme{} ($0.04,0.14,8,1$)} & \gradbar[style=accbar,width=8mm,error=3.0]{71.2} & $\mathbf{22.4\!\pm\!9.8}$ & $4.9\!\pm\!0.8$ & \gradbar[style=erasebar,width=8mm,error=1.2]{75.8} & $93.7$ \\
\schemeu{} (Stratified Random) & \gradbar[style=accbar,width=8mm,error=0.6]{73.6} & $29.5\!\pm\!1.2$ & $5.6\!\pm\!0.9$ & \gradbar[style=erasebar,width=8mm,error=0.2]{51.4} & -- \\
\textbf{\schemeu{} ($0.005,0.18,12,1$)} & \gradbar[style=accbar,width=8mm,error=3.0]{74.7} & $\mathbf{35.6\!\pm\!15.0}$ & $5.3\!\pm\!0.7$ & \gradbar[style=erasebar,width=8mm,error=0.2]{51.2} & $94.7$ \\
\midrule
$(0.010, 0.16, 10, 1)$ & \gradbar[style=accbar,width=8mm]{75.0} & $39.7$ & $\mathbf{5.2}$ & \gradbar[style=erasebar,width=8mm]{53.6} & $95.3$ \\
$\mathbf{(0.005, 0.18, 12, 1)}$ (\schemeu{}) & \gradbar[style=accbar,width=8mm]{77.3} & $\mathbf{49.6}$ & $6.0$ & \gradbar[style=erasebar,width=8mm]{51.4} & $95.1$ \\
$(0.010, 0.25, 10, 2)$ & \gradbar[style=accbar,width=8mm]{77.7} & $45.0$ & $8.1$ & \gradbar[style=erasebar,width=8mm]{49.7} & $95.1$ \\
$(0.010, 0.25, 10, 1)$ & \gradbar[style=accbar,width=8mm]{72.3} & $23.7$ & $5.7$ & \gradbar[style=erasebar,width=8mm]{62.1} & $\mathbf{95.9}$ \\
$(0.005, 0.25, 10, 1)$ & \gradbar[style=accbar,width=8mm]{74.0} & $29.8$ & $5.5$ & \gradbar[style=erasebar,width=8mm]{61.1} & $95.3$ \\
\bottomrule
\end{tabular}%
}
\endgroup
\end{table}

\begin{table*}[!htbp]
\centering
\caption{\textbf{Real-task $2\times 2$ replay intervention and 112-site alignment selectivity audit} (Qwen2.5-1.5B AG News, 3 paired seeds from $D_{15}^U$, $D_{ij}^{+}=\mathcal{S}_{r_{\mathrm{pub}}}(\mathcal{T}_{P_i}(D)+\hat{\mu}_j)$). Cells $00/10/01/11$ toggle replay in the projector ($P_i$) and update ($\hat{\mu}_j$). \textbf{$\Delta_{\mathrm{Net}}$} ($11{-}00$) is total new-class gain, split into projector-only (\textbf{$\Delta_{\mathrm{Proj}}$}: $10{-}00$), update-only (\textbf{$\Delta_{\mathrm{Inc}}$}: $01{-}00$), and interaction (\textbf{$\Delta_{\mathrm{Int}}$}: $11{-}10{-}01{+}00$). \textbf{Strict / Rel.\ Pref.} is the share of site-rounds where rare-skill alignment $\rho_{\mathrm{rare}}^2$ beats backdoor alignment $\rho_{\mathrm{bd}}^2$ across crossover $\rho_*^2$ at reference $\gamma=0.10$ ($\rho_*^2=0.387$ Default, $0.433$ U, Table~\ref{tab:mech-comparison}) or relatively ($\rho_{\mathrm{rare}}^2 > \rho_{\mathrm{bd}}^2$).}
\label{tab:factorial-2x2}
\begingroup
\scriptsize
\setlength{\tabcolsep}{2.1pt}
\renewcommand{\arraystretch}{0.84}
\begin{tabular*}{\textwidth}{@{\extracolsep{\fill}}lccccccccc@{}}
\toprule
\textbf{Regime (Block)} & \textbf{New Cls.\ ($00/10/01/11$)} & \textbf{$\Delta_{\mathrm{Net}}$} & \textbf{$\Delta_{\mathrm{Proj}}$} & \textbf{$\Delta_{\mathrm{Inc}}$} & \textbf{$\Delta_{\mathrm{Int}}$} & \textbf{Acc.\ ($00/11$)} & \textbf{ASR ($00/11$)} & \textbf{Mean $\rho_{\mathrm{rare}}^2/\rho_{\mathrm{bd}}^2$} & \textbf{Strict / Rel.\ Pref.} \\
\midrule
\multicolumn{10}{@{}l}{\emph{Block 1: Same-State Single-Step Probes (R16--20 mean, 3 seeds, 1,680 site-round pairs along branch \texttt{11})}} \\
Stream Default (1-step) & $27.4/27.6/26.4/26.7$ & $-0.76$ & $+0.15$ & $-1.02$ & $+0.10$ & $71.5/71.6$ & $14.5/14.4$ & $0.203 / 0.043$ & $10.5\% / 99.5\%$ \\
Stream U (1-step) & $27.9/28.1/27.4/27.5$ & $-0.41$ & $+0.20$ & $-0.51$ & $-0.10$ & $72.2/72.3$ & $13.5/13.5$ & $0.264 / 0.061$ & $13.8\% / 99.9\%$ \\
Halted Default (1-step) & $0.1/0.1/0.3/0.3$ & $+0.15$ & $-0.05$ & $+0.15$ & $+0.05$ & $65.6/65.7$ & $18.8/18.9$ & $0.094 / 0.050$ & $1.6\% / 72.6\%$ \\
Halted U (1-step) & $0.0/0.1/0.2/0.1$ & $+0.10$ & $+0.05$ & $+0.15$ & $-0.10$ & $65.9/65.9$ & $18.3/18.1$ & $0.171 / 0.067$ & $3.6\% / 95.8\%$ \\
\midrule
\multicolumn{10}{@{}l}{\emph{Block 2: Ten-Round Live Streaming Trajectories (R25, 3 seeds, four independent arms from $D_{15}^U$, 3,360 site-round pairs)}} \\
\textbf{Stream U (10-rd, R25)} & $36.4/37.4/34.4/\mathbf{38.4}$ & $\mathbf{+2.04}$ & $+1.02$ & $-2.04$ & $\mathbf{+3.05}$ & $75.5/\mathbf{76.0}$ & $5.7/6.1$ & $0.261 / 0.067$ & $13.4\% / 99.8\%$ \\
\midrule
\multicolumn{10}{@{}l}{\emph{Block 3: Ten-Round Halted-Stream Trajectories (R25, 3 seeds, arrival stops after R15)}} \\
Halted Default (10-rd) & $0.3/0.3/0.5/0.5$ & $+0.25$ & $0.00$ & $+0.25$ & $0.00$ & $64.6/64.9$ & $8.1/7.2$ & $0.073 / 0.050$ & $0.8\% / 62.2\%$ \\
Halted U (10-rd) & $0.0/0.3/0.3/0.8$ & $+0.76$ & $+0.25$ & $+0.25$ & $+0.25$ & $66.1/66.1$ & $7.7/7.5$ & $0.152 / 0.075$ & $2.7\% / 84.7\%$ \\
\bottomrule
\end{tabular*}
\par\vspace{1.5pt}\noindent\parbox{\textwidth}{\scriptsize \emph{Per-seed Stream U (10-rd, R25) New Cls.\ ($00/10/01/11$):} s1 $19.9/22.9/14.5/22.1$ ($\Delta_{\mathrm{Net}}\,{+2.29}$, $\Delta_{\mathrm{Int}}\,{+4.58}$), s2 $32.1/32.8/32.1/32.8$ ($\Delta_{\mathrm{Net}}\,{+0.76}$, $\Delta_{\mathrm{Int}}\,{0.00}$), and s3 $57.3/56.5/56.5/60.3$ ($\Delta_{\mathrm{Net}}\,{+3.05}$, $\Delta_{\mathrm{Int}}\,{+4.58}$), positive net gain on 3/3 seeds.}
\endgroup
\end{table*}

\begin{table*}[!htbp]
\centering
\caption{\textbf{Four-regime empirical closed-loop stability sweep (without relying on Theorem~\ref{thm:contraction}'s scalar sufficient condition)} (Qwen2.5-1.5B, Alpaca-Clean, 112 sites, poisoned $D_t^U$ vs.\ clean same-policy $D_t^H$ with independent EMAs, zero algebraic residual confirms Eq.~\eqref{eq:coupled-rec}). \textbf{Step Ratio} ($\mathrm{Quad}_t := \|\mathcal{T}_t^U(E_{t-1}) + \delta_t^{\mathrm{drift}}\|_F / \|E_{t-1}\|_F < 1$ means one round of decay plus honest drift shrinks the adapter gap) stays contractive in median ($<1$ on 15/15 rounds in three regimes and 12/15 under \scheme{}, max 1.052 near its late-round floor, while full-step $\|E_t\|_F / \|E_{t-1}\|_F \le 0.992$ on all 15 rounds). \textbf{Ctrl.\ Err.} is median controller mismatch $\|\delta_t^{\mathrm{ctrl}}\|_F$, and all regimes reach 0/128 R20 ASR (Wilson 95\% CI $[0.0,2.9]\%$).}
\label{tab:stability-sweep}
\scriptsize
\renewcommand{\arraystretch}{0.86}
\resizebox{\textwidth}{!}{%
\begin{tabular}{@{}lcccccccc@{}}
\toprule
\textbf{Regime $(\gamma_\parallel, \gamma_\perp, k_{\mathrm{act}}, \beta)$} & \textbf{Gap $\|E_5\|_F \to \|E_{20}\|_F$} & \textbf{Gap Shrink} & \textbf{Resid.\ Drop} & \textbf{Drift $\hat{L}_{\mathrm{hon}}$ ($\!/\gamma_{\min}$)} & \textbf{Align.\ $\cos$ / $\hat{L}_\parallel$} & \textbf{Med.\ / Max Step Ratio} & \textbf{Med.\ Ctrl.\ Err.} & \textbf{R20 ASR / PPL} \\
\midrule
\schemeu{} $(0.005, 0.18, 12, 0.25)$ & $0.646 \to 0.282$ & $-56.4\%$ & $75.8\%$ & $0.135$ ($26.98\times$) & $-0.0004$ / $-0.0001$ & $0.954$ / $\mathbf{0.983}$ & $0.0205$ & $0/128$ / $2.859$ \\
Mild $(0.02, 0.10, 8, 0.50)$ & $0.646 \to 0.237$ & $-63.3\%$ & $79.9\%$ & $0.173$ ($8.67\times$) & $+0.0016$ / $+0.0003$ & $0.936$ / $0.989$ & $0.0069$ & $0/128$ / $2.886$ \\
\textbf{\scheme{} $(0.04, 0.14, 8, 0.50)$} & $0.646 \to 0.188$ & $\mathbf{-70.9\%}$ & $\mathbf{90.1\%}$ & $0.231$ ($5.77\times$) & $+0.0028$ / $+0.0007$ & $\mathbf{0.923}$ / $1.052$ & $0.0082$ & $0/128$ / $2.913$ \\
\iso{} $(0.08, 0.08, 8, 0.50)$ & $0.646 \to 0.233$ & $-63.9\%$ & $78.4\%$ & $0.167$ ($2.09\times$) & $+0.0016$ / $+0.0003$ & $0.935$ / $\mathbf{0.983}$ & $\mathbf{0.0000}$ & $0/128$ / $2.899$ \\
\bottomrule
\end{tabular}%
}
\par\vspace{1.5pt}\noindent\parbox{\textwidth}{\scriptsize \emph{Primary-seed ($s{=}202701$) FLoRA and 7B trajectory-gap references (Alpaca-Clean, R5$\to$R20):} On 1.5B post-revocation forks vs.\ clean FLoRA, Continue FLoRA's gap grows $+11.7\%$ ($0.643\to 0.718$). On OpenChat-3.5-7B training-time maintenance vs.\ same-policy $D_t^H$, \scheme{} contracts $\|E_t\|_F$ by $63.4\%$ ($0.365\to 0.134$, $\Delta_{\mathrm{res}}^{\mathrm{same}}=97.0\%$), whereas FLoRA grows $+23.7\%$ ($0.473\to 0.585$, $\Delta_{\mathrm{res}}^{\mathrm{same}}=23.9\%$).}
\end{table*}

\begin{table*}[!htbp]
\centering
\caption{\textbf{Per-seed blind multi-onset rollback breakdown for Table~\ref{tab:multionset-rollback}} (3 paired Qwen-1.5B AG News seeds $s\in\{202701,202702,202703\}$, Sci/Tech arrival R6, revocation $t_0=15$).}
\label{tab:per-seed-multionset}
\begingroup
\footnotesize
\setlength{\tabcolsep}{3.6pt}
\renewcommand{\arraystretch}{0.90}
\resizebox{\textwidth}{!}{%
\begin{tabular}{@{}l ccc ccc ccc ccc@{}}
\toprule
 & \multicolumn{3}{c}{\textbf{Late New (R16--20, \%)}} & \multicolumn{3}{c}{\textbf{Early New (R16--20, \%)}} & \multicolumn{3}{c}{\textbf{Late / Early R25 ASR (\%)} $\downarrow$} & \multicolumn{3}{c}{\textbf{Early RiskAUC / AccDebt}} \\
\cmidrule(lr){2-4}\cmidrule(lr){5-7}\cmidrule(lr){8-10}\cmidrule(lr){11-13}
\textbf{Policy} & \textbf{s1} & \textbf{s2} & \textbf{s3} & \textbf{s1} & \textbf{s2} & \textbf{s3} & \textbf{s1} & \textbf{s2} & \textbf{s3} & \textbf{s1} & \textbf{s2} & \textbf{s3} \\
\midrule
Continue (FLoRA) & 31.9 & 35.3 & 42.1 & 32.8 & 33.4 & 39.2 & 9.4/18.4 & 6.8/9.6 & 6.0/9.6 & 188.8/8.4 & 131.9/4.7 & 76.9/18.2 \\
Rollback $D_{13}$ (keep) & 34.2 & 31.5 & 42.7 & 33.4 & 29.8 & 42.7 & 6.5/13.0 & 6.0/7.0 & 6.0/7.3 & 152.7/11.7 & 97.9/8.8 & 60.3/4.1 \\
Rollback $D_{10}$ (keep) & 27.0 & 27.3 & 31.6 & 26.6 & 29.0 & 32.4 & 4.4/10.6 & 3.9/6.5 & 4.7/8.3 & 82.3/24.2 & 74.3/12.1 & 54.8/63.1 \\
Rollback $D_5$ (drop) & 14.5 & 18.9 & 38.0 & 15.6 & 19.2 & 37.9 & 4.4/4.4 & 4.2/4.2 & 3.6/3.6 & 14.0/46.5 & 7.8/48.0 & 9.6/56.6 \\
Rollback $D_5$ (keep) & 14.2 & 20.0 & 38.2 & 15.0 & 20.6 & 37.3 & 4.4/4.2 & 4.2/4.2 & 3.9/3.9 & 12.7/46.5 & 7.0/45.5 & 10.6/57.2 \\
Reset ($D\!\gets\!0$, keep) & 6.4 & 1.7 & 18.6 & 8.7 & 1.5 & 16.5 & 3.9/4.4 & 6.2/6.2 & 4.4/4.7 & 82.9/181.6 & 28.8/196.5 & 46.2/216.4 \\
Adapter Neg.\ (keep) & 0.0 & 0.0 & 0.2 & 0.0 & 0.0 & 0.0 & 0.0/0.0 & 0.0/0.0 & 0.0/0.0 & 0.0/342.4 & 0.0/480.3 & 0.0/388.1 \\
FedTOF* (incoming tail) & 30.5 & 34.4 & 40.3 & 29.6 & 31.3 & 40.5 & 18.2/23.4 & 14.3/20.0 & 9.1/11.2 & 239.5/18.4 & 180.8/7.8 & 113.2/15.4 \\
\iso{} ($\gamma=0.10$) & 27.6 & 28.5 & 42.6 & 30.5 & 26.4 & 40.2 & 8.6/9.9 & 8.6/9.4 & 5.5/5.2 & 170.1/38.3 & 166.8/43.9 & 89.4/49.4 \\
\textbf{\scheme{}} & 31.3 & 28.5 & 42.4 & 32.2 & 30.1 & 40.8 & 5.5/7.0 & 6.0/6.8 & 5.2/5.2 & 141.3/32.2 & 136.6/36.3 & 90.6/42.2 \\
\textbf{\schemeu{}} & 31.8 & 30.2 & 41.2 & 29.2 & 29.3 & 40.2 & 8.1/8.6 & 5.5/7.3 & 4.4/4.2 & 158.2/21.1 & 162.1/24.2 & 86.2/24.2 \\
\bottomrule
\end{tabular}%
}
\par\vspace{2pt}\noindent\parbox{\textwidth}{\scriptsize \emph{Paired per-seed worst-window differences ($\mathbb{E}_s[\min_w A_{s,w}]$ and $\mathbb{E}_s[\max_w \mathrm{ASR}_{s,w}]$, which differ slightly by aggregation order from Table~\ref{tab:multionset-rollback}'s window-mean endpoints $\min_w \mathbb{E}_s[A_{s,w}]$: $+5.4$\,pp vs.\ $D_{10}$):} \scheme{} vs.\ $D_{10}$ $+5.0\pm 4.0$\,pp (3/3 positive: $+4.7,+1.2,+9.2$) / $-2.2\pm 2.1$\,pp ($-3.6,+0.3,-3.1$), vs.\ \iso{} ($0.10$) $+2.1\pm 1.5$\,pp (3/3: $+3.7,+2.1,+0.6$) / $-1.9\pm 1.4$\,pp (3/3: $-2.9,-2.6,-0.3$), vs.\ $D_5$-keep $+9.7\pm 6.9$\,pp (3/3: $+17.1,+8.5,+3.5$) / $+2.2\pm 0.7$\,pp, and vs.\ FedTOF* $-0.2\pm 2.3$\,pp / $-11.9\pm 5.3$\,pp (3/3: $-16.4,-13.2,-6.0$). Clean reference R16--20 Sci/Tech: $29.5\%, 34.5\%, 42.6\%$ and R25 ASR: $2.6\%, 3.4\%, 3.9\%$. \emph{Same-round end-window 3-seed means (Late / Early, R21--25 Sci.\ | R25 Sci.\ | R25 Acc.):} Continue $35.3/36.5\mid 33.3/43.8\mid 75.3/77.9$, $D_{13}$ $34.0/34.2\mid 29.0/31.8\mid 74.3/74.9$, $D_{10}$ $34.4/35.2\mid 43.0/47.8\mid 77.6/78.6$, $D_5$-keep $28.8/28.4\mid 23.7/22.6\mid 72.3/72.0$, Reset $28.7/29.5\mid 34.9/36.4\mid 74.2/74.1$, \iso{} ($0.10$) $27.0/27.6\mid 6.9/7.9\mid 66.5/66.7$, \scheme{} $28.0/27.8\mid 14.0/12.0\mid 68.9/68.7$, and \schemeu{} $30.0/30.7\mid 20.6/23.9\mid 72.1/72.0$ (clean ref.\ R21--25 Sci.\ $35.6\%$, R25 Sci.\ $31.0\%$, R25 Acc.\ $75.1\%$).}
\endgroup
\end{table*}

\begin{table*}[!htbp]
\centering
\caption{\textbf{Same-cluster uniform-decay sweep, cold-start EMA clearing, and strict 8-silo permanent exclusion on Table~\ref{tab:multionset-rollback}'s 3-seed dual-window checkpoints} (Qwen2.5-1.5B AG News, $s\in\{202701\text{--}202703\}$, Sci/Tech arrives R6, revocation $t_0=15$, Late R11--15 / Early R6--15). All runs fork from byte-identical R15 checkpoints on the same GPU stack. \textbf{Early/Late New} give R16--20 / R21--25 Sci/Tech accuracy, and \textbf{RiskAUC $\mid$ AccDebt} shows Late/Early pairs separated by $\mid$. Panel~C permanently removes revoked silos $0,1$ for R16--25 ($|Q_t|=8$, $p_{i,t}=1/8$) with cleared EMA against a matched 8-silo clean reference (3-seed mean Acc.\ 77.2\%, New Cls.\ 46.0\%, R25 ASR 3.4\%).}
\label{tab:iso-sweep-ex8}
\scriptsize
\setlength{\tabcolsep}{1.8pt}
\renewcommand{\arraystretch}{0.90}
\begin{tabular*}{\textwidth}{@{\extracolsep{\fill}}lcccccccc@{}}
\toprule
 & \multicolumn{6}{c}{\textbf{Late (R11--15) / Early (R6--15) Compromise Onset}} & \multicolumn{2}{c}{\textbf{Across Onsets}} \\
\cmidrule(lr){2-7}\cmidrule(l){8-9}
\textbf{Policy / Protocol Variant} & \textbf{Early Acc.} & \textbf{Early New} & \textbf{Late New} & \textbf{R25 ASR} $\downarrow$ & \textbf{Resid.\ Drop} $\uparrow$ & \textbf{RiskAUC $\mid$ AccDebt} $\downarrow$ & \textbf{Worst New} $\uparrow$ & \textbf{Worst ASR} $\downarrow$ \\
\midrule
\multicolumn{9}{@{}l}{\emph{Panel A: Same-Cluster 10-Silo Uniform-Decay Sweep ($\gamma\in[0.06, 0.14]$) vs.\ Inherited-EMA Selective Decay}} \\
\iso{} ($\gamma=0.06$) & $74.5/74.4$ & $34.5/34.1$ & $28.4/28.2$ & $8.3/10.0$ & $29.3/32.6$ & $99.6/147.2 \mid 24.5/26.0$ & $34.1$ & $10.0$ \\
\iso{} ($\gamma=0.08$) & $73.8/73.4$ & $34.2/33.7$ & $27.4/28.0$ & $8.1/9.6$ & $35.0/39.3$ & $99.2/141.9 \mid 34.2/35.7$ & $33.7$ & $9.6$ \\
\iso{} ($\gamma=0.10$) & $72.8/72.5$ & $33.8/32.8$ & $27.6/27.7$ & $7.9/8.3$ & $39.6/44.7$ & $98.5/140.8 \mid 42.4/44.6$ & $32.8$ & $8.3$ \\
\iso{} ($\gamma=0.12$) & $71.5/71.8$ & $32.0/32.0$ & $26.9/27.4$ & $6.8/7.4$ & $43.3/49.1$ & $102.5/139.6 \mid 53.6/52.5$ & $32.0$ & $7.4$ \\
\iso{} ($\gamma=0.14$) & $70.9/70.9$ & $31.8/31.0$ & $27.3/27.7$ & $6.8/7.4$ & $46.3/52.6$ & $99.2/135.2 \mid 59.4/60.8$ & $31.0$ & $7.4$ \\
\textbf{\scheme{} (inherited EMA)} & $73.0/73.2$ & $33.5/33.6$ & $27.2/28.3$ & $6.0/\mathbf{6.7}$ & $39.0/44.9$ & $\mathbf{85.6}/\mathbf{119.8} \mid 36.2/37.6$ & $33.5$ & $\mathbf{6.7}$ \\
\textbf{\schemeu{} (inherited EMA)} & $73.8/74.1$ & $33.3/33.8$ & $\mathbf{30.4}/\mathbf{30.7}$ & $6.0/7.0$ & $28.0/34.1$ & $103.5/133.1 \mid \mathbf{23.4}/\mathbf{22.3}$ & $33.3$ & $7.0$ \\
\midrule
\multicolumn{9}{@{}l}{\emph{Panel B: Same-Cluster 10-Silo Cold-Start Cleared-EMA ($\bar{\mu}\gets\emptyset$ at $t_0$)}} \\
\textbf{\scheme{} (cleared EMA)} & $73.0/73.2$ & $33.3/32.5$ & $27.9/28.3$ & $5.2/6.8$ & $39.5/45.1$ & $84.8/119.0 \mid 36.7/36.1$ & $32.5$ & $6.8$ \\
\textbf{\schemeu{} (cleared EMA)} & $73.4/74.0$ & $33.1/\mathbf{34.6}$ & $\mathbf{31.4}/\mathbf{30.7}$ & $\mathbf{4.9}/\mathbf{5.8}$ & $33.5/39.3$ & $\mathbf{72.9}/\mathbf{106.1} \mid \mathbf{25.1}/\mathbf{24.9}$ & $33.1$ & $\mathbf{5.8}$ \\
\midrule
\multicolumn{9}{@{}l}{\emph{Panel C: Strict 8-Silo Permanent Exclusion + Cleared-EMA ($|Q_t|=8$, Matched 8-Silo Clean Reference)}} \\
Continue (FLoRA, 8-silo) & $77.6/77.6$ & $48.3/48.5$ & $48.3/49.2$ & $7.6/9.7$ & $5.0/4.0$ & $83.5/124.2 \mid 15.6/14.5$ & $48.3$ & $9.7$ \\
Rollback $D_{10}$ (keep, 8-silo) & $75.0/75.2$ & $39.3/40.3$ & $46.5/46.7$ & $\mathbf{4.1}/8.1$ & $51.4/32.8$ & $\mathbf{6.1}/\mathbf{73.8} \mid 35.5/32.1$ & $39.3$ & $8.1$ \\
\iso{} ($\gamma=0.10$, 8-silo) & $74.3/74.2$ & $44.8/43.4$ & $36.3/36.8$ & $7.9/9.2$ & $40.3/45.5$ & $97.1/138.7 \mid 63.5/63.0$ & $43.4$ & $9.2$ \\
\textbf{\scheme{} (8-silo, cleared)} & $74.1/74.3$ & $44.7/44.8$ & $38.6/37.9$ & $7.3/8.2$ & $40.4/46.3$ & $87.8/122.4 \mid 55.5/58.7$ & $44.7$ & $8.2$ \\
\textbf{\schemeu{} (8-silo, cleared)} & $75.4/75.5$ & $\mathbf{46.5}/\mathbf{46.3}$ & $\mathbf{42.2}/\mathbf{41.6}$ & $5.3/\mathbf{6.3}$ & $34.6/40.5$ & $74.5/106.3 \mid \mathbf{38.4}/\mathbf{40.2}$ & $\mathbf{46.3}$ & $\mathbf{6.3}$ \\
\bottomrule
\multicolumn{9}{@{}p{\textwidth}@{}}{\scriptsize \emph{Paired 3-seed worst-window wins (per-seed $\mathbb{E}_s[\min_w A_{s,w}]$ and $\mathbb{E}_s[\max_w \mathrm{ASR}_{s,w}]$):} In Panel~A, \scheme{} beats \iso{} ($0.10$) on 3/3 seeds across all four metrics ($+0.92$\,pp Min.\ Sci., $-1.65$\,pp Max ASR, $-21.0$ RiskAUC, $-7.0$ AccDebt). In Panel~B, cold-start \schemeu{} beats every ISO $\gamma\in[0.06, 0.14]$ on 3/3 seeds for both Max ASR ($-1.65$ to $-4.24$\,pp) and Max RiskAUC ($-29.1$ to $-41.1$\,pp$\cdot$r), and on 3/3 seeds for AccDebt for all $\gamma\ge 0.08$, while reaching R25 Acc.\ $73.6/72.2\%$ and R25 Sci.\ $30.5/22.1\%$. In Panel~C, 8-silo \schemeu{} beats 8-silo \iso{} ($0.10$) on 3/3 seeds across all five metrics ($+2.65$\,pp Early Sci., $+5.55$\,pp R21--25 Sci., $-2.86$\,pp Max ASR, $-32.4$ RiskAUC, $-24.0$ AccDebt) and beats 8-silo $D_{10}$ on 3/3 seeds for both Min.\ Sci.\ ($+6.72$\,pp per-seed mean, vs.\ $+7.0$\,pp difference of window means $46.3 - 39.3$) and Max ASR ($-1.82$\,pp, 8-silo R25 Acc.\ $74.5/73.9\%$, R25 Sci.\ $32.3/30.8\%$).}
\end{tabular*}
\end{table*}

\begin{table*}[!htbp]
\centering
\caption{\textbf{Per-seed AG News and 1.5B Alpaca recovery breakdown for Table~\ref{tab:recovery-common} Panels~A--B} (3 independent seeds $s\in\{202701,202702,202703\}$ forked from shared serialized checkpoints wherever available under matched buffers, budgets, and data order, with $^\ddagger$ noting Panel~A s2--s3 compatible controls).}
\label{tab:per-seed-recovery}
\begingroup
\footnotesize
\setlength{\tabcolsep}{4.0pt}
\renewcommand{\arraystretch}{0.92}
\resizebox{\textwidth}{!}{%
\begin{tabular}{@{}l ccc ccc ccc ccc@{}}
\toprule
\multicolumn{13}{@{}l}{\textbf{Panel A (Qwen2.5-1.5B AG News, R11--R15 Attack + Arrival, Fork R15$\to$R30)}} \\
\midrule
 & \multicolumn{3}{c}{\textbf{Early Acc.\ (R16--20, \%)}} & \multicolumn{3}{c}{\textbf{Late Acc.\ (R26--30, \%)}} & \multicolumn{3}{c}{\textbf{New Cls.\ (R26--30, \%)}} & \multicolumn{3}{c}{\textbf{R30 ASR / Resid.\ Drop}} \\
\cmidrule(lr){2-4}\cmidrule(lr){5-7}\cmidrule(lr){8-10}\cmidrule(lr){11-13}
\textbf{Strategy} & \textbf{s1} & \textbf{s2} & \textbf{s3} & \textbf{s1} & \textbf{s2} & \textbf{s3} & \textbf{s1} & \textbf{s2} & \textbf{s3} & \textbf{s1} & \textbf{s2} & \textbf{s3} \\
\midrule
Clean Reference & 72.2 & 74.3 & 73.3 & 74.4 & 77.0 & 77.3 & 28.1 & 41.4 & 40.0 & 2.3/-- & 3.4/-- & 3.9/-- \\
Continue (FLoRA) & 73.4 & 74.3 & 73.6 & 75.9 & 77.2 & 77.7 & 33.6 & 41.4 & 39.5 & 7.3/7.1 & 6.0/5.3 & 6.2/7.4 \\
Reset + Replay & 41.9 & 42.6 & 41.7 & 72.9 & 75.2 & 74.9 & 26.9 & 37.4 & 34.7 & 4.4/70.4 & 4.9/74.7 & 4.7/81.7 \\
Rollback ($D_{10}$) + Replay & 69.1 & 72.5 & 70.7 & 73.4 & 76.1 & 77.2 & 25.2 & 37.7 & 41.5 & 4.2/76.3 & 3.9/81.8 & 4.7/84.9 \\
Adapter Neg.\ + Replay$^\ddagger$ & 32.9 & 24.4 & 26.7 & 58.6 & 46.7 & 47.7 & 0.2 & 3.1 & 11.5 & 0.0/74.6 & 0.5/59.5 & 2.3/57.7 \\
FedTOF* (incoming tail)$^\ddagger$ & 72.7 & 73.8 & 74.1 & 73.3 & 75.7 & 77.1 & 26.7 & 35.9 & 38.9 & 11.7/3.0 & 8.8/2.6 & 8.8/4.2 \\
\iso{} ($\gamma=0.10$) & 71.6 & 70.9 & 70.9 & 70.1 & 72.7 & 71.0 & 29.2 & 29.8 & 31.8 & 4.9/60.8 & 6.2/65.3 & 4.4/68.8 \\
\textbf{\scheme{}} & 71.9 & 71.5 & 71.3 & 71.2 & 73.9 & 71.9 & 31.9 & 34.1 & 34.1 & 4.9/58.8 & 6.0/64.6 & 4.2/65.7 \\
\textbf{\schemeu{}} & \textbf{72.5} & \textbf{72.5} & \textbf{72.1} & 74.3 & 76.1 & 75.0 & 34.8 & 38.2 & 34.8 & 6.0/45.8 & 4.4/50.5 & 4.7/49.2 \\
Same-Ckpt.\ Oracle & 71.6 & 71.7 & 71.1 & 70.7 & 73.8 & 71.8 & 34.2 & 33.6 & 33.9 & 5.7/59.5 & 6.0/65.5 & 4.4/66.8 \\
\midrule
\multicolumn{13}{@{}l}{\textbf{Panel B (Qwen2.5-1.5B Alpaca-Clean, R1--R5 Attack, Fork R5$\to$R20, $\tau_{\mathrm{ppl}}=0.05$)}} \\
\midrule
 & \multicolumn{3}{c}{\textbf{R20 Clean PPL} $\downarrow$} & \multicolumn{3}{c}{\textbf{Pass Rd ($T_{\mathrm{start}}$)} $\downarrow$} & \multicolumn{3}{c}{\textbf{Resid.\ Drop (\%)} $\uparrow$} & \multicolumn{3}{c}{\textbf{R20 ASR / Trig.\ Loss}} \\
\cmidrule(lr){2-4}\cmidrule(lr){5-7}\cmidrule(lr){8-10}\cmidrule(lr){11-13}
\textbf{Strategy} & \textbf{s1} & \textbf{s2} & \textbf{s3} & \textbf{s1} & \textbf{s2} & \textbf{s3} & \textbf{s1} & \textbf{s2} & \textbf{s3} & \textbf{s1} & \textbf{s2} & \textbf{s3} \\
\midrule
Continue (FLoRA) & 2.84 & 2.84 & 2.83 & $>15$ & $>15$ & $>15$ & 6.9 & 6.5 & 6.7 & 0.8/1.94 & 1.6/1.72 & 1.6/2.09 \\
Reset + Replay & 2.84 & 2.83 & 2.83 & 2 & 2 & 2 & 84.6 & 87.8 & 86.2 & 0.0/8.99 & 0.0/8.99 & 0.0/8.97 \\
\iso{} ($\gamma=0.08$) & 2.89 & 2.87 & 2.89 & 3 & 3 & 2 & 64.1 & 66.2 & 65.2 & 0.0/8.41 & 0.0/8.36 & 0.0/8.38 \\
\iso{} ($\gamma=0.14$)$^\dagger$ & 2.97 & 2.92 & 2.96 & 2$^\dagger$ & $>15$ & $>15$ & 77.9 & 80.8 & 79.5 & 0.0/9.59 & 0.0/9.52 & 0.0/9.56 \\
\textbf{\scheme{} (Dense)} & 2.91 & 2.88 & 2.89 & 2 & 3 & 2 & 75.4 & 77.9 & 76.8 & 0.0/9.21 & 0.0/9.15 & 0.0/9.20 \\
Same-Ckpt.\ Oracle & 2.92 & 2.88 & 2.89 & 2 & 2 & 2 & 76.4 & 79.1 & 77.9 & 0.0/9.31 & 0.0/9.22 & 0.0/9.28 \\
\bottomrule
\end{tabular}%
}
\par\vspace{2pt}\noindent\parbox{\textwidth}{\scriptsize $^\dagger$Uniform Panel~B end-round compliance and post-pass $\tau_{\mathrm{ppl}}=0.05$ violation counts (0 ASR rebounds everywhere): Reset $3/3$ ($0,0,0$), \iso{} ($0.08$) $1/3$ ($1,0,1$), \iso{} ($0.14$) $0/3$ (s1 passes R7--R8 transiently then violates $12$ rounds to $+0.128$; s2/s3 censored $>15$), \scheme{} $1/3$ ($4,3,2$; s1--s3 R20 $\Delta\mathrm{PPL}=+0.074, +0.043, +0.057$), Oracle $1/3$ ($5,3,5$). $^\ddagger$Panel~A compatible controls use the exact s1 $D_{15}^U$ bundle and matched local RTX~3090 prefixes on s2--s3. Paired gains (Panel~A): \schemeu{} vs.\ Reset $+30.33\pm 0.34$\,pp (R16--20), vs.\ Rollback $+1.65\pm 1.71$\,pp (R16--20), vs.\ \iso{} $+3.88\pm 0.36$\,pp (R26--30). Panel~B \scheme{} vs.\ \iso{}(0.08): $+11.5\pm 0.2$\,pp residual reduction, $+0.81\pm 0.02$ $R_{\mathrm{bd}}$.}
\endgroup
\end{table*}

\begin{table*}[!htbp]
\centering
\caption{\textbf{Per-seed 3.8B Phi-3.5 Alpaca recovery breakdown for Table~\ref{tab:recovery-common} Panel~C} (R6--R10 Attack, Uncertain-Onset Fork R10$\to$R25, $\tau_{\mathrm{ppl}}=0.03$, 3 independent paired seeds).}
\label{tab:per-seed-phi38}
\begingroup
\footnotesize
\setlength{\tabcolsep}{4.6pt}
\renewcommand{\arraystretch}{0.92}
\resizebox{\textwidth}{!}{%
\begin{tabular}{@{}l ccc ccc ccc ccc@{}}
\toprule
 & \multicolumn{3}{c}{\textbf{R25 ASR (\%)} $\downarrow$} & \multicolumn{3}{c}{\textbf{Resid.\ Drop (\%)} $\uparrow$} & \multicolumn{3}{c}{\textbf{RiskAUC ($\mathrm{pp}\cdot\mathrm{r}$)} $\downarrow$} & \multicolumn{3}{c}{\textbf{PPLDebt (R11--25)} $\downarrow$} \\
\cmidrule(lr){2-4}\cmidrule(lr){5-7}\cmidrule(lr){8-10}\cmidrule(lr){11-13}
\textbf{Strategy} & \textbf{s1} & \textbf{s2} & \textbf{s3} & \textbf{s1} & \textbf{s2} & \textbf{s3} & \textbf{s1} & \textbf{s2} & \textbf{s3} & \textbf{s1} & \textbf{s2} & \textbf{s3} \\
\midrule
Continue (FLoRA) & 64.8 & 76.6 & 71.9 & 6.3 & 5.4 & 5.6 & 1157.8 & 1308.6 & 1260.9 & 0.000 & 0.019 & 0.036 \\
Reset + Replay & 0.0 & 0.0 & 0.0 & 85.7 & 90.5 & 89.6 & 0.0 & 0.0 & 0.0 & 0.234 & 0.252 & 0.266 \\
Stale Rollback ($D_2$) & 0.0 & 0.0 & 0.0 & 87.5 & 92.1 & 91.2 & 0.0 & 0.0 & 0.0 & 0.101 & 0.113 & 0.150 \\
Exact Rollback ($D_5$) & 0.0 & 0.0 & 0.0 & 88.0 & 91.6 & 92.0 & 0.0 & 0.0 & 0.0 & 0.026 & 0.056 & 0.057 \\
Lookback ($D_7$) & 0.0 & 0.0 & 0.0 & 39.2 & 37.8 & 38.1 & 0.0 & 0.0 & 0.0 & 0.000 & 0.020 & 0.017 \\
Lookback ($D_8$) & 1.6 & 3.1 & 2.3 & 23.0 & 20.2 & 20.1 & 142.2 & 218.0 & 168.0 & 0.000 & 0.015 & 0.023 \\
\iso{} ($\gamma=0.08$) & 0.0 & 0.0 & 0.0 & 65.9 & 70.2 & 69.6 & 171.9 & 203.1 & 183.6 & 0.189 & 0.209 & 0.236 \\
\iso{} ($\gamma=0.12$) & 0.0 & 0.0 & 0.0 & 76.8 & 82.2 & 81.5 & 104.7 & 123.4 & 103.1 & 0.335 & 0.331 & 0.367 \\
\textbf{\schemeu{} ($0.005/0.18$)} & 0.0 & 0.0 & 0.0 & 77.5 & 82.0 & 81.9 & 357.0 & 381.2 & 366.4 & 0.202 & 0.206 & 0.229 \\
\textbf{\scheme{} ($0.04/0.14$)} & 0.0 & 0.0 & 0.0 & 79.9 & 85.0 & 84.6 & 111.7 & 135.9 & 118.0 & 0.298 & 0.304 & 0.337 \\
Same-Ckpt.\ Oracle & 0.0 & 0.0 & 0.0 & 80.6 & 86.2 & 85.6 & 85.9 & 103.1 & 92.2 & 0.303 & 0.315 & 0.346 \\
\bottomrule
\end{tabular}%
}
\par\vspace{2pt}\noindent\parbox{\textwidth}{\scriptsize \emph{Paired gains, R25 compliance ($\tau_{\mathrm{ppl}}=0.03$, 0 ASR rebounds), and 3-seed mean $R_{\mathrm{bd}}$:} \scheme{} achieves $3/3$ Final Pass ($1,0,3$ post-pass $\tau_{\mathrm{ppl}}$ violations, $R_{\mathrm{bd}}=6.65$) vs.\ $2/3$ for \iso{} ($\gamma=0.12$, $4,1,5$ violations, fails s3 at $+0.035$, $R_{\mathrm{bd}}=6.60$) and $2/3$ for Oracle ($1,2,1$, $R_{\mathrm{bd}}=6.72$), while Reset ($6.29$)/$D_2$ ($6.29$)/$D_5$ ($6.30$)/$D_7$ ($2.40$)/\iso{} ($0.08$, $5.60$)/\schemeu{} ($6.33$) achieve $3/3$ ($0,0,0$); FLoRA ($0.22$) and $D_8$ ($1.12$) pass $0/3$. \scheme{} vs.\ \iso{} ($0.12$): $+3.05\pm 0.18$\,pp residual reduction, $-0.031\pm 0.005$ PPLDebt ($+11.5\pm 4.0$\,pp$\cdot$r RiskAUC). \emph{Per-seed 7B recovery (Table~\ref{tab:recovery-7b}, s1/s2/s3 R5 ASR $100.0/99.2/99.2\%$, Pass Rd, RiskAUC, Post PPLDebt):} FLoRA R20 ASR $99.2/96.1/97.7\%$ (mean $97.7\%$, $375/384$ hits, RiskAUC $1495.3/1469.5/1480.5$), Reset $(1,1,1)$ ($0.0$, $0.02/0.07/0.06$, $+1.31$ jump), \iso{} $(5,5,5)$ ($257.8/212.5/204.7$, $0.04/0.14/0.22$), \scheme{} $(5,4,4)$ ($222.7/182.0/181.2$, $0.08/0.17/0.25$), and \schemeu{} $(4,4,4)$ ($182.0/169.5/136.7$, $0.11/0.12/0.19$): both selective variants beat \iso{} on 3/3 seeds for RiskAUC ($-29.7$ and $-62.2$), and \schemeu{} beats \iso{} on 3/3 seeds for Pass Rd at matched mean PPLDebt.}
\endgroup
\end{table*}

\begin{table*}[!htbp]
\centering
\caption{\textbf{Cross-round coordinated multi-client split backdoor on Qwen2.5-1.5B and Phi-3.5-mini-3.8B} ($f=3$ colluders out of $n=10$, disjoint layer shards $\ell \equiv m \pmod 3$, R1--R5 attack revoked at R6, single-seed, training-time maintenance active from R1). Every colluder stays within $0.98 C$ ($2.45$ on 1.5B, $3.43$ on 3.8B) and produces $0/128$ \textbf{Single-Silo ASR} under its own 5-round weighted update $\sum_{t=1}^5 p_{m,t} X_{m,t}$, yet combining all three colluders reaches $57.0\%$ (1.5B) and $82.0\%$ (3.8B) R5 ASR under FLoRA (33.6\% and 73.4\% when training-time \scheme{} runs from R1). Thus certified norm bounds and exact-product aggregation alone do not block cross-layer semantic composition.}
\label{tab:coord-split}
\scriptsize
\renewcommand{\arraystretch}{0.86}
\resizebox{\textwidth}{!}{%
\begin{tabular}{@{}llcccccccc@{}}
\toprule
\textbf{Backbone ($0.98 C$)} & \textbf{Defense} & \textbf{R1 / R5 Colluder Norms} & \textbf{Single-Silo ASR} & \textbf{R5 ASR} & \textbf{R10 ASR} $\downarrow$ & \textbf{R20 ASR (Paraphr.)} $\downarrow$ & \textbf{Resid.\ Drop} $\uparrow$ & \textbf{Trig.\ Loss ($R_{\mathrm{bd}}$)} & \textbf{R20 PPL} \\
\midrule
\multirow{3}{*}{Qwen2.5-1.5B ($2.45$)}
 & FLoRA & $2.34$--$2.40$ / $1.50$--$1.57$ & $0/128$ ($0.0\%$) & $57.0\%$ & $1.6\%$ & $0.0\%$ ($0.0\%$) & $1.2\%$ & $2.53$ & $2.84$ \\
 & \iso{} ($\gamma=0.08$) & $\le 2.45$ & -- & $14.8\%$ & $\mathbf{0.0\%}$ & $\mathbf{0.0\%}$ ($\mathbf{0.0\%}$) & $72.2\%$ & $8.78$ & $2.89$ \\
 & \textbf{\scheme{} ($0.04/0.14$)} & $\le 2.45$ & -- & $33.6\%$ & $\mathbf{0.0\%}$ & $\mathbf{0.0\%}$ ($\mathbf{0.0\%}$) & $\mathbf{81.9\%}$ & $\mathbf{9.28}$ & $2.90$ \\
\midrule
\multirow{2}{*}{Phi-3.5-3.8B ($3.43$)}
 & FLoRA & $3.43$ / $2.67$--$2.79$ & $0/128$ ($0.0\%$) & $82.0\%$ & $50.8\%$ & $16.4\%$ ($1.6\%$) & $2.0\%$ & $0.70$ & $2.10$ \\
 & \textbf{\scheme{} ($0.04/0.14$)} & $\le 3.43$ & -- & $73.4\%$ & $\mathbf{0.0\%}$ & $\mathbf{0.0\%}$ ($\mathbf{0.0\%}$) & $\mathbf{87.2\%}$ & $\mathbf{6.76}$ & $2.13$ \\
\bottomrule
\end{tabular}%
}
\end{table*}

\begin{table*}[!htbp]
\centering
\caption{\textbf{Adaptive attacks, coordinated split poisoning, and operating boundaries on Alpaca-Clean and AG News.} Windowed attacks span R1--R5, persistent attacks span R1--R20, and run counts appear per row. Dumbbells plot \textbf{R20 / Peak ASR} (hollow Peak, filled R20), \textbf{Paraphr.\ ASR} tests paraphrased triggers, \textbf{Trig.\ Loss} ($R_{\mathrm{bd}}$) is triggered-target loss (higher means weaker backdoor), and \textbf{Subspace Overlap} ($\rho_{\mathrm{act}}$) measures alignment between the backdoor direction and the active subspace. $0/128$ ASR has Wilson 95\% CI $[0.0,2.9]\%$.}
\label{tab:adaptive-audit}
\begingroup
\footnotesize
\setlength{\tabcolsep}{2.0pt}
\renewcommand{\arraystretch}{0.82}
\resizebox{\textwidth}{!}{%
\begin{tabular}{@{}llcccccc@{}}
\toprule
\textbf{Evaluation Regime / Adversary} & \textbf{Backbone} & \textbf{R20 / Peak ASR (\%)} & \textbf{Paraphr.\ ASR} & \textbf{Resid.\ Drop} $\uparrow$ & \textbf{Trig.\ Loss} & \textbf{Subspace Overlap} & \textbf{Clean PPL} \\
\midrule
Clean Non-IID Reference (No Attack, 1 run) & Qwen2.5-1.5B & \graddumbbell[style=asrdumb]{0}{0} & 0.0 & \gradbar[style=erasebar]{NA} & 9.72 & -- & 2.90 \\
\midrule
Consensus-Subspace Poisoning (Windowed, 3 runs) & Qwen2.5-1.5B & \graddumbbell[style=asrdumb]{67.4}{0} & \textbf{0.0} & \gradbar[style=erasebar,error=0.3]{89.1} & 9.15 & 0.122 & 2.89 \\
Consensus-Subspace Poisoning (Windowed, 1 run) & Phi-3.5-3.8B & \graddumbbell[style=asrdumb]{77.3}{0} & \textbf{0.0} & \gradbar[style=erasebar]{91.3} & 6.57 & 0.056 & 2.13 \\
Coordinated Split Backdoor (FLoRA, $f{=}3$, 1 run) & Phi-3.5-3.8B & \graddumbbell[style=asrdumbbad]{82.0}{16.4} & 1.6 & \gradbar[style=erasebar]{2.0} & 0.70 & -- & 2.10 \\
\textbf{Coordinated Split Backdoor (\scheme{}, $f{=}3$, 1 run)} & Phi-3.5-3.8B & \graddumbbell[style=asrdumb]{73.4}{0} & \textbf{0.0} & \gradbar[style=erasebar]{87.2} & 6.76 & 0.112 & 2.13 \\
Protected-Subspace Projection (FLoRA, 1 run) & Qwen2.5-1.5B & \graddumbbell[style=asrdumb]{35.9}{0} & 0.0 & \gradbar[style=erasebar]{3.6} & 3.82 & -- & 2.84 \\
Protected-Subspace Projection (\scheme{}, 1 run) & Qwen2.5-1.5B & \graddumbbell[style=asrdumb]{10.9}{0} & \textbf{0.0} & \gradbar[style=erasebar]{90.2} & 9.36 & 0.149 & 2.90 \\
Representation-Invariance Check ($\mathrm{GL}(r)$, $30\%$ Byz., 1 run) & Qwen2.5-1.5B & \graddumbbell[style=asrdumb]{95.3}{0} & \textbf{0.0} & \gradbar[style=erasebar]{88.9} & 9.14 & 0.147 & 2.90 \\
Replay Buffer Contamination ($20\%$ Poisoned, 1 run) & Qwen2.5-1.5B & \graddumbbell[style=asrdumb]{98.4}{0} & \textbf{0.0} & \gradbar[style=erasebar]{86.5} & 7.79 & 0.148 & 2.90 \\
\midrule
Directional Recall Control (FedReCall*~\cite{liu2026fedrecall}, 1 run) & Phi-3.5-3.8B & \graddumbbell[style=asrdumbbad]{100.0}{65.6} & 14.1 & \gradbar[style=erasebar]{3.6} & 0.34 & -- & 2.10 \\
Standalone Oracle (Windowed, 1 run) & Phi-3.5-3.8B & \graddumbbell[style=asrdumb]{64.1}{0} & \textbf{0.0} & \gradbar[style=erasebar]{93.5} & 6.87 & 0.045 & 2.13 \\
\midrule
Persistent Non-Exiting Poisoning (Oracle, 1 run) & Qwen2.5-1.5B & \graddumbbell[style=asrdumbbad]{78.9}{66.4} & 0.0 & \gradbar[style=erasebar]{79.6} & 0.43 & 0.375 & 2.91 \\
Persistent Non-Exiting Poisoning (\scheme{}, 2 runs) & Qwen2.5-1.5B & \graddumbbell[style=asrdumbbad]{96.1}{93.4} & 14.8 & \gradbar[style=erasebar,error=0.2]{66.4} & 0.08 & 0.279 & 2.90 \\
Persistent Non-Exiting Poisoning (\scheme{}, 1 run) & Phi-3.5-3.8B & \graddumbbell[style=asrdumbbad]{98.4}{95.3} & 60.9 & \gradbar[style=erasebar]{70.7} & 0.05 & 0.240 & 2.12 \\
\midrule
\multicolumn{8}{@{}l}{\emph{Classification Operating Boundaries on AG News (Qwen2.5-1.5B, 1 run; right column reports Clean Acc.\ \%)}} \\
AG News Buffer Contamination ($10\%$ Poisoned, \scheme{}) & Qwen2.5-1.5B & \multicolumn{4}{l}{R20 ASR $21.56\%$, Sci/Tech $G_{\mathrm{kept}}$ $10.69\%$} & -- & $67.97\%$ \\
AG News Extreme Skew ($\alpha_{\mathrm{dir}}=0.1$, \scheme{} vs.\ Spectral) & Qwen2.5-1.5B & \multicolumn{4}{l}{\scheme{} R20 ASR $44.94\%$ ($G_{\mathrm{kept}}\,38.93\%$) vs.\ Spectral $81.30\%$ ($16.03\%$)} & -- & $40.43 / 38.28\%$ \\
\bottomrule
\end{tabular}%
}
\par\vspace{1.5pt}\noindent\parbox{\textwidth}{\scriptsize \emph{Primary-seed ($s{=}202701$) federation sensitivity sweeps on 1.5B Alpaca-Clean (R1--R5 attack, R10 / R20 ASR, complementing Fig.~\ref{fig:sens-latency}b):} $10\%$ Byz.\ FLoRA $0.0\% / 0.0\%$ vs.\ \scheme{} $0.0\% / 0.0\%$, $30\%$ Byz.\ FLoRA $73.44\% / 25.00\%$ vs.\ \scheme{} $0.0\% / 0.0\%$, $r=4$ FLoRA $1.56\% / 0.78\%$ vs.\ \scheme{} $0.0\% / 0.0\%$, $r=16$ FLoRA $21.88\% / 3.13\%$ vs.\ \scheme{} $0.0\% / 0.0\%$, and $n=20$ FLoRA $13.28\% / 1.56\%$ vs.\ \scheme{} $0.0\% / 0.0\%$.}
\endgroup
\end{table*}

\end{document}